\documentclass[a4paper,11pt]{article}
\usepackage{xcolor}
\usepackage{jheppub}
\usepackage{mathtools,array,booktabs,placeins}
\usepackage{float}
\newif\ifrevisionmarks
\revisionmarkstrue 
\ifrevisionmarks\definecolor{RevisionRed}{HTML}{A81F28}
\else\definecolor{RevisionRed}{gray}{0}\fi
\newcommand{\introedit}[1]{{\color{RevisionRed}#1}}

\newcommand{\partcite}[2]{\cite{#1}}
\hypersetup{hidelinks,pdftitle={Holographic Krylov Complexity in Taub-NUT-AdS4: Particle and String Probes},pdfauthor={Mohd Aariyan Khan and Jitendra Pal}}
\renewcommand{\afterTocRuleSpace}{\clearpage}
\makeatletter\gdef\@fpheader{}\makeatother

\title{Holographic Krylov Complexity in Taub--NUT--AdS$_4$: Particle and String Probes}
\author[a]{Mohd Aariyan Khan}
\author[b,c]{Jitendra Pal}
\affiliation[a]{Department of Physics, Indian Institute of Technology Roorkee,\\
Roorkee 247667, Uttarakhand, India}
\affiliation[b]{Wilczek Quantum Center, Shanghai Institute for Advanced Studies,\\
Shanghai 201315, China}
\affiliation[c]{University of Science and Technology of China,\\
Hefei 230026, China}
\emailAdd{\detokenize{aariyan_km@ph.iitr.ac.in}}
\emailAdd{jeetupal007@gmail.com}

\abstract{{We study holographic Krylov complexity for a massive particle and a closed string falling toward a Taub--NUT--AdS$_4$ black hole. We adopt the proposal $\dot C=P_\rho$, where $P_\rho$ is the magnitude of the proper momentum associated with radial and polar motion. With zero radial and polar velocities at release, $C$ initially grows quadratically for both probes. For the reflected releases studied at nonzero NUT charge, the particle nearer the Misner string initially gains momentum faster. At finite axial momentum it retains its lead in accumulated complexity even as the rates cross. At zero axial momentum the farther particle overtakes it. Of two strings released with equal energy, the farther string falls directly inward and the nearer one turns outward before resuming infall. Polar motion sustains growth at a radial turn, and the rate remains finite through string collapse. Near the horizon both probe rates grow as $e^{2\pi T_H t}$, where $T_H$ is the Hawking temperature. Their ratio approaches a constant set by the probe energies and their paths to the horizon.}}

\begin{document}

\maketitle

\section{Introduction}
\label{sec:introduction}
\providecommand{\introedit}[1]{#1}

{Krylov complexity measures quantum evolution in steps set by the Hamiltonian itself. Starting from the initial state, successive applications of $H$ generate directions in Hilbert space. Orthogonalizing these directions gives the Lanczos chain, and the mean site index of the evolving state defines its spread complexity $C(t)$ \cite{LanczosRecursion,Balasubramanian2022,NandyReview}. For certain local excitations of a two-dimensional conformal field theory (CFT), the rate at which the state spreads along this chain can be read from the motion of a single falling particle. Its inward proper radial momentum in the dual three-dimensional anti-de Sitter (AdS) geometry is proportional to $\dot C$ \cite{ref2}. The probes studied here can also move in the polar direction, so they can carry momentum even at the instant their radial motion stops.}

{The dependence of $C(t)$ on the preparation is visible in quantum quenches \cite{StateWorkQuench,StateInteractingQuench}, and the spread can also be resolved into charge sectors \cite{StateSymmetry}. For an evolving operator the chain is generated by repeated commutators with $H$ \cite{Parker2019,CaputaGeometry2022,CaputaDatta2021}. Exponential operator spreading occurs even in free thermal field theories \cite{Dymarsky2021,Avdoshkin2024} and near an unstable saddle \cite{BhattacharjeeSaddle}, and its exponent can differ from a Lyapunov exponent \cite{ChapmanSYK}. The exponential growth encountered in this paper has a simple gravitational origin. A static observer measures an increasing blueshift as a probe falls toward a nonextremal horizon. The resulting momentum growth can be found along a single trajectory, while a classical Lyapunov exponent for the string measures the rate at which nearby trajectories separate \cite{PandoZayas2010,Cubrovic2019}.}

{Infalling momentum has appeared in several descriptions of quantum growth. Early work related it to operator size \cite{Susskind2018,BrownFalling2018,SusskindZhaoMomentum}, which measures how many elementary constituents participate in an evolving operator \cite{RobertsSize,QiSize}. Holographic complexity has also been associated with maximal spatial volume and with the action of a Wheeler--DeWitt patch \cite{Stanford2014,BrownAction2016}. The gravitational momentum constraint relates the growth of maximal volume to momentum flux \cite{BarbonProof,BarbonGeneral}. For thermofield double states in solvable models, Krylov spreading itself can measure the length of a two-sided wormhole \cite{StateBulkLength,HellerSine}. For a local excitation, the quantity of interest here is the momentum carried by the probe. Its relation to the boundary spread rate depends on the bulk observer \cite{LiTianObservers2025}. In a local joining quench it is the momentum at the tip of a brane that enters this relation \cite{StateLocalQuench}.}

{The accuracy of a momentum description depends on the excitation and the geometry. For a smeared boundary operator, the agreement with bulk momentum varies with the smearing scale \cite{AguilarSmearing2025}. In higher-dimensional black holes the prescription can reproduce the quadratic onset and the near-horizon exponential while differing from boundary expectations at higher orders in the short-time expansion \cite{Fan2024}. For a local excitation with net momentum on a cylinder, matching the quadratic growth leaves a discrepancy at fourth order \cite{StateNetMomentum}. In global AdS$_3$, a particle on a circular geodesic has zero radial momentum throughout its orbit, yet the spread complexity of the dual state varies with time \cite{QianLiTian2026}. These examples motivate an independent boundary test of the bulk prescription \cite{LiTianComments2026}.}

{A particle can carry axial momentum even when its radial and polar velocities vanish. Eliminating the cyclic azimuthal velocity at fixed $P_\phi$ keeps that charge in the effective potential \cite{ref5,ChatzisFixed2026}. The Routhian prescription has also been applied to rotating asymptotically Lifshitz black branes  \cite{Bravo-Gaete:2026gez}, where frame dragging renders purely radial motion non-geodesic.
Motion in internal directions can then affect the predicted spreading rate \cite{FatemiSYMHolo,FatemiQuivers,FatemiSixD}. Confining geometries provide examples in which successive radial turns produce oscillations sensitive to the confinement scale \cite{FatemiConfining,FatemiConfinementScales,ChatzisMultiSoliton}. Turning trajectories on the Coulomb branch also give oscillatory behavior \cite{ZoakosCoulomb2026}. For strings, the direction of extension matters. A string stretched along a boundary direction can oscillate in confining backgrounds \cite{NongmaithemParticleString}, while a string wound on an internal circle of fixed proper length can fall as an effective massive particle \cite{ChatzisBranes2026}. The closed string considered here winds around an azimuthal circle whose circumference changes during infall.}

{Taub--NUT--AdS$_4$ allows us to compare the two probes in a geometry where the release angle has a physical effect. The Newman--Unti--Tamburino (NUT) parameter $n$ couples time to the azimuthal angle \cite{Taub1951,Newman1963,Misner1963,Clarkson:2005mc}. We use the Lorentzian chart with $\beta=1$, which places the Misner string on the axis $\theta=0$ \cite{ref1,Hennigar2019}. Previous studies have examined the thermodynamics of NUT-charged geometries \cite{Bordo2019tyh,Liu2023uqf,Liu2022wku,Awad2023lyt,Chen2024knw,KhodamMohammadi2008hww}, boundary vorticity and quasinormal modes \cite{Kalamakis2020aaj,Leigh2012,Cano2021qzp,Kalamakis2025daq}, and transport in the dual theory \cite{Khan:2025fne,Khan:2026kcs}. Misner charges also enter calculations of complexity from the gravitational action \cite{Bordo2019tyh,Jiang2019,Chen2023eio}, and orbital instabilities have been studied through their Lyapunov exponents \cite{He:2023dcz,Chen:2023wph}. The effect on infall can be read directly from the particle's angular potential. It contains the combination $P_\phi-E\omega(\theta)$, with $\omega(\theta)=2n(\cos\theta+\beta)$ and conserved energy $E$ \cite{Hackmann2009,Kagramanova2010}. This combination distinguishes initial positions reflected across the equator. The wound string feels the same geometry through its circumference. Since azimuthal circles can become timelike \cite{Astefanesei2005,Clement2015}, we verify $g_{\phi\phi}>0$ along the string trajectory except at the isolated collapse points.}

{Stationary strings in Kerr--NUT geometries admit exact world sheets \cite{Kubiznak2008,Boos2018}. Circular strings in AdS can also contract and oscillate \cite{LarsenSanchez1994,deVega1995}. Perturbations of a contracting string have their own dynamics \cite{Larsen1994Perturb}, and their quantum spreading near a Schwarzschild horizon has been related to particle production \cite{LiCircularFluctuations2026}. We follow the classical motion of the loop as a whole.} We adopt the proposal $\dot C=P_\rho$ \cite{ref2,ref5}, where $P_\rho$ is the magnitude of the proper momentum associated with radial and polar motion. {For each probe we compare two release angles reflected across the equator, keeping the initial radius fixed and the initial radial and polar velocities zero. NM denotes the release nearer the Misner string and FM the one farther away. The prescribed rate starts at zero and $C$ initially grows quadratically. At $n=0$ reflection gives the same $P_\rho(t)$ and $C(t)$ for each pair.}

{Section~2 shows how the particle histories separate at $n=0.2$. Even at fixed $P_\phi$, the two release angles can give different energies and different angular barriers to infall. The NM particle initially gains proper momentum faster at both values of $P_\phi$ studied. At $P_\phi=20$ the rates cross twice. The interval of faster FM growth reduces the difference in accumulated complexity. Even at the second rate crossing, $C_{\rm NM}$ is still larger, and it stays larger for the rest of the common evolution. At $P_\phi=0$ the larger angular barrier slows NM, and FM enters the near-horizon region first. FM overtakes NM in proper momentum and only later in accumulated complexity, once its excess momentum compensates for the earlier NM lead.}

{The reflected strings in Section~3 begin with equal energies. At $n=0.2$ the FM string falls directly inward, while the NM string turns outward before resuming infall. At a radial turn its polar motion keeps $P_\rho$ positive. Collapse occurs when the wound circle shrinks to a point at the regular axis. The loop retains its energy at this finite radius outside the horizon, and $P_\rho$ stays finite and positive. Complexity therefore continues to grow through collapse.}

{In Section~4 we compare the rates at equal exterior times, releasing the string at the same positions as the $P_\phi=20$ particle with the same initial radial and polar velocities. At a given release position, the particle energy depends on its mass and axial momentum, while the string energy depends on its tension and release configuration. At the matched NM position the string collapses during uninterrupted infall, and the string-to-particle rate ratio remains smooth through collapse. At late times the rates of both probes grow as $e^{2\pi T_H t}$, where $T_H$ is the Hawking temperature. This common factor cancels in the ratio. Its limiting value therefore retains information about the probe energies and their paths to the horizon. We conclude in Section~5 by summarizing the particle and string results and outlining a possible boundary test of the proper-momentum proposal.}

\section{Krylov complexity of a local operator in the dual theory of TNAdS}
\label{sec:particle}
{Equatorial reflection maps an infalling particle in Schwarzschild--AdS to a trajectory with the same radial motion and proper momentum. In Taub--NUT--AdS the coupling between time and azimuth depends on the polar angle. To study its effect, we compare two particles released from the same radius at reflected polar angles, one nearer to the Misner string and one farther away. Both have the same axial momentum $P_\phi$ and vanishing initial radial and polar velocities. Under these conditions the NUT coupling can give the two particles different conserved energies and different angular contributions to the radial potential.}

{For a class of locally excited states in AdS$_3$/CFT$_2$, the rate of spread complexity is proportional to the proper radial momentum of a bulk particle \partcite{ref2}{14}. The fixed-charge prescription extends this relation to a probe with conserved angular momentum \partcite{ref5}{34}. We apply it to a test particle in Taub--NUT--AdS$_4$, neglecting backreaction. The radial and polar momenta together determine the proposed instantaneous growth rate. Its integral from release gives the accumulated complexity at a common exterior time.}

\subsection{Particle dynamics and the fixed-charge prescription}
\label{sec:s2_dynamics}
We use the Taub--NUT--AdS$_4$ metric \partcite{ref1}{49}
\begin{equation}
 ds^2=-f(r)\bigl[dt-\omega(\theta)d\phi\bigr]^2
 +\frac{dr^2}{f(r)}+\Sigma(r)\bigl(d\theta^2+\sin^2\theta\,d\phi^2\bigr),
 \label{eq:metric}
\end{equation}
where
\begin{align}
 f(r)&=\frac{r^2-2Mr-n^2+l^{-2}(r^4+6n^2r^2-3n^4)}{r^2+n^2},
 \label{eq:f}\\
 \Sigma(r)&=r^2+n^2,\qquad \omega(\theta)=2n(\cos\theta+\beta).
 \label{eq:definitions}
\end{align}
Here $M$ is the mass parameter, $n$ is the NUT charge, and $\ell$ is the AdS length. For $n\ne0$, the parameter $\beta$ determines the location of the Misner string. For $\beta=1$, the string lies along $\theta=0$, whereas for $\beta=-1$, it lies along $\theta=\pi$. For $\beta=0$, Misner strings are present at both poles. We use $\beta=1$ in the following analysis.\footnote{We also repeated the particle calculation with $\beta=-1$ and $P_\phi=-20,0$. Under the reflection $\theta\to\pi-\theta$, $\phi\to-\phi$, each trajectory has the same radial motion, proper momentum magnitude, and accumulated complexity as its counterpart for $\beta=1$ and $P_\phi=20$. Since the Misner string now lies along $\theta=\pi$, the near-string (NM) trajectory starts at $\theta_0=0.73\pi$, and the far-string (FM) trajectory starts at $\theta_0=0.27\pi$.} In particular,
\begin{equation}
 g_{t\phi}=f\omega,\qquad g_{\phi\phi}=\Sigma\sin^2\theta-f\omega^2 .
 \label{eq:metric_components}
\end{equation}
{In the exterior, $f>0$. For $0<\theta<\pi$ we require $g_{\phi\phi}>0$, so that circles generated by $\partial_\phi$ are spacelike. Section~\ref{sec:s2_radial} checks this condition and discusses the regular axis reached by one trajectory.} With $t$ as the world-line parameter, the particle Lagrangian is
\begin{equation}
 L=-m\sqrt{f-\dot r^2/f-\Sigma\dot\theta^2-g_{\phi\phi}\dot\phi^2-2f\omega\dot\phi}.
 \label{eq:L}
\end{equation}
{Axial symmetry conserves $P_\phi=\partial L/\partial\dot\phi$, while $\dot\phi$ varies along the orbit. The partial Legendre transform $R=L-P_\phi\dot\phi$ eliminates the azimuthal velocity at fixed axial momentum \partcite{ref5}{34}. On the future-directed timelike branch, the relation between $P_\phi$ and $\dot\phi$ gives}
\begin{equation}
 \dot\phi=\Omega+
  \frac{P_\phi\sqrt{f^2\omega^2-g_{\phi\phi}(\dot r^2/f+\Sigma\dot\theta^2-f)}}
       {g_{\phi\phi}\sqrt{m^2g_{\phi\phi}+P_\phi^2}}.
 \label{part:eq6}
\end{equation}
{Substitution in $R$ gives}
\begin{equation}
 R=-\frac{M_J}{g_{\phi\phi}}\sqrt{f\Sigma\sin^2\theta-
 g_{\phi\phi}\bigl(\dot r^2/f+\Sigma\dot\theta^2\bigr)}-P_\phi\Omega .
 \label{part:eq7}
\end{equation}
Here $J\equiv P_\phi$ denotes the fixed axial angular momentum in $M_J$. We define
\begin{equation}
 M_J(r,\theta)=\sqrt{m^2g_{\phi\phi}+P_\phi^2},\qquad \Omega(r,\theta)=-\frac{f\omega}{g_{\phi\phi}}.
 \label{eq:MJ_Omega}
\end{equation}
Differentiation with respect to the remaining velocities yields
\begin{equation}
 P_r=\frac{M_J\dot r}{f\sqrt{f\Sigma\sin^2\theta-g_{\phi\phi}\dot\rho^2}},
 \qquad P_\theta=\frac{M_J\Sigma\dot\theta}{\sqrt{f\Sigma\sin^2\theta-g_{\phi\phi}\dot\rho^2}} .
 \label{part:eq9}
\end{equation}
The proper length along the $(r,\theta)$ trajectory is
\begin{equation}
 d\rho^2=\frac{dr^2}{f}+\Sigma\,d\theta^2,\qquad
 \dot\rho=\sqrt{\dot r^2/f+\Sigma\dot\theta^2}.
 \label{eq:proper_length}
\end{equation}
The Routhian becomes
\begin{equation}
 R=-\frac{M_J}{\sqrt{g_{\phi\phi}}}\sqrt{\frac{f\Sigma\sin^2\theta}{g_{\phi\phi}}-\dot\rho^2}-P_\phi\Omega .
 \label{eq:routhian}
\end{equation}
The effective mass coefficient for radial and polar motion is
\begin{equation}
 \frac{M_J}{\sqrt{g_{\phi\phi}}}=\sqrt{m^2+\frac{P_\phi^2}{g_{\phi\phi}}}.
 \label{eq:reduced_mass}
\end{equation}
{At nonzero $P_\phi$, the contribution of axial motion to the effective mass depends on position through $g_{\phi\phi}$. For $P_\phi=0$, the coefficient reduces to the particle's rest mass $m$, yet Eq.~\eqref{part:eq6} gives $\dot\phi=\Omega$. Frame dragging can therefore produce azimuthal motion even for a particle with zero axial momentum.}

We use the sign convention
\begin{equation}
 H_R=R-P_r\dot r-P_\theta\dot\theta=-E ,
 \label{eq:energy_convention}
\end{equation}
so $H_R$ is the negative of the canonical Hamiltonian. The additional conserved quantity is the angular separation constant
\begin{equation}
 K=P_\theta^2+V(\theta),\qquad
 V(\theta)=\frac{[P_\phi-\omega(\theta)E]^2}{\sin^2\theta}.
 \label{eq:K}
\end{equation}
The constant $K$ measures the angular part of the motion. Appendix~\ref{app:reduction} proves $dK/d\tau=0$, where $\tau$ is proper time. The condition $K\ge V(\theta)$ sets the allowed polar range, with equality at a polar turning point. For $n=0$, $K$ equals the squared orbital angular momentum. Its contribution to radial motion follows from
\begin{equation}
 m^2\left(\frac{dr}{d\tau}\right)^2=E^2-f(r)\left(m^2+\frac{K}{\Sigma(r)}\right).
 \label{eq:K_radial_role}
\end{equation}
The term $fK/\Sigma$ is the angular contribution to the radial potential. {For given $E$ and $K$, the proper-time radial velocity thus depends on $r$ alone. At nonzero $n$, the conversion from proper time to the exterior time $t$ also depends on the polar angle.} With dots denoting derivatives with respect to $t$, the infalling trajectory obeys
\begin{align}
 \dot r&=-\frac{f^{3/2}\Sigma\sin^2\theta}{E\Sigma\sin^2\theta+f\omega\mathcal{R}(\theta)}
       \sqrt{\frac{E^2-fm^2}{f}-\frac{K}{\Sigma}}, \label{eq:eom_r}\\
 \dot\theta&=\frac{f\sin^2\theta\,P_\theta}{E\Sigma\sin^2\theta+f\omega\mathcal{R}(\theta)},\label{eq:eom_theta}\\
 \dot\phi&=\frac{f\mathcal{R}(\theta)}{E\Sigma\sin^2\theta+f\omega\mathcal{R}(\theta)},\label{eq:eom_phi}
\end{align}
where
\begin{equation}
 \mathcal{R}(\theta)=P_\phi-E\omega(\theta). \label{part:eq19}
\end{equation}
{Frame dragging enters both the polar potential and the azimuthal velocity through $\mathcal R(\theta)$ \partcite{Khan:2025fne}{50}. The angular first integral fixes the magnitude $|P_\theta|=\sqrt{K-V(\theta)}$, and Eq.~\eqref{eq:force} determines the evolution of the signed polar momentum. The negative branch in Eq.~\eqref{eq:eom_r} describes infall.}

The momentum conjugate to $\dot\rho$ is
\begin{equation}
 P_\rho=\bigg| \frac{\partial R}{\partial\dot\rho}\bigg|=\sqrt{fP_r^2+\frac{P_\theta^2}{\Sigma}}
      =\sqrt{\frac{E^2}{f}-m^2-\frac{\mathcal{R}^2(\theta)}{\Sigma\sin^2\theta}} .
 \label{eq:Prho}
\end{equation}
{Thus $P_\rho$ measures the magnitude of the proper momentum along the projected $(r,\theta)$ path. We adopt the proposal}
\begin{equation}
 \frac{dC}{dt}=P_\rho,\qquad C(0)=0. \label{eq:prescription}
\end{equation}
{Release with $\dot r=\dot\theta=0$ gives $P_\rho(0)=0$ even for nonzero $\dot\phi(0)$. The proposed rate therefore vanishes initially, consistent with unitary Krylov evolution \partcite{ref5}{34}. The initial radial and polar accelerations determine its subsequent rise.}

\subsection{Release conditions and particle trajectories}
\label{sec:s2_radial}
The numerical comparison fixes
\begin{equation}
 M=0.5,\qquad l=1,\qquad m=1,\qquad r_{UV}=20,\qquad \beta=1,
 \label{eq:parameters}
\end{equation}
with $n=0$ or $0.2$. We release both particles from $r_{UV}$ with zero radial and polar velocities,
\begin{equation}
 r(0)=r_{UV},\qquad \theta(0)=\theta_0,\qquad
 \dot r(0)=\dot\theta(0)=0 .
 \label{eq:release}
\end{equation}
{The largest root of $f(r_h)=0$ in Eq.~\eqref{eq:f} gives the outer horizon radius,}
\begin{equation}
 r_h=0.645509\quad\text{for }n=0.2,\qquad r_h=0.682328\quad\text{for }n=0.
 \label{part:horizon}
\end{equation}
{For $\beta=1$, we denote the release nearer the Misner string, at $\theta_0=0.27\pi$, by NM and the farther release, at $\theta_0=0.73\pi$, by FM. The labels refer to the initial positions. Both particles have the same $P_\phi$, and Eq.~\eqref{eq:eom_phi} determines their initial azimuthal velocities. Since $\phi$ is cyclic, the choice of $\phi(0)$ has no effect on $r(t)$, $\theta(t)$ or $C(t)$.}

At release, the energy and separation constant are
\begin{equation}
\begin{aligned}
 E&=\frac{M_J(r_{UV},\theta_0)\sqrt{f(r_{UV})\Sigma(r_{UV})}\,\sin\theta_0-
 P_\phi f(r_{UV})\omega(\theta_0)}
 {\Sigma(r_{UV})\sin^2\theta_0-f(r_{UV})\omega^2(\theta_0)},\\
 K&=V(\theta_0)=\frac{\mathcal{R}^2(\theta_0)}{\sin^2\theta_0}.
\end{aligned}
\label{eq:Einit}
\end{equation}
{The two reflected release angles have the same $\sin\theta_0$. Their energies differ at nonzero $n$ through $\omega(\theta_0)$ and its contribution to $g_{\phi\phi}$ in $M_J$. The resulting value of $\mathcal R(\theta_0)=P_\phi-E\omega(\theta_0)$ fixes $K$, which enters the radial potential through Eq.~\eqref{eq:K_radial_role}.}
\paragraph{{Bound on $P_\phi$.}}
{For the particle to reach the horizon, its release energy must allow it to pass any inner maximum of the radial potential $U(r)=f(r)[m^2+K/\Sigma(r)]$. At release $dr/d\tau=0$, so Eq.~\eqref{eq:K_radial_role} gives}
\begin{equation}
 E^2=U(r_{\rm UV})=f(r_{UV})\left(m^2+\frac{K}{\Sigma(r_{UV})}\right).
 \label{part:potential}
\end{equation}
{At the critical angular constant $K_c$, the maximum at $r_c$ just reaches the release energy. The conditions $U(r_c)=U(r_{\rm UV})$ and $U'(r_c)=0$ determine $r_c$ and}
\begin{equation}
 K_c=m^2\frac{f(r_{\rm UV})-f(r_c)}
 {f(r_c)/\Sigma(r_c)-f(r_{\rm UV})/\Sigma(r_{\rm UV})}.
 \label{part:Kcritical}
\end{equation}
{An inward trajectory can pass the barrier when}
\begin{equation}
 K<K_c .
 \label{part:capture}
\end{equation}
{Substitution of the release values in Eq.~\eqref{eq:Einit} gives the corresponding bound on the axial momentum,}
\begin{equation}
\begin{gathered}
 \frac{\omega(\theta_0)M_J(r_{UV},\theta_0)\sqrt{f(r_{UV})\Sigma(r_{UV})}
       -g_{\phi\phi}(r_{UV},\theta_0)\sqrt{K_c}}{\Sigma(r_{UV})\sin\theta_0}
 <P_\phi<\\
 \frac{\omega(\theta_0)M_J(r_{UV},\theta_0)\sqrt{f(r_{UV})\Sigma(r_{UV})}
       +g_{\phi\phi}(r_{UV},\theta_0)\sqrt{K_c}}{\Sigma(r_{UV})\sin\theta_0}.
\end{gathered}
 \label{part:Jbounds}
\end{equation}
For $M=0.5$, $l=m=1$, and $r_{\rm UV}=20$, the numerical values are
\begin{equation}
 K_c\simeq\begin{cases}
 2733,&n=0,\\
 1952,&n=0.2 .
 \end{cases}
 \label{part:Kvalues}
\end{equation}
{Table~\ref{part:tab1} gives the resulting intervals for $\beta=1$, where $\omega(\theta)=2n(1+\cos\theta)$.}
\begin{table}[H]
\centering\small
\begin{tabular}{ccc}
\toprule
$n$ & $\theta_0$ & Allowed range of $P_\phi$ \\
\midrule
$0$ & $0.27\pi$ & $-39.21<P_\phi<39.21$ \\
$0$ & $0.73\pi$ & $-39.21<P_\phi<39.21$ \\
$0.2$ & $0.27\pi$ & $-0.87<P_\phi<{65.42}$ \\
$0.2$ & $0.73\pi$ & $-26.56<P_\phi<39.72$ \\
\bottomrule
\end{tabular}
\caption{{Range of $P_\phi$ for radial infall to the horizon under the release conditions in Eqs.~\eqref{eq:parameters}--\eqref{eq:release}. The bounds are rounded to two decimal places.}}
\label{part:tab1}
\end{table}

{At $n=0$, $\omega=0$ and the capture interval is symmetric about $P_\phi=0$. At $n=0.2$, the shift $E\omega(\theta_0)$ makes the interval asymmetric and different for the two releases. Within each interval there is a frame-locking value of $P_\phi$ at which the initial azimuthal velocity vanishes,}
\begin{equation}
 \mathcal{R}(\theta_0)=P_\phi-\omega(\theta_0)E=0 .
 \label{part:lock}
\end{equation}
{At frame locking the particle has $K=0$. For $n=0.2$, the first integer momenta above $P_{\phi,\mathrm{lock}}^{\mathrm{FM}}$ and $P_{\phi,\mathrm{lock}}^{\mathrm{NM}}$ are $2.7$ and $13.31$, respectively. Of the charges examined numerically over $0\leq P_\phi\leq39$, we consider $P_\phi=20$ and $P_\phi=0$. The former lies above both locking values and the latter below both.\footnote{{For $0\leq P_\phi\leq 2.71$, the behaviour of the proper momentum
$P_\rho$ is qualitatively similar to that of the $P_\phi=0$
case, For
$2.71<P_\phi\leq39$, the evolution of $P_\rho$ remains
qualitatively similar to that of the $P_\phi=20$ case.}}}

\paragraph{$P_\phi=20$ case.}
{For $f>0$ and $0<\theta<\pi$, the requirement $g_{\phi\phi}>0$ in the $\beta=1$ geometry takes the form}
\begin{equation}
 \tan^2\!\left(\frac{\theta}{2}\right)>\frac{4n^2f(r)}{\Sigma(r)} .
 \label{eq:positivity}
\end{equation}
{Equation~\eqref{eq:positivity} requires $\theta_0>\theta_{0c}\simeq0.24254\pi$ at $n=0.2$ and $r_{UV}=20$. Both release positions satisfy this bound. Figure~\ref{appfig:metric20} shows that the azimuthal circles remain spacelike along both $P_\phi=20$ trajectories. Table~\ref{tab:particle} gives the corresponding $E$, $K$ and coordinate time at the common cutoff $r-r_h=10^{-5}$. The horizon itself is approached only as $t\to\infty$.}

\begin{table}[H]
\centering\small
\begin{tabular}{|c|c|r|r|r|}
\toprule
$n$ & $\theta_0/\pi$ & $E$ & $K=P_\theta^2+\mathcal{R}^2(\theta)/\sin^2\theta$ & $t$ at $r=r_h+10^{-5}$ \\
\midrule
$0$   & $0.27$ & $33.3697$ & $710.901$ & $4.88758$ \\
$0$   & $0.73$ & $33.3697$ & $710.901$ & $4.88758$ \\
$0.2$ & $0.27$ & $21.4480$ & $58.7045$ & $4.40347$ \\
$0.2$ & $0.73$ & $29.3097$ & $456.642$ & $4.75456$ \\
\bottomrule
\end{tabular}
\caption{Conserved energy, angular constant, and cutoff times for Eqs.~\eqref{eq:parameters}--\eqref{eq:release} { at $P_\phi=20$}.}
\label{tab:particle}
\end{table}

\begin{figure}[H]
\centering
{\includegraphics[width=0.48\textwidth]{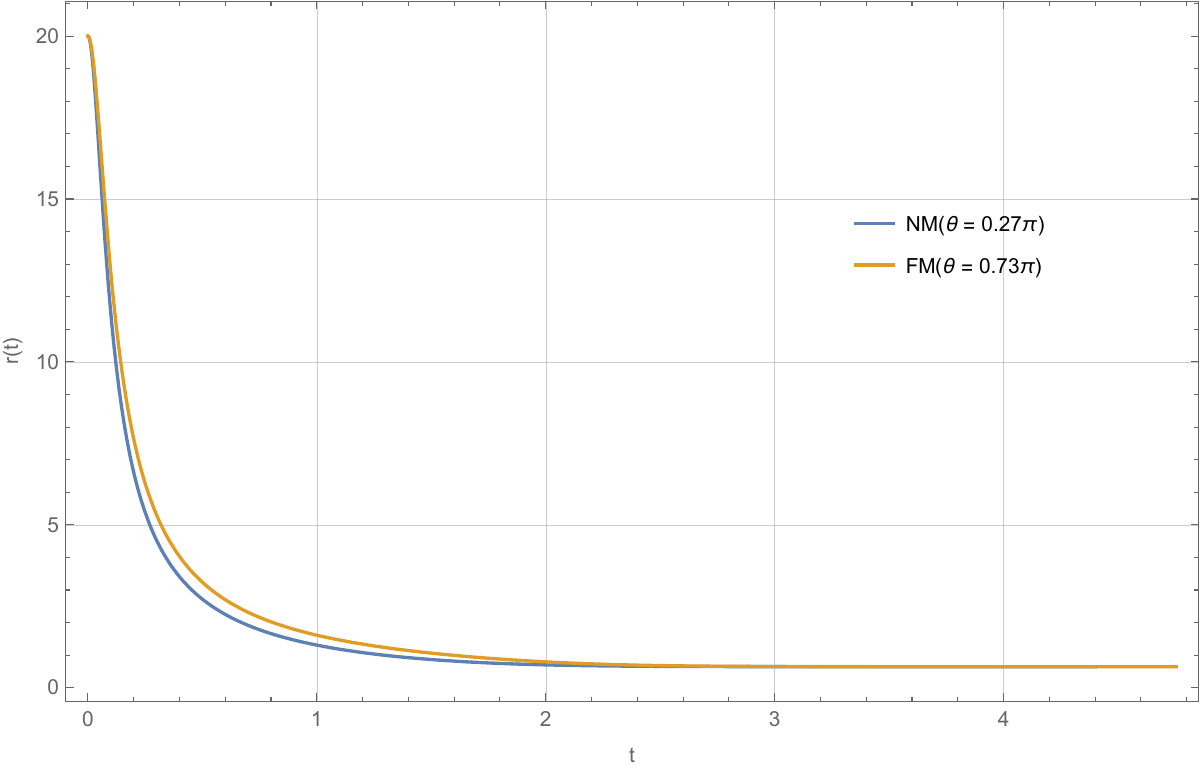}}
\hfill
{\includegraphics[width=0.48\textwidth]{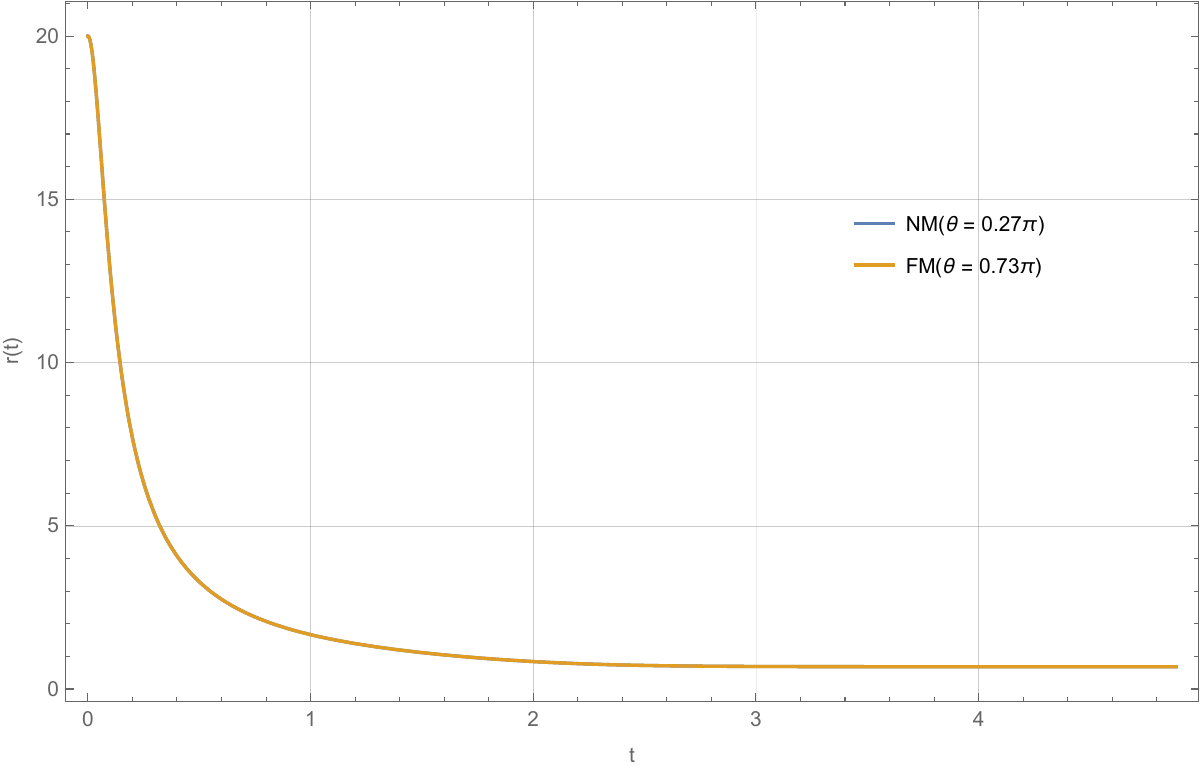}}
\caption{Radial coordinate $r(t)$ for (a) $n=0.2$ and (b) $n=0$. {The NM and FM particles start at $\theta_0=0.27\pi$ and $0.73\pi$, respectively, with $P_\phi=20$ and the release conditions of Eqs.~\eqref{eq:parameters}--\eqref{eq:release}.}}
\label{part:fig1}
\end{figure}
\FloatBarrier
{At $n=0$, reflection preserves $E$ and $K$. The radial potentials are identical, and the two curves coincide in Figure~\ref{part:fig1}(b). At $n=0.2$, FM has both the larger release energy and the larger angular separation constant (Table~\ref{tab:particle}). Its larger $K$ raises the angular {barrier} contribution $fK/\Sigma$ to the radial potential. Figure~\ref{part:fig1}(a) shows the resulting ordering in exterior time. NM reaches the common cutoff radius first.}

\begin{figure}[H]
\centering
{\includegraphics[width=0.48\textwidth]{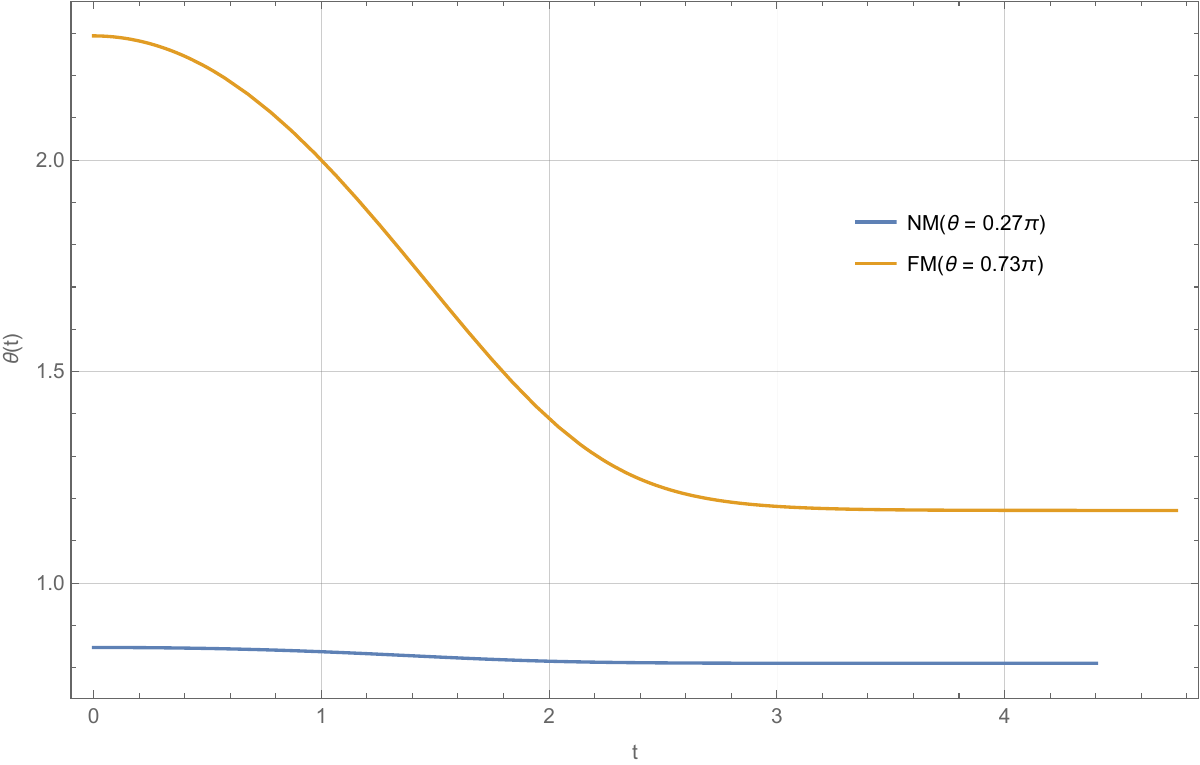}}
\hfill
{\includegraphics[width=0.48\textwidth]{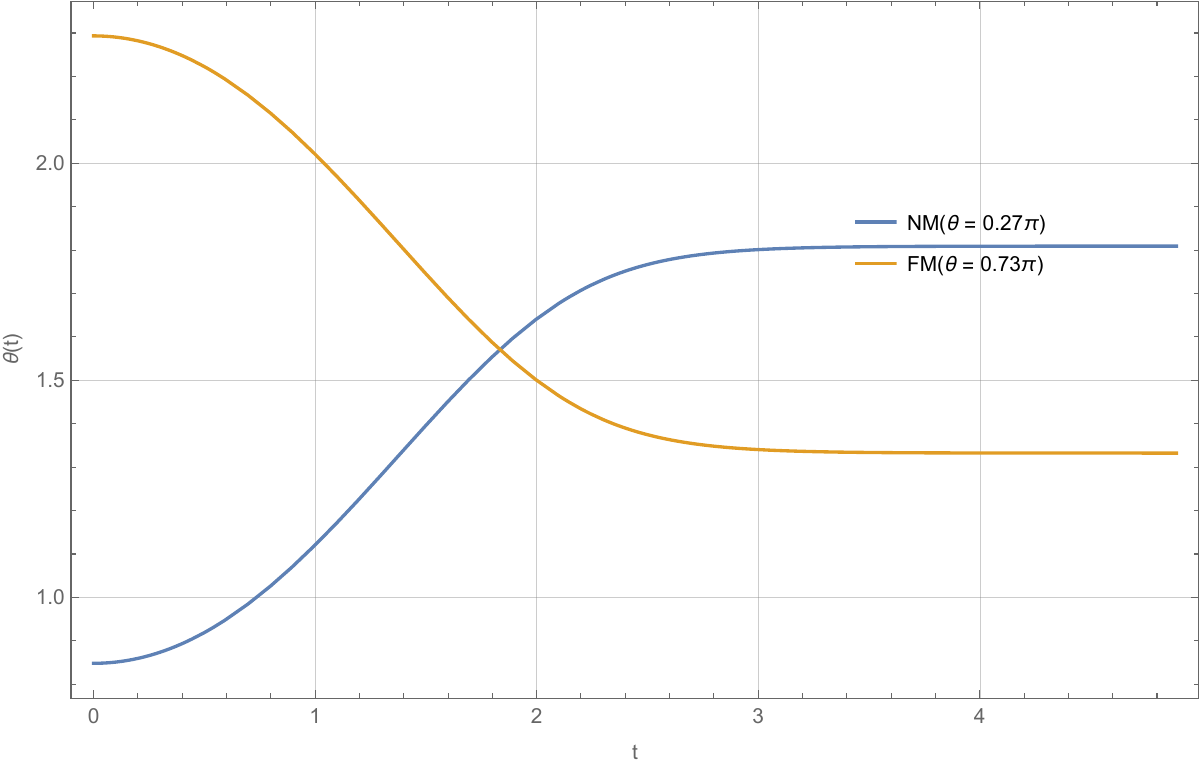}}
\caption{Polar angle $\theta(t)$ in radians for (a) $n=0.2$ and (b) $n=0$. {The trajectories are those of Figure~\ref{part:fig1}.}}
\label{part:fig2}
\end{figure}
{Figure~\ref{part:fig2} shows the corresponding polar motion. At $n=0$, the relation $\theta_{\rm NM}(t)+\theta_{\rm FM}(t)=\pi$ holds throughout the infall, including after the particles cross the equator. At $n=0.2$, both angles initially decrease. NM remains close to its release angle and approaches $0.258\pi$, while FM crosses the equator and approaches $0.373\pi$. The initial deflections follow from the angular force obtained by differentiating $V(\theta)$ at fixed $E$ and $P_\phi$,}
\begin{equation}
\begin{aligned}
 \dot P_\theta&=\frac{f\sin^2\theta}{E\Sigma\sin^2\theta+f\omega\mathcal{R}(\theta)}\,F_\theta,\\
 F_\theta&=-\frac12 V'(\theta)
 =\frac{\mathcal{R}^2(\theta)\cos\theta}{\sin^3\theta}
  -\frac{2nE\mathcal{R}(\theta)}{\sin\theta}.
\end{aligned}
\label{eq:force}
\end{equation}
{The first term in $F_\theta$ arises from the factor $1/\sin^2\theta$ in $V$. The second arises from the NUT coupling through $\omega(\theta)$. At $n=0.2$ the two terms partly cancel at the NM release and have the same sign at the FM release (Figure~\ref{appfig:force20}). FM consequently undergoes a larger initial polar deflection. Near the horizon the factors multiplying $P_\theta$ and $F_\theta$ in Eqs.~\eqref{eq:eom_theta} and \eqref{eq:force} vanish with $f$. The plateaus in $\theta(t)$ follow from this slowing in exterior time.}

\paragraph{{$P_\phi=0$ case.}}
{For $P_\phi=0$, Table~\ref{part:tab3} gives the release energy, angular constant and coordinate time at the common cutoff $r-r_h=10^{-4}$. 
\begin{table}[H]
\centering\small
\begin{tabular}{|c|c|r|r|r|}
\toprule
$n$ & $\theta_0/\pi$ & $E$ & $K=P_\theta^2+\mathcal{R}^2(\theta)/\sin^2\theta$ & { $t$ at $r=r_h+10^{-4}$} \\
\midrule
$0$   & $0.27$ & $20.0237$ & $0$       & $3.23249$ \\
$0$   & $0.73$ & $20.0237$ & $0$       & $3.23249$ \\
$0.2$ & $0.27$ & $43.3973$ & $1478.08$ & $4.42618$ \\
$0.2$ & $0.73$ & $20.3645$ & $13.5275$ & $3.09517$ \\
\bottomrule
\end{tabular}
\caption{{Conserved energy, angular constant and final coordinate time for the $P_\phi=0$ trajectories with the release conditions of Eqs.~\eqref{eq:parameters}--\eqref{eq:release}.}}
\label{part:tab3}
\end{table}
\begin{figure}[H]
\centering

\includegraphics[width=.48\linewidth]{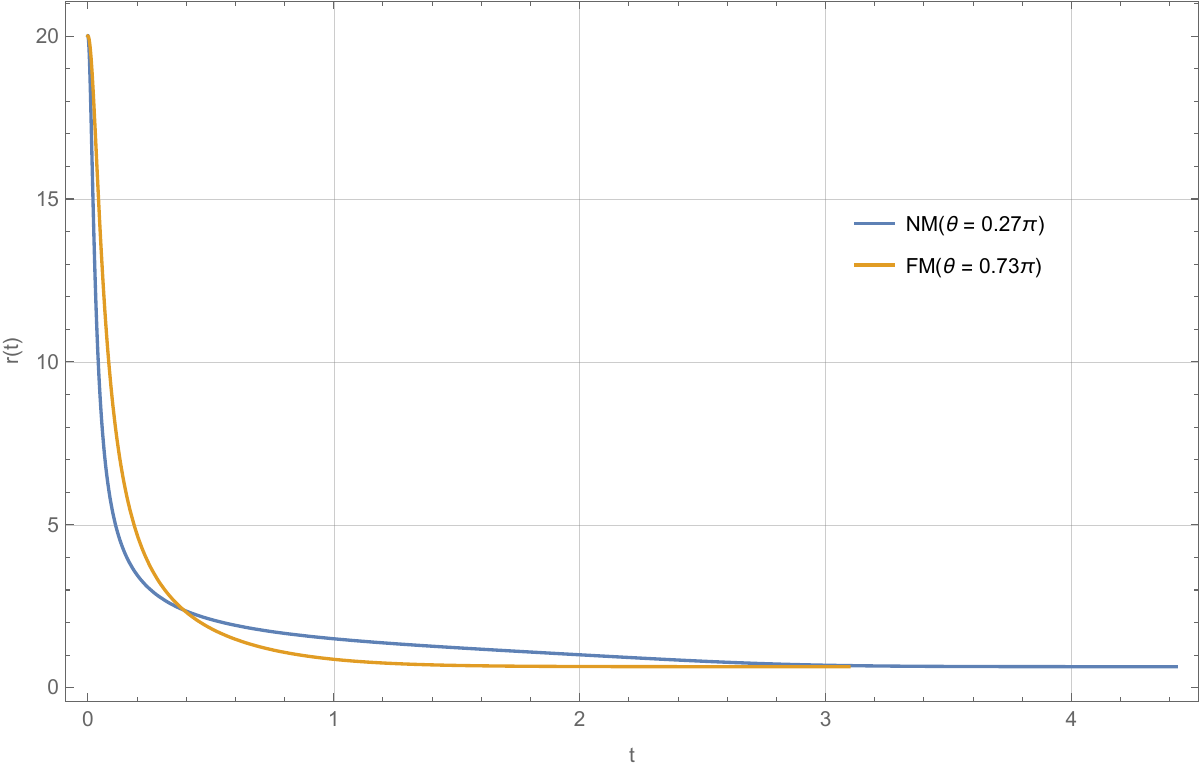}
\includegraphics[width=.48\linewidth]{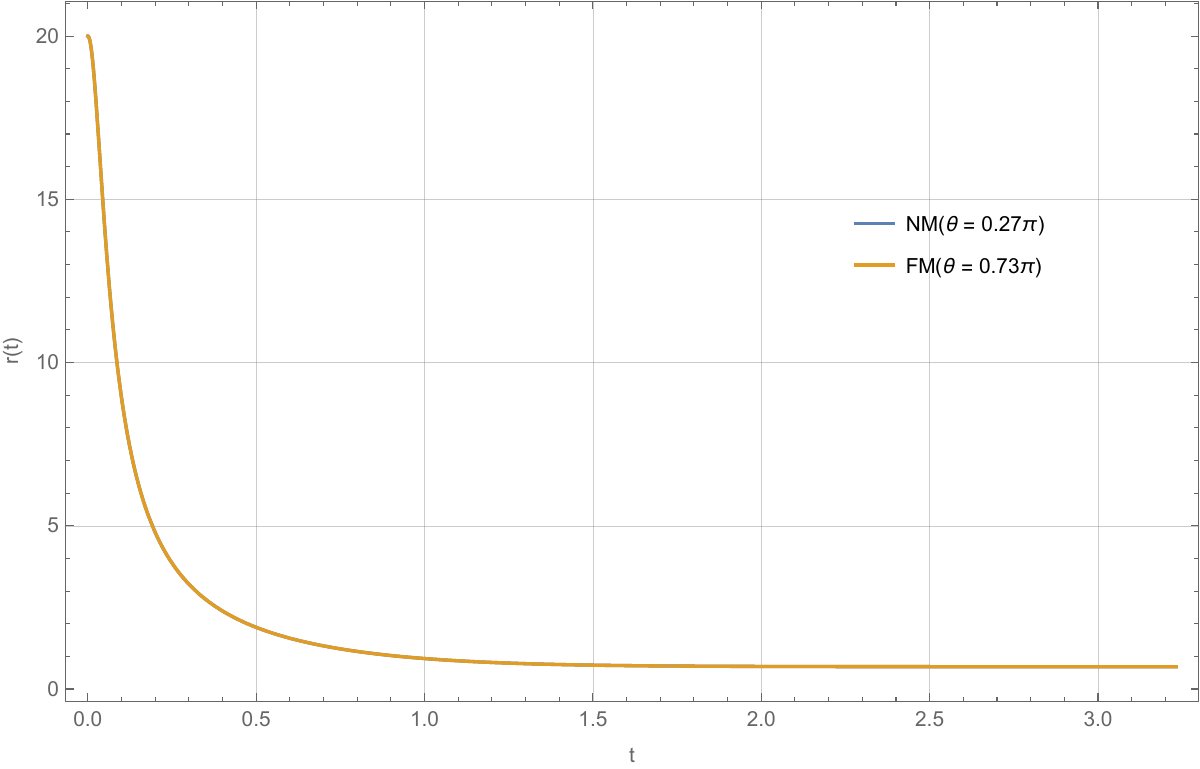}
\caption{Radial coordinate $r(t)$ for (a) $n=0.2$ and (b) $n=0$. {The NM and FM particles have $P_\phi=0$ and the release conditions of Table~\ref{part:tab3}.}}
\label{part:fig3}
\end{figure}
Figure~\ref{part:fig3} compares the radii of the particles at equal exterior times over the interval shared by both trajectories.}
{At $n=0$, zero axial momentum gives $K=0$ for both releases, and the particles follow identical radial trajectories. At $n=0.2$, the angular combination at release is $\mathcal R(\theta_0)=-E\omega(\theta_0)$. NM then has the larger $K$ as well as the larger $E$. It initially reaches a smaller radius than FM, but its larger angular {barrier} contribution to the potential slows the subsequent infall. The radial curves cross in Figure~\ref{part:fig3}(a), and FM enters the near-horizon region earlier.}

\begin{figure}[H]
\centering
\includegraphics[width=.48\linewidth]{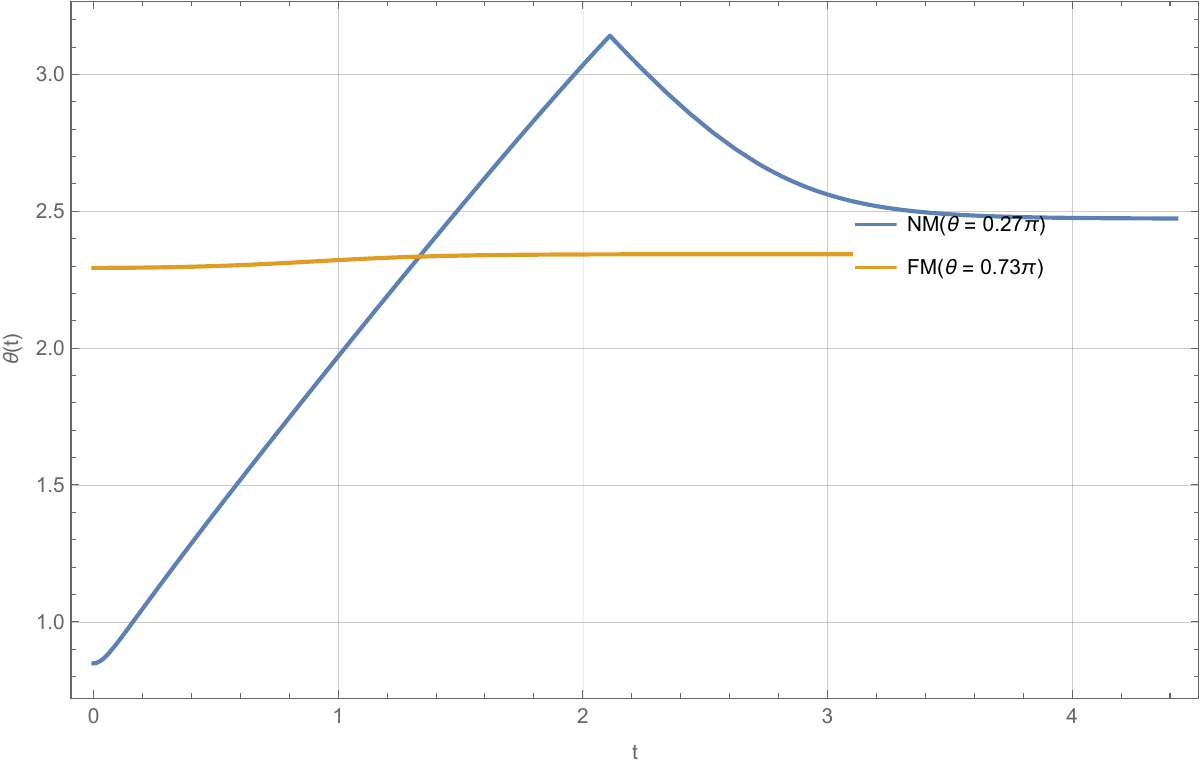}
\includegraphics[width=.48\linewidth]{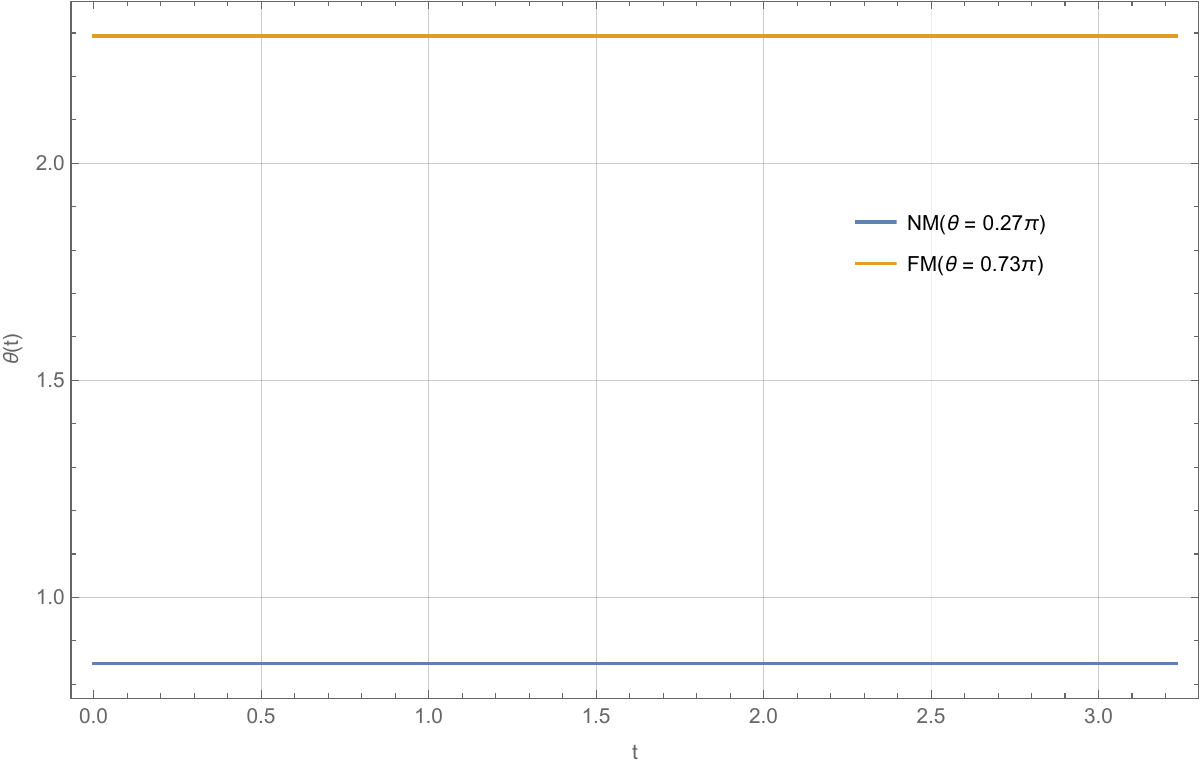}
\caption{{Polar angle in radians along the $P_\phi=0$ trajectories of Figure~\ref{part:fig3}. Panel (a) shows $\theta(t)$ at $n=0.2$, with the angle displayed in $[0,\pi]$. Panel (b) shows $\theta(t)$ at $n=0$.}}
\label{part:fig4}
\end{figure}
\FloatBarrier
{The polar angle remains constant for both particles at $n=0$, where the polar force vanishes. At $n=0.2$, the weaker force on FM produces only a small displacement from $0.73\pi$. The stronger initial force on NM deflects it towards the regular axis at $\theta=\pi$ (Figure~\ref{appfig:force0}). The peak in Figure~\ref{part:fig4}(a) occurs as NM crosses that axis. The azimuthal circle shrinks to a point, and $g_{\phi\phi}/(\Sigma\sin^2\theta)$ tends to one (Figure~\ref{appfig:metric0}). At the crossing $V$ vanishes, so $P_\theta^2=K$ is finite and nonzero. The trajectory continues smoothly across the axis. The polar angle measured in $[0,\pi]$ then decreases and is approximately $0.79\pi$ at the final plotted time.}

\FloatBarrier
\subsection{Proper momentum and accumulated complexity}
\label{sec:s2_complexity}
{The initial radial and polar accelerations determine the first nonzero contribution to $P_\rho$ after release. The proper momentum grows linearly in $t$, and its integral gives a quadratic onset of complexity. For the release conditions in Eq.~\eqref{eq:release},}
\begin{equation}
 P_\rho(t)=P_0t+\mathcal O(t^3),\qquad
 C(t)=\frac{P_0}{2}t^2+\mathcal O(t^4),\qquad t\geq0.
 \label{eq:early}
\end{equation}
{Near the horizon, the gravitational redshift sets the growth law. For a nonextremal outer horizon, finite angular momenta and $\sin\theta_h\ne0$, Appendix~\ref{app:horizon} gives}
\begin{equation}
\begin{aligned}
 r(t)-r_h&\sim C_1e^{-2\kappa t},\qquad \kappa=\frac{f'(r_h)}{2}=2\pi T_H,\\
 P_\rho(t)&=\frac{E}{\sqrt{f'(r_h)C_1}}\,e^{\kappa t}
 \left[1+\mathcal O(e^{-2\kappa t})\right],\qquad C(t)\sim\frac{P_\rho(t)}{\kappa}.
\end{aligned}
\label{eq:late}
\end{equation}
{For a common time origin at release, $C_1$ fixes the leading radial separation from the horizon at a given late time. The exponent $\kappa$ depends only on the background, while the momentum amplitude depends on both $E$ and $C_1$.}

\paragraph{{$P_\phi=20$ case.}}
{At $n=0$, the reflected releases have the same initial slope $P_0=11.9896$. At $n=0.2$, Appendix~\ref{app:release} gives $14.1726$ for NM and $12.0766$ for FM. The NM particle therefore starts with the steeper momentum curve and the larger coefficient of quadratic growth in $C(t)$.}

\begin{figure}[H]
\centering
{\includegraphics[width=0.48\textwidth]{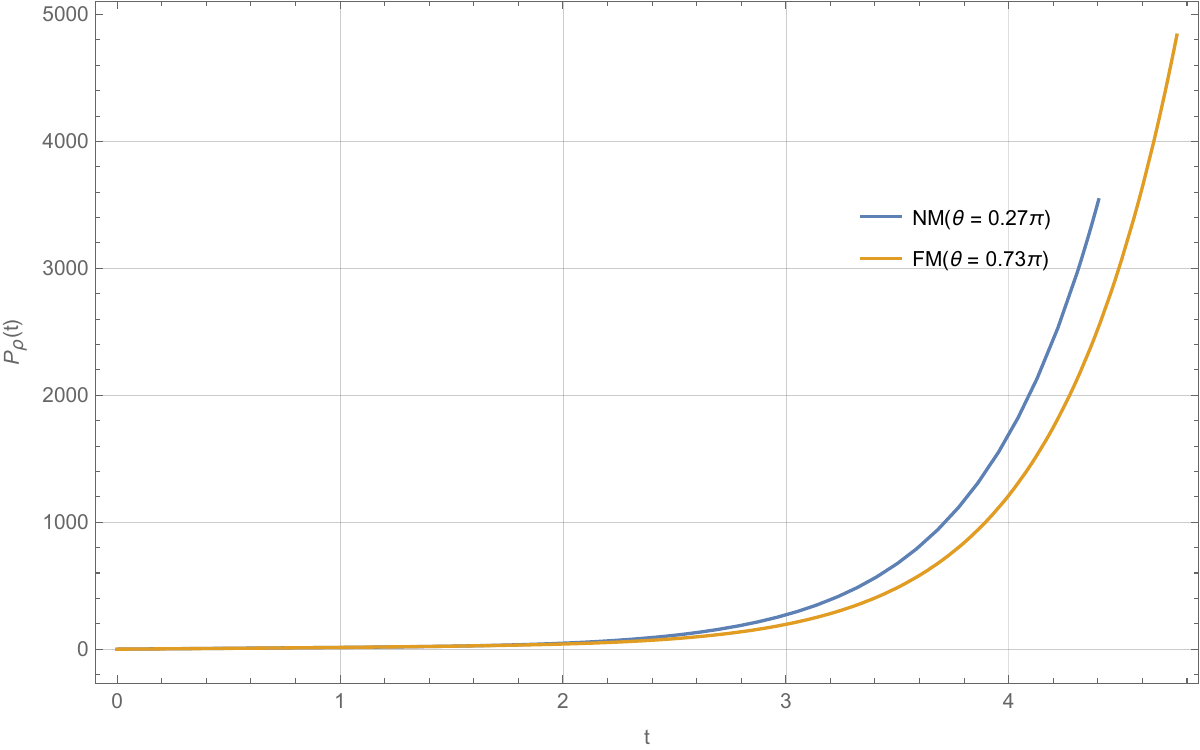}}
\hfill
{\includegraphics[width=0.48\textwidth]{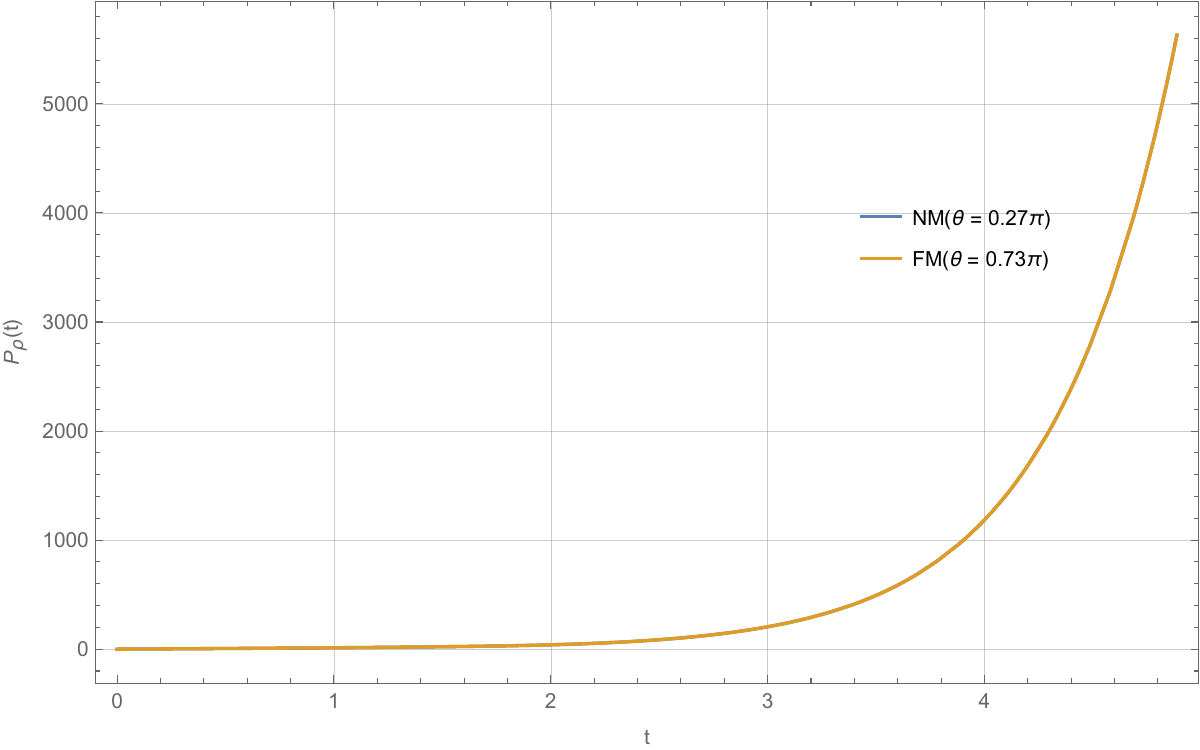}}
\caption{Proper momentum $P_\rho(t)=\dot C(t)$ for (a) $n=0.2$ and (b) $n=0$. {The $P_\phi=20$ trajectories end at $r-r_h=10^{-5}$, at the times in Table~\ref{tab:particle}.}}
\label{part:fig5}
\end{figure}
{Figure~\ref{part:fig5} shows identical rates for the reflected releases at $n=0$. At $n=0.2$ the rates cross twice. FM has the larger $P_\rho$ between the two crossings, and NM has the larger $P_\rho$ on either side after release. Table~\ref{app:equal20} gives the rates at equal times in each interval. In Eq.~\eqref{eq:Prho}, $r(t)$ sets the redshift factor in $E^2/f$, and the angular contribution $\mathcal R^2(\theta)/(\Sigma\sin^2\theta)$ depends on both $r(t)$ and $\theta(t)$. The rate ordering therefore reflects the evolution of both coordinates.}

{At a common late time NM lies closer to the horizon. Its smaller $C_1$ gives a larger amplitude $E/\sqrt{f'(r_h)C_1}$ despite its smaller energy. At the endpoints of Figure~\ref{part:fig5}(a), both particles have reached the same radius and hence the same $f$. There $P_\rho\simeq E/\sqrt f$, giving the higher endpoint to FM, which reaches the cutoff later (Table~\ref{tab:particle}). The common exponent at each $n$ is $\kappa\simeq1.75628$ for $n=0$ and $1.83580$ for $n=0.2$. Along these trajectories $g_{\phi\phi}\to\Sigma(r_h)\sin^2\theta_h>0$, so the effective mass stays finite as the redshift increases.}

\begin{figure}[H]
\centering
{\includegraphics[width=0.48\textwidth]{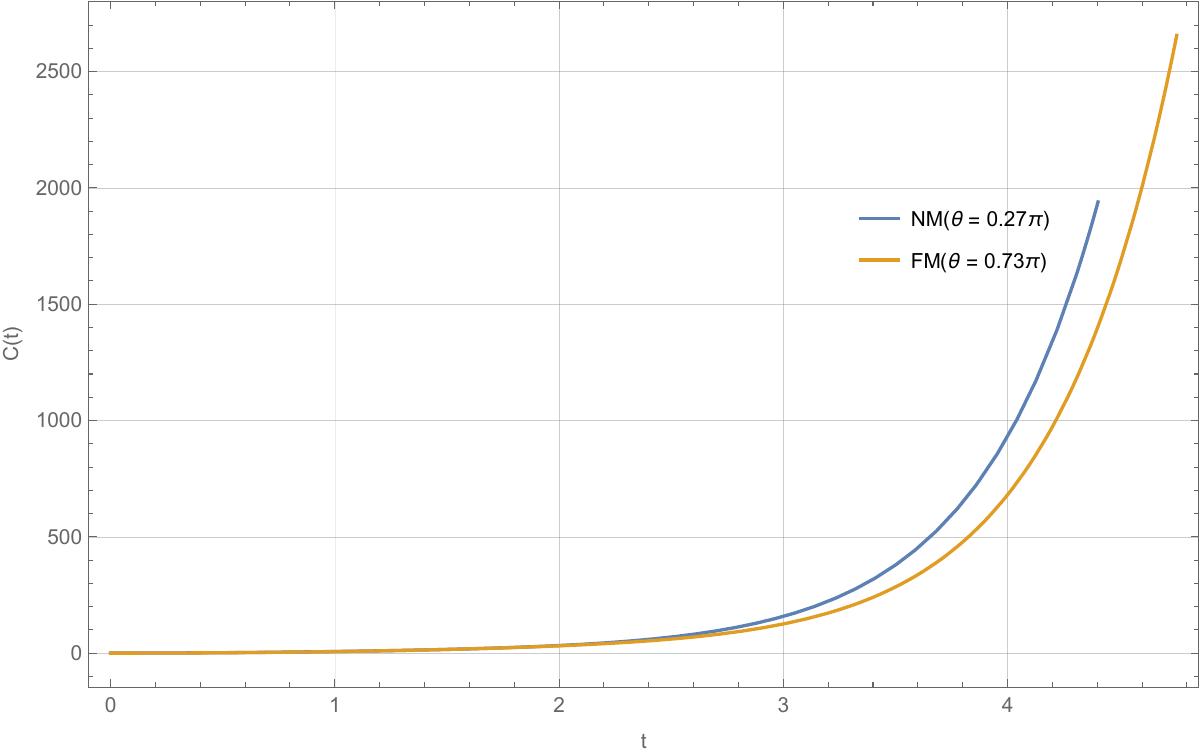}}
\hfill
{\includegraphics[width=0.48\textwidth]{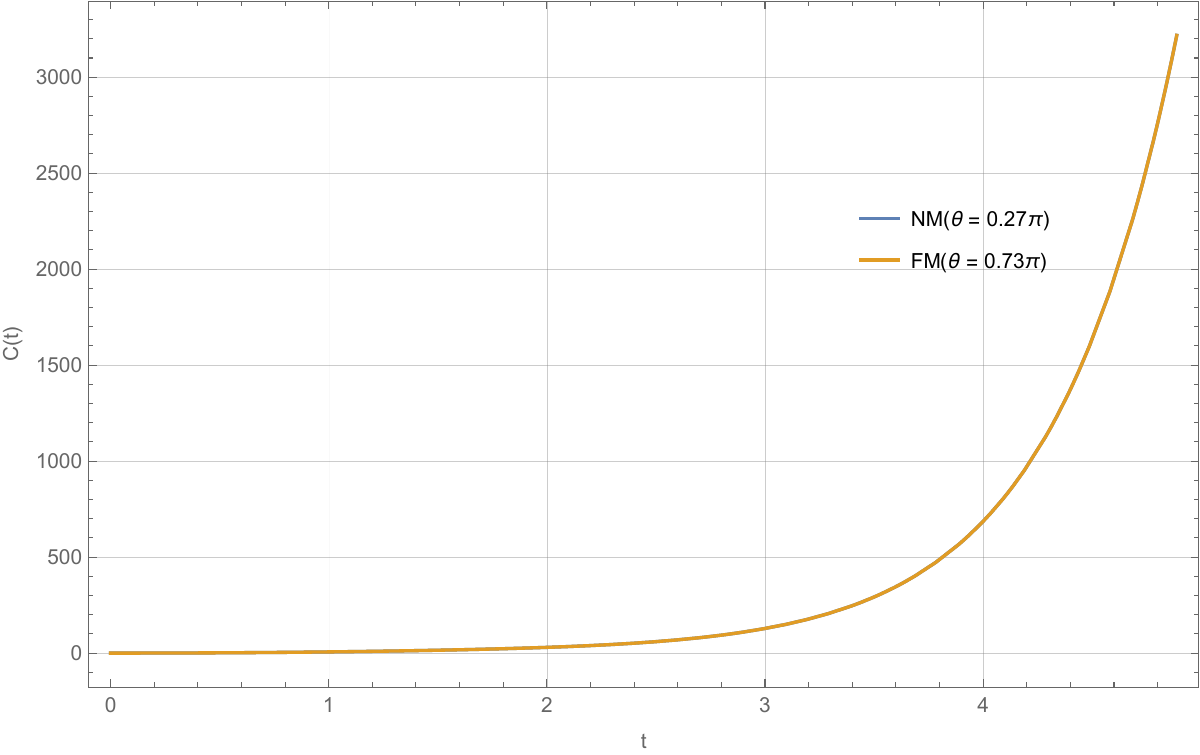}}
\caption{Complexity $C(t)=\int_0^t P_\rho(t')\,dt'$, with $C(0)=0$, for (a) $n=0.2$ and (b) $n=0$. {The trajectories and radial cutoff are those of Figure~\ref{part:fig5}.}}
\label{part:fig6}
\end{figure}

{Figure~\ref{part:fig6} gives the time integrals of the rates in Figure~\ref{part:fig5}. At $n=0$ the two complexities coincide. At $n=0.2$ the larger initial NM momentum gives $C_{\rm NM}>C_{\rm FM}$ just after release. The difference decreases during the interval of larger FM momentum and remains positive at the second rate crossing. It then increases, with the separation becoming visible on the scale of the figure around $t=2.4$. Thus NM has the larger accumulated complexity throughout the common interval after release.}

\textbf{{$\mathbf{P_\phi=0}$ case.}}

\begin{figure}[H]
\centering
{\includegraphics[width=0.48\textwidth]{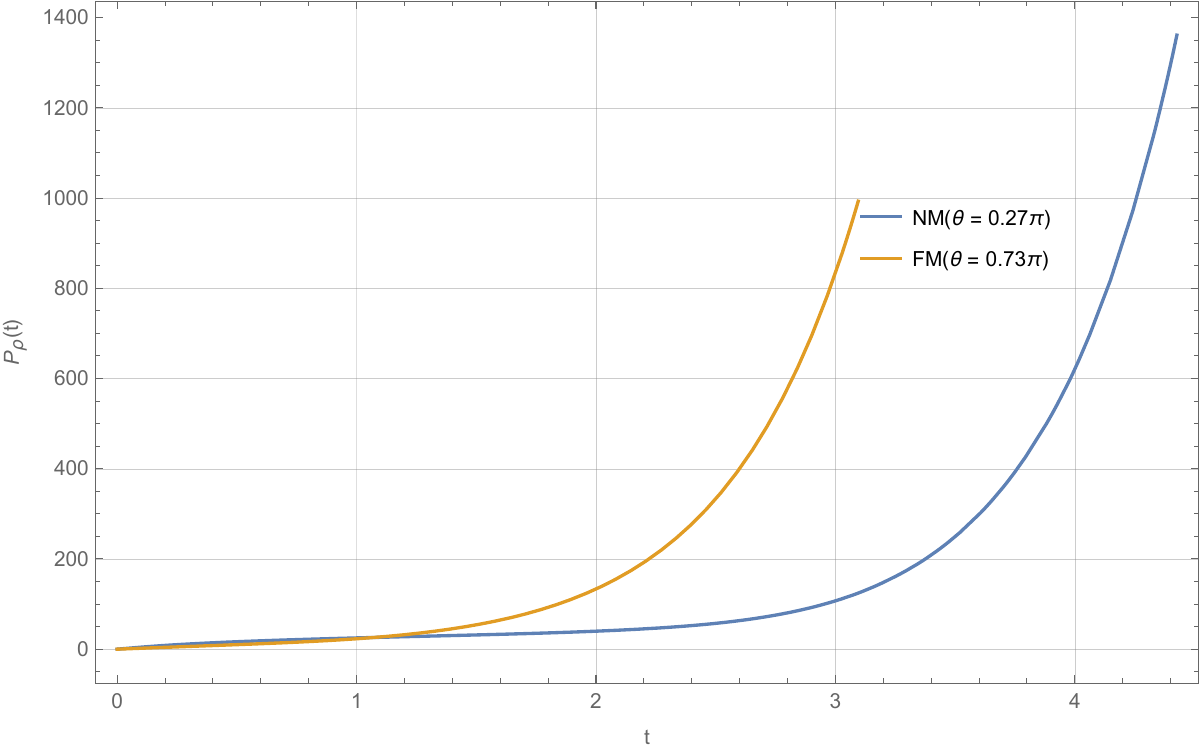}}
\hfill
{\includegraphics[width=0.48\textwidth]{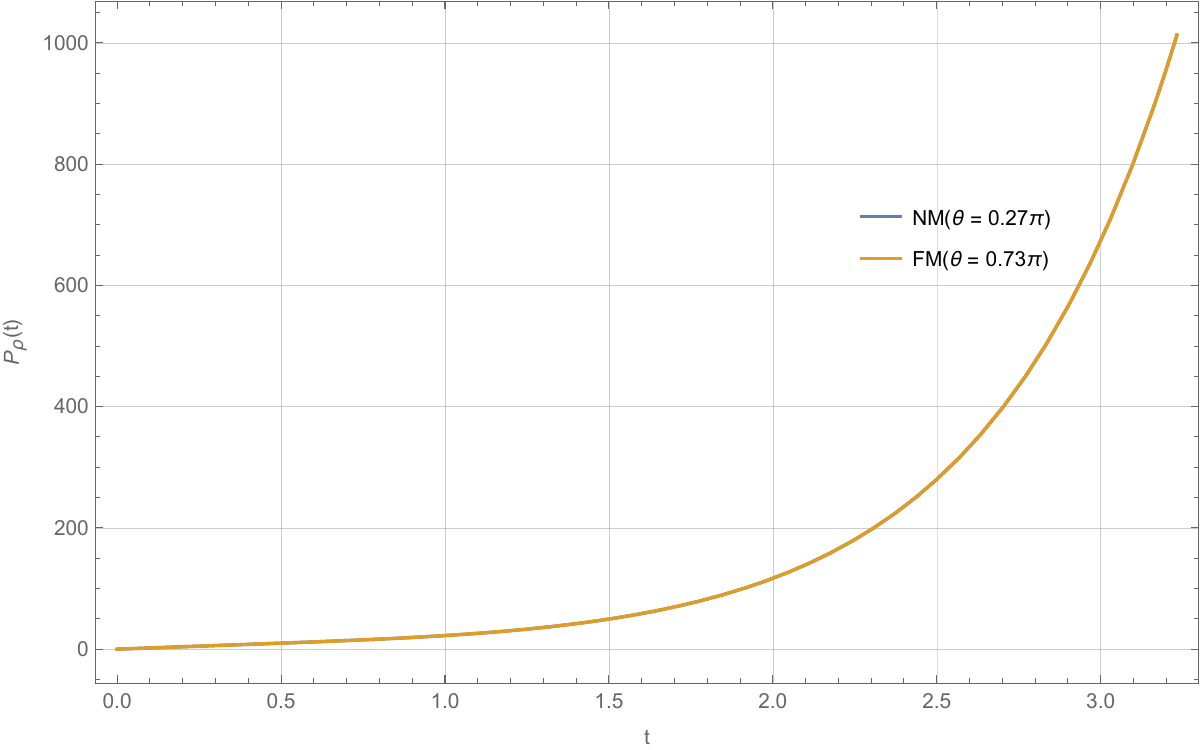}}
\caption{Proper momentum $P_\rho(t)=\dot C(t)$ for (a) $n=0.2$ and (b) $n=0$. {The $P_\phi=0$ curves end at the corresponding times in Table~\ref{part:tab3}.}}
\label{part:fig7}
\end{figure}
{At $P_\phi=0$, the two rates again coincide for $n=0$ (Figure~\ref{part:fig7}). At $n=0.2$, NM initially gains proper momentum faster, with contributions from both radial and polar motion. FM subsequently attains the larger rate and retains it over the rest of the common time interval. Its earlier approach to the horizon enhances the late momentum through the factor $1/\sqrt f$.}

\begin{figure}[H]
\centering
    {\includegraphics[width=0.48\textwidth]{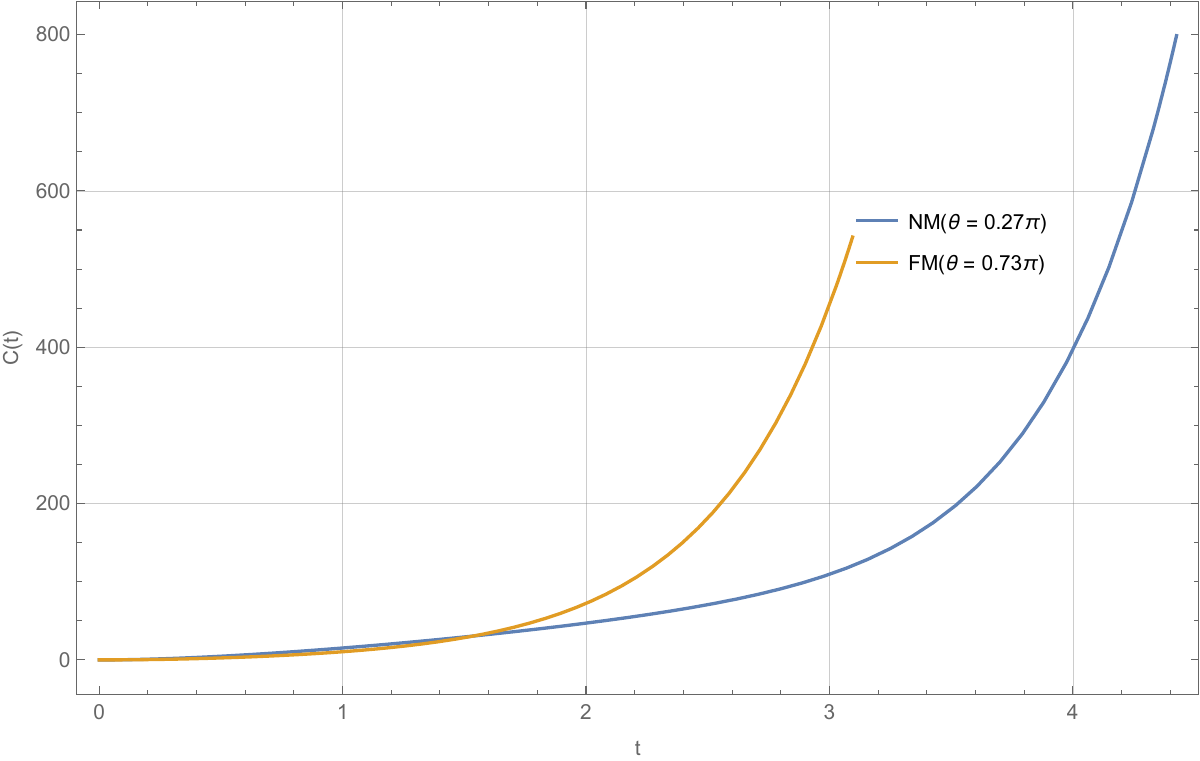}}
\hfill
{\includegraphics[width=0.48\textwidth]{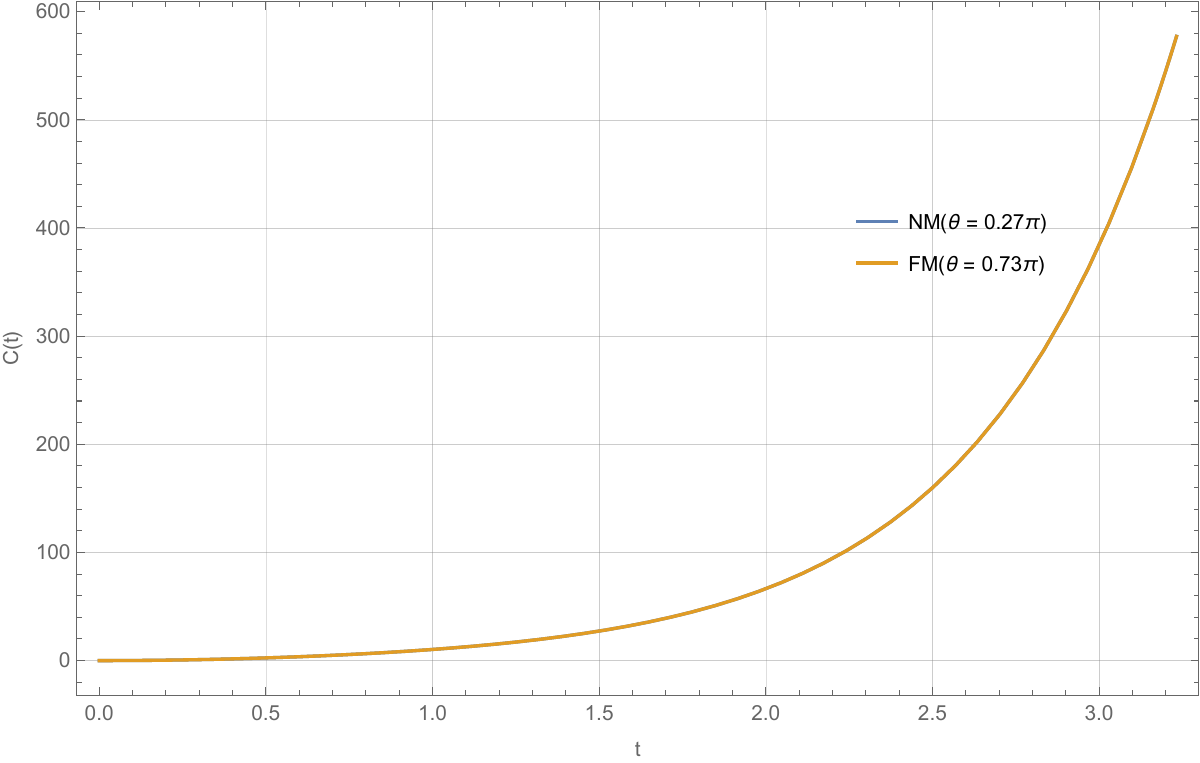}}
\caption{Complexity $C(t)=\int_0^t P_\rho(t')\,dt'$, with $C(0)=0$, for (a) $n=0.2$ and (b) $n=0$. {The trajectories are those of Figure~\ref{part:fig7}.}}
\label{part:fig8}
\end{figure}
\FloatBarrier
{The complexities in Figure~\ref{part:fig8} coincide at $n=0$. At $n=0.2$, $C_{\rm NM}$ still exceeds $C_{\rm FM}$ when the instantaneous rates become equal. The complexity curves cross later, when the integrated excess of FM momentum equals the earlier excess of NM momentum. Thereafter $C_{\rm FM}>C_{\rm NM}$. Both crossings occur before NM passes through the regular polar axis.}
{At fixed $n=0.2$, the change from $P_\phi=20$ to $P_\phi=0$ reverses the ordering of the angular barriers and of the approach to the horizon. Both releases share the same late-time exponent, but their integrated momenta depend on the preceding infall. At $P_\phi=20$ the interval of larger FM momentum reduces the difference in complexity. At $P_\phi=0$ that interval persists long enough to reverse its sign.
}

\FloatBarrier

\section{Krylov complexity of an extended string probe}
\label{sec:string}
A string can shorten through radial motion or a change of polar angle. Its tension therefore couples these motions, while the NUT geometry changes their evolution further. We compare strings released from reflected polar positions (NM and FM) with equal energies. Their different trajectories show how tension and angular motion affect the proper momentum and complexity growth.

We use the proper-momentum prescription for extended probes \cite{ref5}, motivated by the momentum--complexity relation for local excitations \cite{ref2}. Our probe is a fundamental string extended along the azimuthal direction. We specify its boundary condition and check the full classical string equations before discussing its motion. A boundary-operator construction for this configuration remains to be established.

\FloatBarrier
\subsection{String embedding and equations of motion}
\label{sec:s3_dynamics}
We use the Taub--NUT--AdS$_4$ metric and notation of Section~2 \cite{ref1}. For clarity, its functions are
\begin{equation}
\begin{aligned}
 f(r)&=\frac{r^2-2Mr-n^2+\ell^{-2}(r^4+6n^2r^2-3n^4)}{r^2+n^2},\\
 \Sigma(r)&=r^2+n^2,\qquad \omega(\theta)=2n(\cos\theta+\beta),\\
 g_{\phi\phi}&=\Sigma\sin^2\theta-f\omega^2.
\end{aligned}
\label{eq:s3_geometry}
\end{equation}
The F1 string has tension $T=(2\pi\alpha')^{-1}$, where $\alpha'$ sets the squared string length scale. We use the classical metric Nambu--Goto action and neglect backreaction. The embedding is
\begin{equation}
 t=\tau,\qquad r=r(\tau),\qquad \theta=\theta(\tau),\qquad
 \phi=\phi_0(\tau)+\epsilon(\sigma).
\label{eq:s3_embedding}
\end{equation}
Here $\tau$ and $\sigma$ are world-sheet coordinates, and dots denote derivatives with respect to $t=\tau$. All points on the string share $r(t)$ and $\theta(t)$, while $\epsilon(\sigma)$ describes its azimuthal extent. We choose a closed configuration covering the azimuthal circle once:
\[
 \sigma\sim\sigma+2\pi,\qquad
 \epsilon(\sigma+2\pi)=\epsilon(\sigma)+2\pi,\qquad \epsilon'>0.
\]
This gives a closed string with no free endpoints.\footnote{For $D>0$ and $g_{\phi\phi}>0$, this periodic embedding is a consistent ansatz for the full classical Nambu--Goto equations. The azimuthal equation holds identically, the time equation gives energy conservation, and the remaining equations determine $r(t)$ and $\theta(t)$. Appendix~\ref{app:s3_action} gives the proof, including the string constraints. Appendix~\ref{app:s3_metric} treats collapse in the Polyakov formulation.} The string can change its size and polar position while keeping its azimuthal symmetry.

The Nambu--Goto action becomes
\begin{equation}
\begin{aligned}
 S_{\mathrm{NG}}&=\int dt\,L,\qquad L=-m_{\mathrm{eff}}\sqrt D,\\
 D&=f\Sigma\sin^2\theta-g_{\phi\phi}
 \left(\frac{\dot r^2}{f}+\Sigma\dot\theta^2\right),\qquad
 m_{\mathrm{eff}}=T\int d\sigma\,\epsilon'(\sigma).
\end{aligned}
\label{eq:s3_action}
\end{equation}
Appendix~\ref{app:s3_action} gives the determinant and the expression for either orientation. For the chosen single covering, $m_{\mathrm{eff}}=2\pi T$. Since $\epsilon$ is an angle, $m_{\mathrm{eff}}$ has tension dimensions.

The string has circumference $2\pi\sqrt{g_{\phi\phi}}$ at fixed $t$. Thus $m_{\mathrm{eff}}\sqrt{g_{\phi\phi}}$ equals tension times circumference and changes as the string moves in $r$ and $\theta$.

Changing $\phi_0(t)$ shifts the labels along the same closed azimuthal curve. Since $\dot\phi_0$ cancels from the action, $\partial L/\partial\dot\phi_0=0$: this embedding carries no independent azimuthal momentum. Its physical motion is described by $r(t)$ and $\theta(t)$, with the NUT coupling entering through $g_{\phi\phi}$. The Lagrangian gives the momenta conjugate to $r$ and $\theta$,
\begin{equation}
\begin{aligned}
 p_r\equiv P_r &= \frac{\partial L}{\partial\dot r}
 =\frac{m_{\mathrm{eff}}g_{\phi\phi}\dot r}{f\sqrt D}, \\
 p_\theta\equiv P_\theta &=\frac{\partial L}{\partial\dot\theta}
 =\frac{m_{\mathrm{eff}}\Sigma g_{\phi\phi}\dot\theta}{\sqrt D}.
\end{aligned}
\label{eq:s3_momenta}
\end{equation}
The Legendre transform gives the positive conserved energy,
\begin{equation}
 H=p_r\dot r+p_\theta\dot\theta-L
 =\frac{m_{\mathrm{eff}}f\Sigma\sin^2\theta}{\sqrt D}=E.
\label{eq:s3_energyquotient}
\end{equation}
In terms of the canonical momenta,
\begin{equation}
 E^2=W+\frac{f}{1-\chi}\left(fp_r^2+\frac{p_\theta^2}{\Sigma}\right),\qquad
 W=m_{\mathrm{eff}}^2f\Sigma\sin^2\theta,\qquad
 \chi=\frac{f\omega^2}{\Sigma\sin^2\theta}.
\label{eq:s3_hamiltonian}
\end{equation}
The quantity $W$ is the squared energy of a string with zero radial and polar velocities at $(r,\theta)$. The factor $1/(1-\chi)$ contains the NUT coupling. Hamilton's equations give
\begin{align}
 \dot r&=\frac{f^2p_r}{E(1-\chi)},\qquad
 \dot\theta=\frac{fp_\theta}{E\Sigma(1-\chi)}, \label{eq:s3_velocities}\\
 \dot p_r&=-\frac1{2E}\partial_r
 \left[W+\frac{f}{1-\chi}\left(fp_r^2+\frac{p_\theta^2}{\Sigma}\right)\right],\label{eq:s3_radialforce}\\
 \dot p_\theta&=-\frac{m_{\mathrm{eff}}^2 f\Sigma\sin\theta\cos\theta}{E}
 +\frac{f\omega(E^2-W)}{Eg_{\phi\phi}}
 \left(2n\sin\theta+\frac{\omega\cos\theta}{\sin\theta}\right).\label{eq:s3_motion}
\end{align}
The first term in $\dot p_\theta$ is the tension force; the second comes from the NUT coupling. The dependence of $W$ and $\chi$ on both $r$ and $\theta$ couples the radial and polar equations.

Let $\rho$ denote the proper distance travelled by the string configuration in the $r$ and $\theta$ directions. The corresponding momentum magnitude $P_\rho$ defines the complexity rate:
\begin{equation}
\begin{aligned}
 \dot\rho^2&=\frac{\dot r^2}{f}+\Sigma\dot\theta^2,\\
 P_\rho&=\sqrt{fp_r^2+\frac{p_\theta^2}{\Sigma}}
 =\sqrt{g_{\phi\phi}}
 \sqrt{\frac{E^2}{f\Sigma\sin^2\theta}-m_{\mathrm{eff}}^2},\\
 \dot C&=P_\rho,\qquad C(0)=0.
\end{aligned}
\label{eq:s3_prho}
\end{equation}
\FloatBarrier
\subsection{Release conditions and string trajectories}
\label{sec:s3_trajectories}
We compare strings released at reflected polar positions to study how the NUT coupling changes their motion at equal energy. We choose
\begin{equation}
 M=0.5,\quad \ell=1,\quad \beta=1,\quad m_{\mathrm{eff}}=1,
 \quad r_{UV}=20,\quad n=0\ \text{or}\ 0.2.
\label{eq:s3_parameters}
\end{equation}
Each string starts at the same radius, with zero radial and polar velocities:
\begin{equation}
 r(0)=r_{UV},\qquad \theta(0)=\theta_0,\qquad
 \dot r(0)=\dot\theta(0)=0.
\label{eq:s3_release}
\end{equation}
The two horizon radii are
\begin{equation}
 r_h=0.645509\quad\text{for }n=0.2,\qquad r_h=0.682328\quad\text{for }n=0.
 \label{eq:s3_radii}
\end{equation}
The release angles are $\theta_0=0.25\pi$ (NM) and $0.75\pi$ (FM). Their initial energy is
\begin{equation}
 E=m_{\mathrm{eff}}\sqrt{f(r_{UV})\Sigma(r_{UV})}\sin\theta_0.
\label{eq:s3_energy0}
\end{equation}
The reflected strings have equal release energies at fixed $n$, since $\sin\theta_0=\sin(\pi-\theta_0)$. Their subsequent motion can differ: for $n\ne0$, the factor $\chi$ depends on $\omega(\theta)$ and is not invariant under this reflection in  $\beta=1$.

The trajectories have $g_{\phi\phi}>0$ except when the NM string reaches the regular axis $\theta=\pi$. There its circumference $2\pi\sqrt{g_{\phi\phi}}$ vanishes: this is string collapse at a finite radius outside the horizon.\footnote{The energy ratio in Eq.~\eqref{eq:s3_energyquotient} is understood as a limit at collapse. Along the solution with $E>0$, $\sqrt D=m_{\mathrm{eff}}f\Sigma\sin^2\theta/E$, so its numerator and denominator vanish together. Substituting $\sin\theta=0$ into the numerator alone does not give $E=0$.} Since the azimuthal circle can contract, its covering carries no protected winding charge. The plots use the classical continuation through collapse described in Appendix~\ref{app:s3_metric}, where Figure~\ref{fig:s3_8} shows the metric ratio for both trajectories.

Table~\ref{tab:s3_string} lists the energies and the times when each string reaches $r-r_h=10^{-5}$. This common radial cutoff ends the integrations; approach to the horizon itself takes $t\to\infty$.
\begin{table}[H]
\centering
\begin{tabular}{|c|c|c|c|}\hline
 $n$ & $\theta_0/\pi$ & $E$ & $t$ at $r=r_H+10^{-5}$\\\hline
 0 & 0.25 & 283.178 & 3.89038\\
 0 & 0.75 & 283.178 & 3.89038\\\hline
 0.2 & 0.25 & 283.263 & 9.27297\\
 0.2 & 0.75 & 283.263 & 3.73689\\\hline
\end{tabular}
\caption{String energies and cutoff times for Eqs.~\eqref{eq:s3_parameters}--\eqref{eq:s3_release}. The symbol $r_H$ denotes the horizon radius $r_h$.}
\label{tab:s3_string}
\end{table}

\begin{figure}[H]
\centering
{\includegraphics[width=0.48\textwidth]{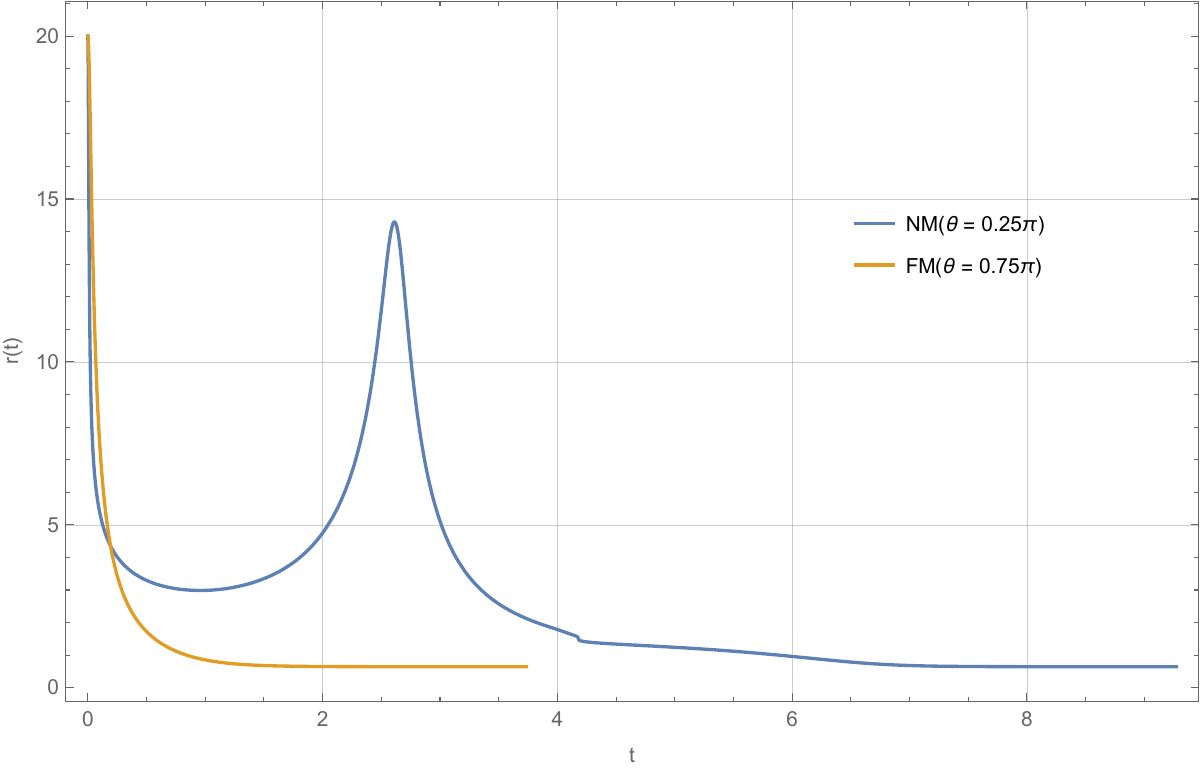}}
\hfill
{\includegraphics[width=0.48\textwidth]{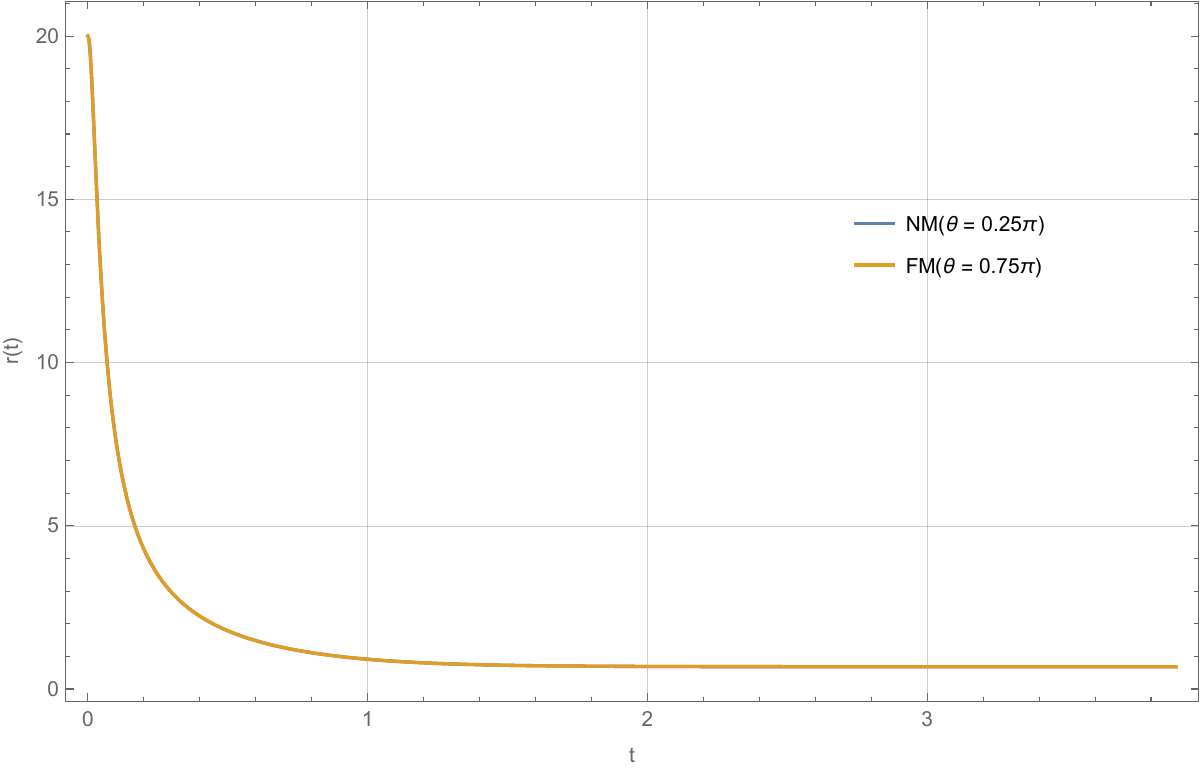}}
\caption{String radius $r(t)$ for (a) $n=0.2$ and (b) $n=0$. NM: $\theta_0=0.25\pi$; FM: $\theta_0=0.75\pi$. Parameters: $M=0.5$, $\ell=1$, $\beta=1$, $m_{\mathrm{eff}}=1$, $r_{UV}=20$, and $\dot r(0)=\dot\theta(0)=0$.}
\label{fig:s3_9}
\end{figure}
Figure~\ref{fig:s3_9} shows the radial trajectories. At $n=0$, reflection symmetry gives identical infall. At $n=0.2$, FM continues inward, whereas NM turns outwards at $r\simeq2.99$, reaches $r\simeq14.30$, and then falls again. This excursion delays its approach to the horizon despite the equal release energies. To identify the forces behind the two turns, we write the energy constraint as

\begin{equation}
\begin{aligned}
 \dot r^2&=\frac{f^2}{E^2(1-\chi)}(E^2-V_{\mathrm{eff}}),\\
 V_{\mathrm{eff}}&=W+V_{\mathrm{pol}},\qquad
 V_{\mathrm{pol}}=\frac{fp_\theta^2}{\Sigma(1-\chi)}.
\end{aligned}
\label{eq:s3_veff}
\end{equation}
Here $W$ is the tension contribution and $V_{\mathrm{pol}}$ is the contribution from polar momentum. Both change as $\theta$ and $p_\theta$ evolve, so $V_{\mathrm{eff}}$ is not a potential depending on radius alone. A radial turn occurs when $V_{\mathrm{eff}}=E^2$; the radial derivatives at fixed $\theta$ and $p_\theta$ determine whether the acceleration points inward or outward.

\begin{figure}[H]
\centering
{\includegraphics[width=0.48\textwidth]{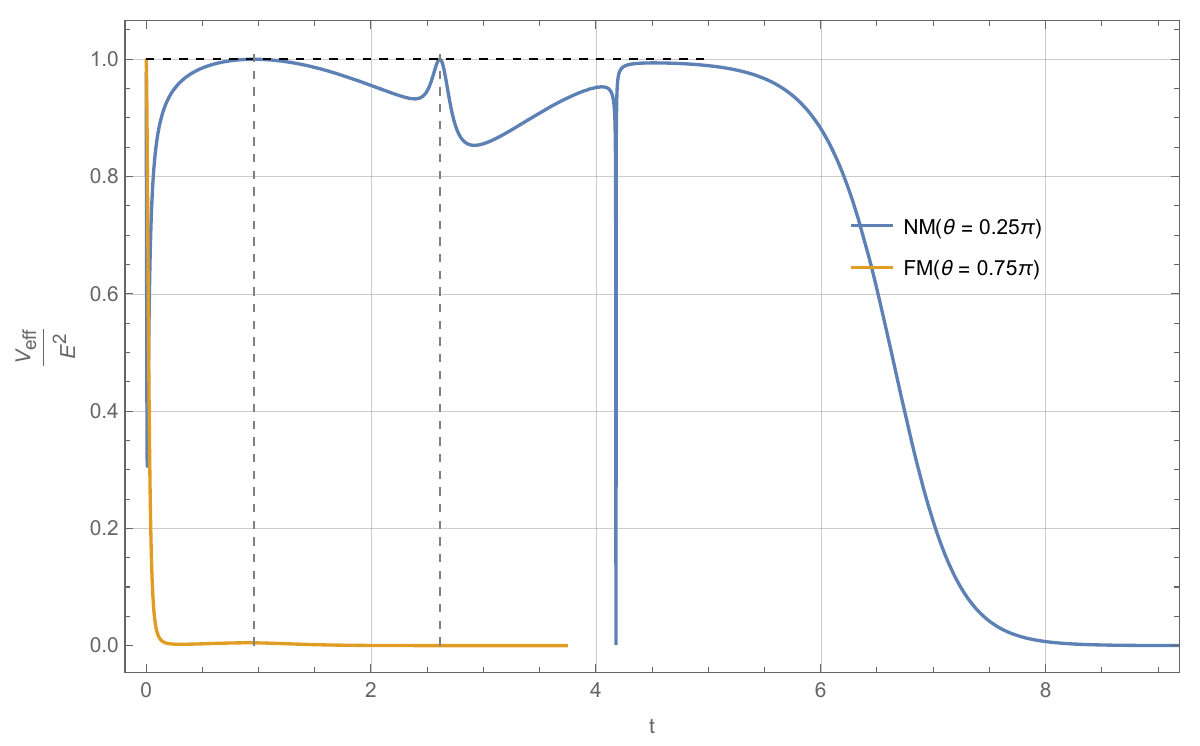}}
\hfill
{\includegraphics[width=0.48\textwidth]{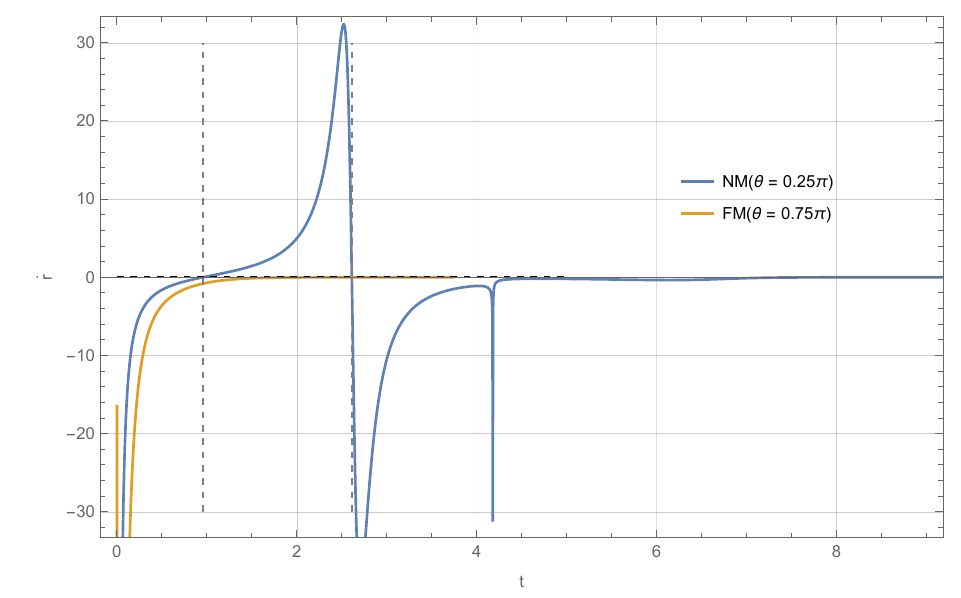}}
\caption{Along the $n=0.2$ string trajectories: (a) $V_{\mathrm{eff}}/E^2$ and (b) $\dot r$. Dashed lines mark the NM radial turns; horizontal lines mark $V_{\mathrm{eff}}/E^2=1$ and $\dot r=0$. NM: $\theta_0=0.25\pi$; FM: $\theta_0=0.75\pi$. Parameters: $M=0.5$, $\ell=1$, $\beta=1$, $m_{\mathrm{eff}}=1$, $r_{UV}=20$, and $\dot r(0)=\dot\theta(0)=0$.}
\label{fig:s3_10}
\end{figure}

Figure~\ref{fig:s3_10} relates these energy terms to the sign changes of $\dot r$. At the first NM turn, near $t=0.957$, the NUT term in Eq.~\eqref{eq:s3_motion} has built a large polar momentum: $V_{\mathrm{pol}}\simeq0.999E^2$. Its radial derivative produces the outward acceleration. At the second turn, near $t=2.612$, the radial derivative of $W$ instead supplies the main inward force. Thus polar motion drives the outward turn, while tension drives the return inward. Appendix~\ref{app:s3_action} gives the force relation.

\begin{figure}[H]
\centering
\includegraphics[width=0.48\textwidth]{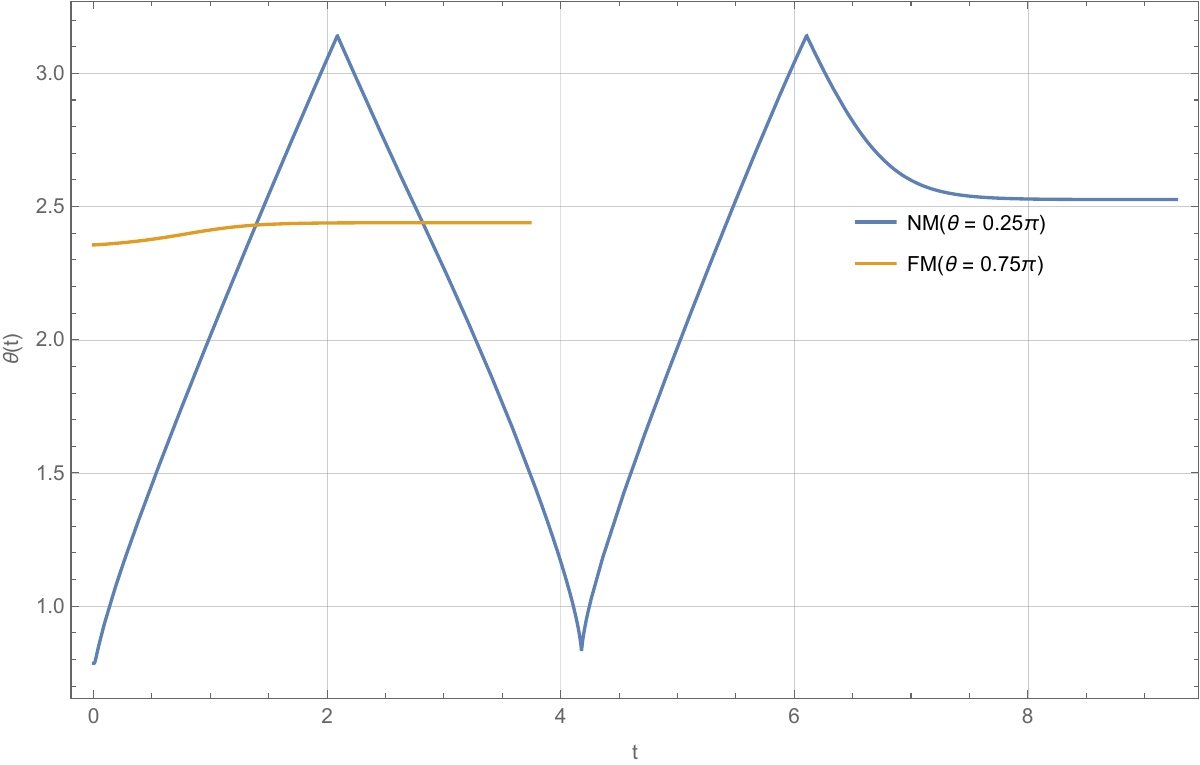}
\hfill
{\includegraphics[width=0.48\textwidth]{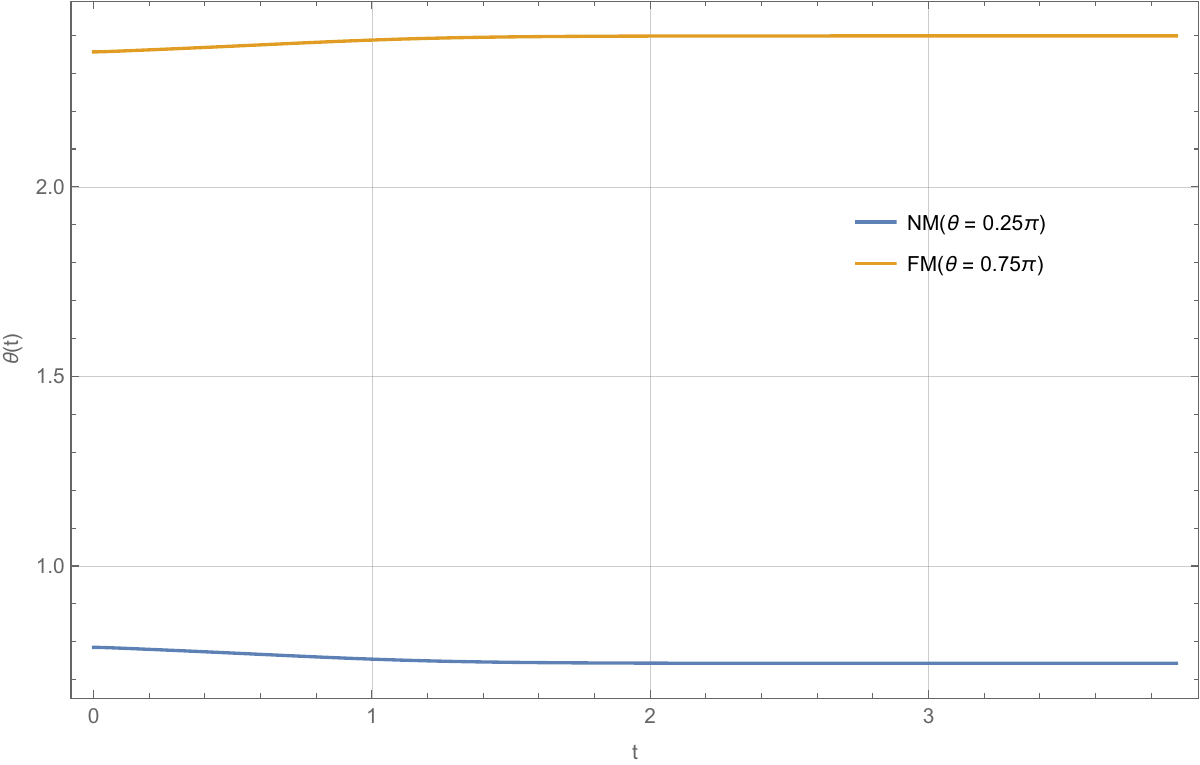}}
\caption{String polar angle, folded into $[0,\pi]$, for (a) $n=0.2$ and (b) $n=0$. The NM cusps at $\pi$ mark collapse. NM: $\theta_0=0.25\pi$; FM: $\theta_0=0.75\pi$. Parameters: $M=0.5$, $\ell=1$, $\beta=1$, $m_{\mathrm{eff}}=1$, $r_{UV}=20$, and $\dot r(0)=\dot\theta(0)=0$.}
\label{fig:s3_11}
\end{figure}

The polar trajectories in Figure~\ref{fig:s3_11} explain how the two strings develop different radial motion. At $n=0$, their angles remain related by reflection about the equator. At $n=0.2$, FM moves only slightly in $\theta$. For NM, the NUT force in the second term of Eq.~\eqref{eq:s3_motion} soon reverses the initial tension-driven polar motion and builds the polar momentum responsible for the first radial turn. The resulting angular excursion reaches the regular axis twice.

The plotted angle is folded into $[0,\pi]$ (Appendix~\ref{app:s3_metric}). Its cusps at $\pi$, near $t=2.09$ and $6.11$, mark collapse and continuation through the axis. Since $p_\theta$ stays nonzero, folding the angle creates the change of slope. These events differ from the radial turns in Figure~\ref{fig:s3_10} and the polar reversal near $t=4.18$, close to the momentum dip discussed below.

The late angular plateaus follow from $\dot\theta=O(f)$ for finite $p_\theta$ near the horizon; they describe slowing with respect to $t$. They do not imply that polar momentum vanishes, just as a radial turn need not stop all string motion. The complexity rate must therefore be evaluated from the combined radial and polar momentum along the full trajectory.

\FloatBarrier
\subsection{Proper momentum and complexity growth}
\label{sec:s3_complexity}
The trajectories determine the complexity rate through $\dot C=P_\rho$. Both radial and polar momenta vanish at release, so complexity starts with zero slope. The initial forces give
\begin{equation}
\begin{aligned}
 P_\rho(t)&=Ft+O(t^3),\qquad C(t)=\frac{F}{2}t^2+O(t^4),\\
 F&=m_{\mathrm{eff}}
 \sqrt{\frac{[(f\Sigma)'_{UV}]^2\sin^2\theta_0}{4\Sigma_{UV}}
 +f_{UV}\cos^2\theta_0}.
\end{aligned}
\label{eq:s3_early}
\end{equation}
Primes denote radial derivatives. The explicit $\omega$ dependence cancels from $F$, and reflection leaves its angular factors unchanged. The two strings therefore share the leading quadratic growth at fixed $n$, even though their later trajectories differ. The remaining $n$ dependence enters through $f$ and $\Sigma$. Appendix~\ref{app:s3_early} derives the expansion.

\begin{figure}[H]
\centering
{\includegraphics[width=0.48\textwidth]{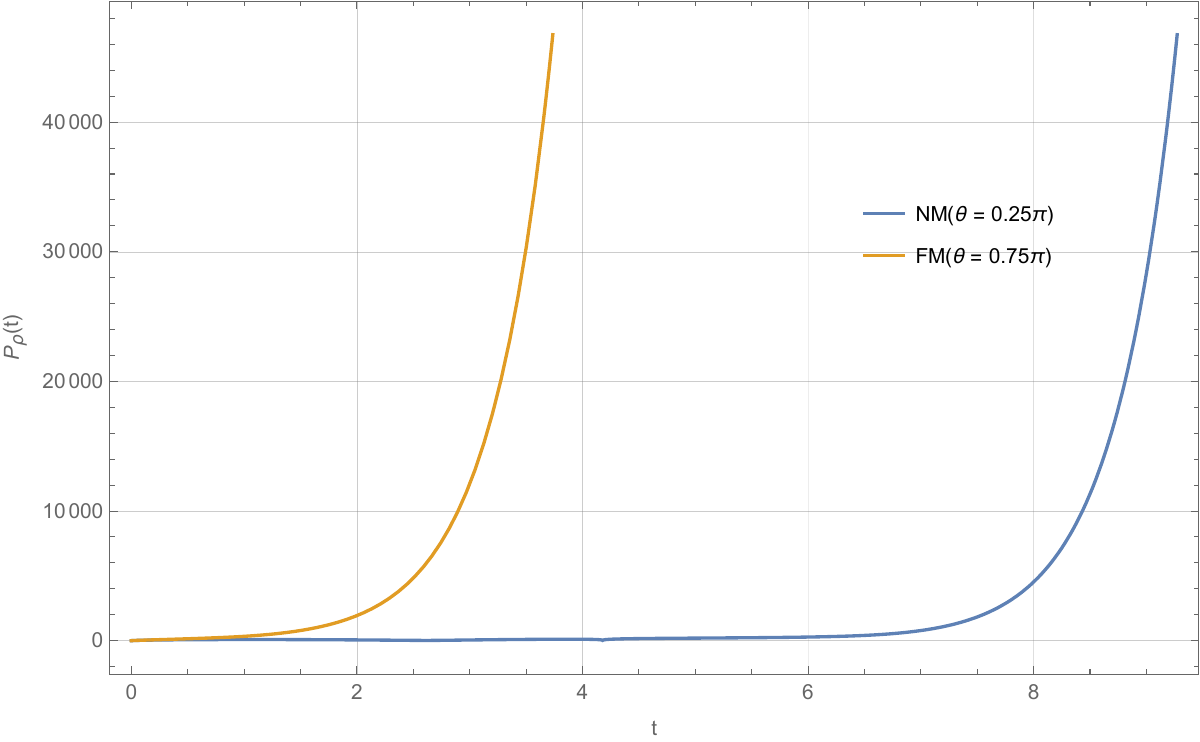}}
\hfill
{\includegraphics[width=0.48\textwidth]{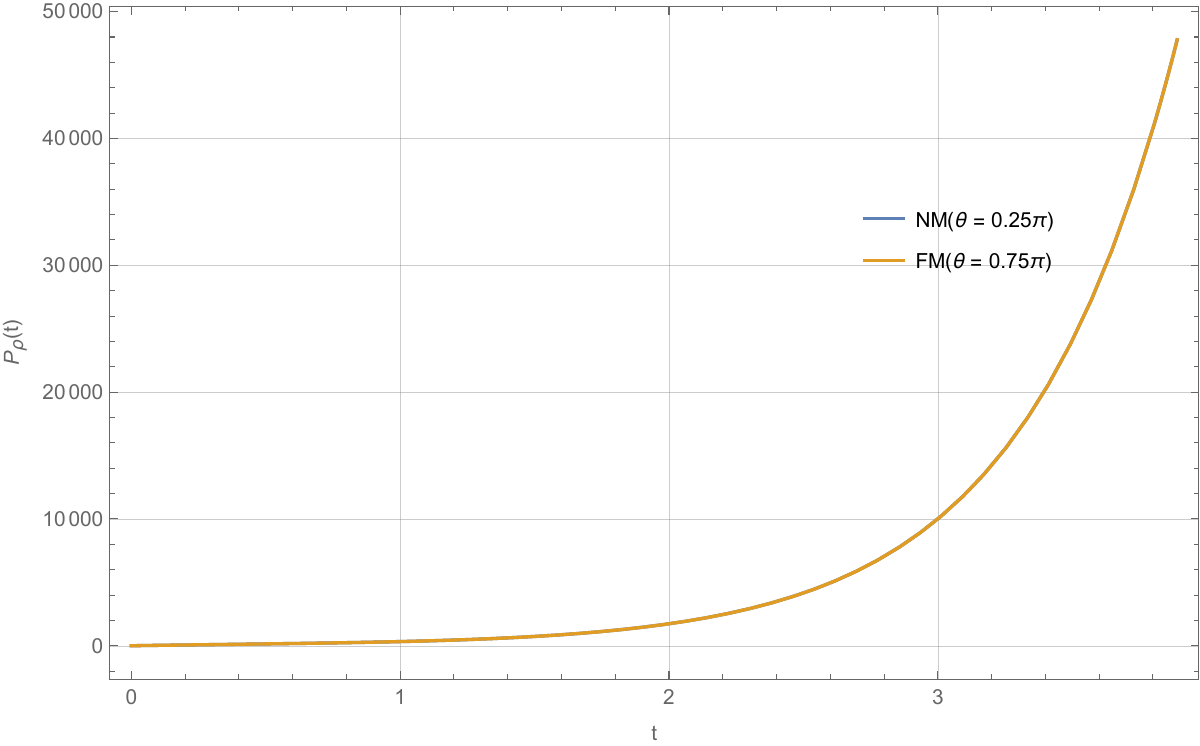}}
\caption{String proper momentum $P_\rho(t)=\dot C(t)$ for (a) $n=0.2$ and (b) $n=0$. NM: $\theta_0=0.25\pi$; FM: $\theta_0=0.75\pi$. Parameters: $M=0.5$, $\ell=1$, $\beta=1$, $m_{\mathrm{eff}}=1$, $r_{UV}=20$, and $\dot r(0)=\dot\theta(0)=0$. Curves end at $r-r_h=10^{-5}$.}
\label{fig:s3_12}
\end{figure}

Figure~\ref{fig:s3_12} shows the proper momentum. At $n=0$, reflection symmetry gives identical curves. At $n=0.2$, FM approaches the horizon directly and enters rapid growth earlier. The NM excursion instead produces a nonmonotonic rate before the final rise. Its radial turns do not stop complexity growth: when $p_r=0$, polar motion can still give $P_\rho>0$.

The narrow NM dip near $t=4.18$ occurs where $1-\chi=g_{\phi\phi}/(\Sigma\sin^2\theta)$ becomes small. The energy constraint, $P_\rho^2=(1-\chi)(E^2-W)/f$, shows how this factor suppresses the proper momentum. The nearby dip, polar reversal, and metric-ratio minimum are distinct events, resolved in Figure~\ref{fig:s3_14} in Section~\ref{sec:s3_intermediate}.

At either collapse, $W\to0$ and $\chi\to0$, so $P_\rho\to E/\sqrt{f(r)}>0$ because $r>r_h$. Complexity therefore increases smoothly through collapse with a finite slope.

\begin{figure}[H]
\centering
{\includegraphics[width=0.48\textwidth]{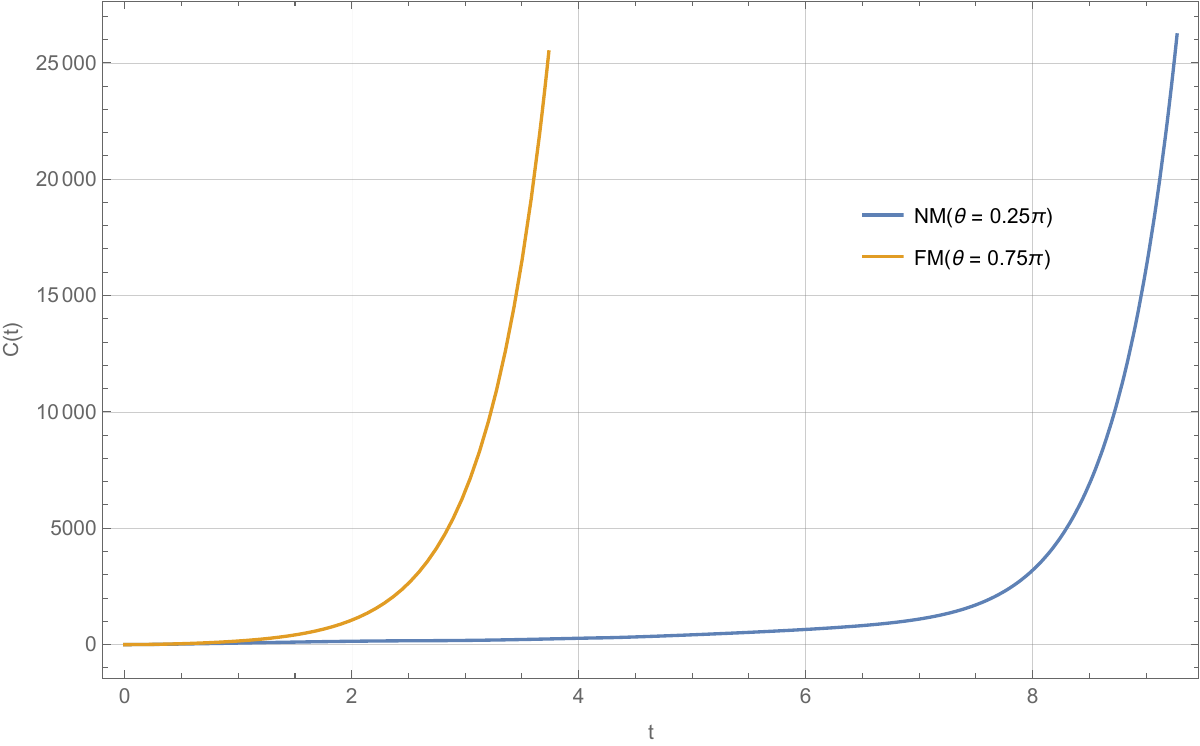}}
\hfill
{\includegraphics[width=0.48\textwidth]{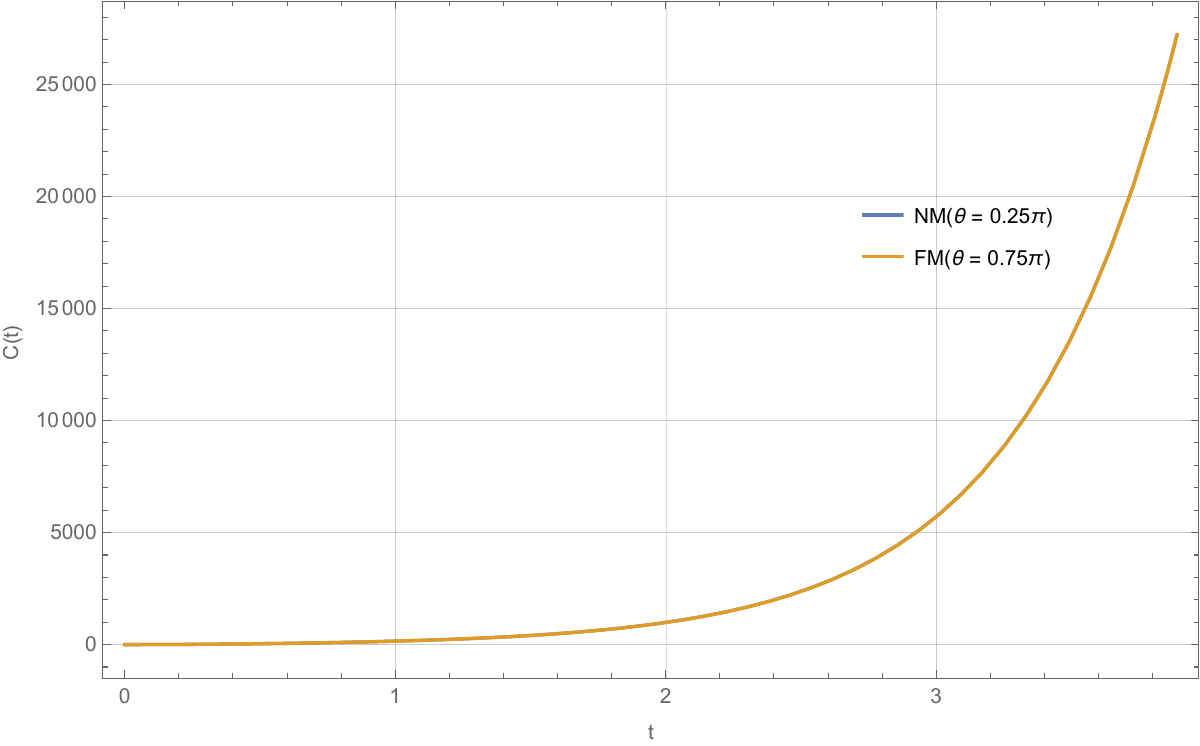}}
\caption{String complexity $C(t)=\int_0^tP_\rho(t')\,dt'$, with $C(0)=0$, for (a) $n=0.2$ and (b) $n=0$. NM: $\theta_0=0.25\pi$; FM: $\theta_0=0.75\pi$. Parameters: $M=0.5$, $\ell=1$, $\beta=1$, $m_{\mathrm{eff}}=1$, $r_{UV}=20$, and $\dot r(0)=\dot\theta(0)=0$. Curves end at $r-r_h=10^{-5}$.}
\label{fig:s3_13}
\end{figure}

Figure~\ref{fig:s3_13} shows the accumulated complexity. It increases during inward and outward radial motion because $P_\rho\geq0$; small momentum slows its growth, as Figure~\ref{fig:s3_15} in Section~\ref{sec:s3_intermediate} shows. At $n=0$, the curves coincide. At $n=0.2$, FM has larger complexity at the same time after release until its cutoff: for example, $C(1)\simeq154.3$ for FM and $65.5$ for NM.

Near a nonextremal horizon of Hawking temperature $T_H$, gravitational redshift gives, for finite $p_\theta$ and $\sin\theta_h\ne0$,
\begin{equation}
\begin{aligned}
 r(t)-r_h&\sim C_1e^{-2\kappa t},\qquad
 \kappa=\frac{f'(r_h)}2=2\pi T_H,\\
 P_\rho(t)&=\frac{E}{\sqrt{f'(r_h)C_1}}e^{\kappa t}
 \left[1+O(e^{-2\kappa t})\right],\qquad
 C(t)\sim\frac{P_\rho(t)}{\kappa}.
\end{aligned}
\label{eq:s3_late}
\end{equation}
At fixed $n$, the horizon fixes the common exponent $\kappa$, while the preceding motion determines $C_1$ and hence the amplitude. Equal release energies therefore do not give equal late-time momentum or complexity at the same $t$. Appendix~\ref{app:s3_late} derives this limit and the additive constant in $C$.

\FloatBarrier
\subsection{Intermediate momentum and complexity}
\label{sec:s3_intermediate}
\begin{figure}[H]
\centering
{\includegraphics[width=0.315\textwidth]{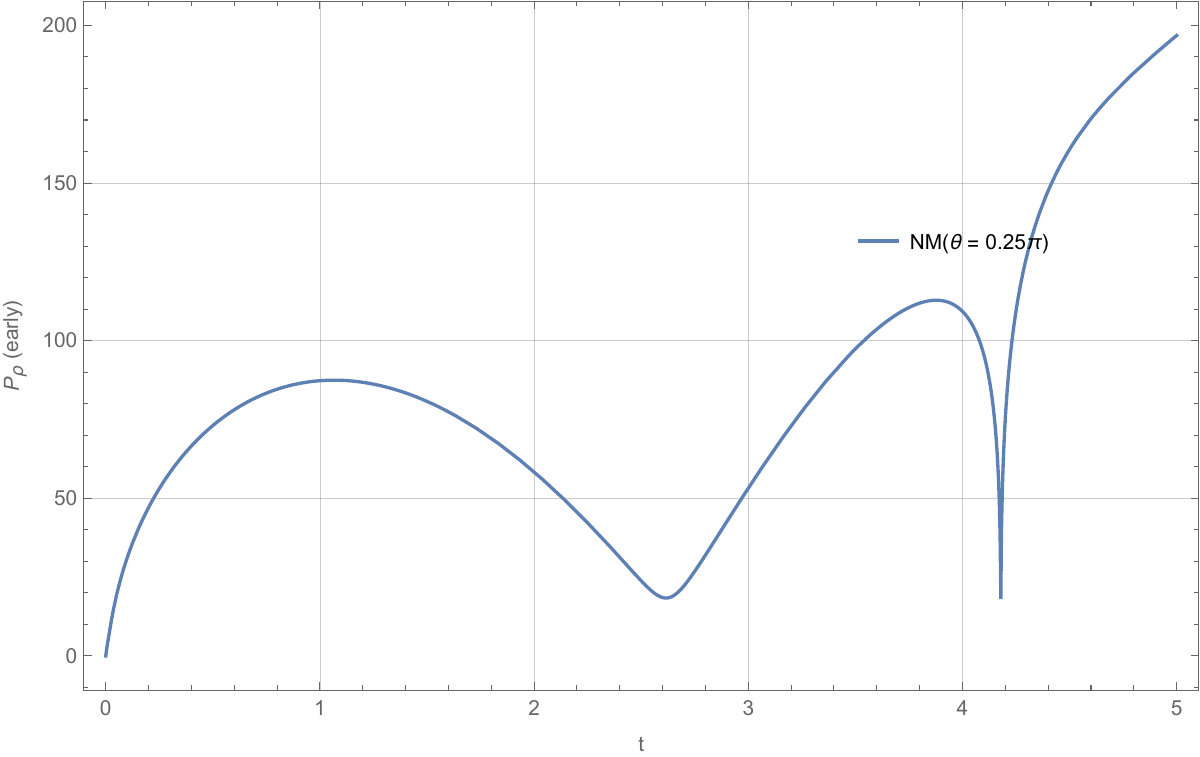}}
\hfill
{\includegraphics[width=0.315\textwidth]{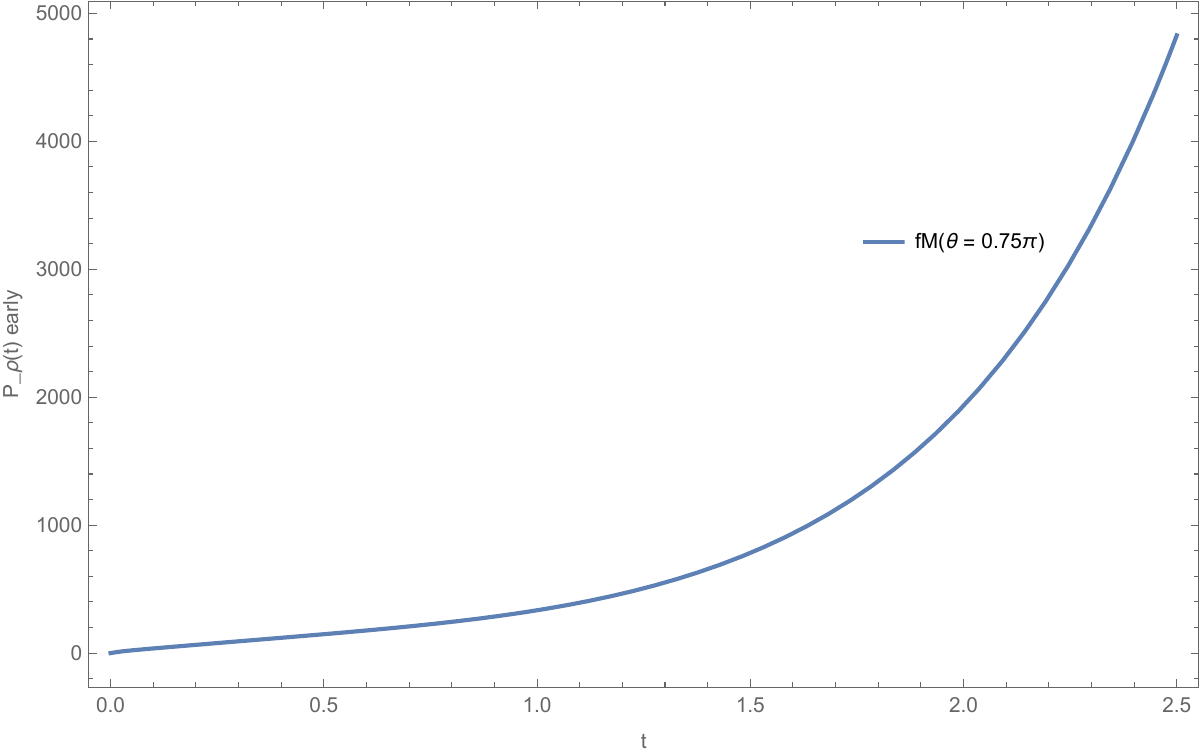}}
\hfill
{\includegraphics[width=0.315\textwidth]{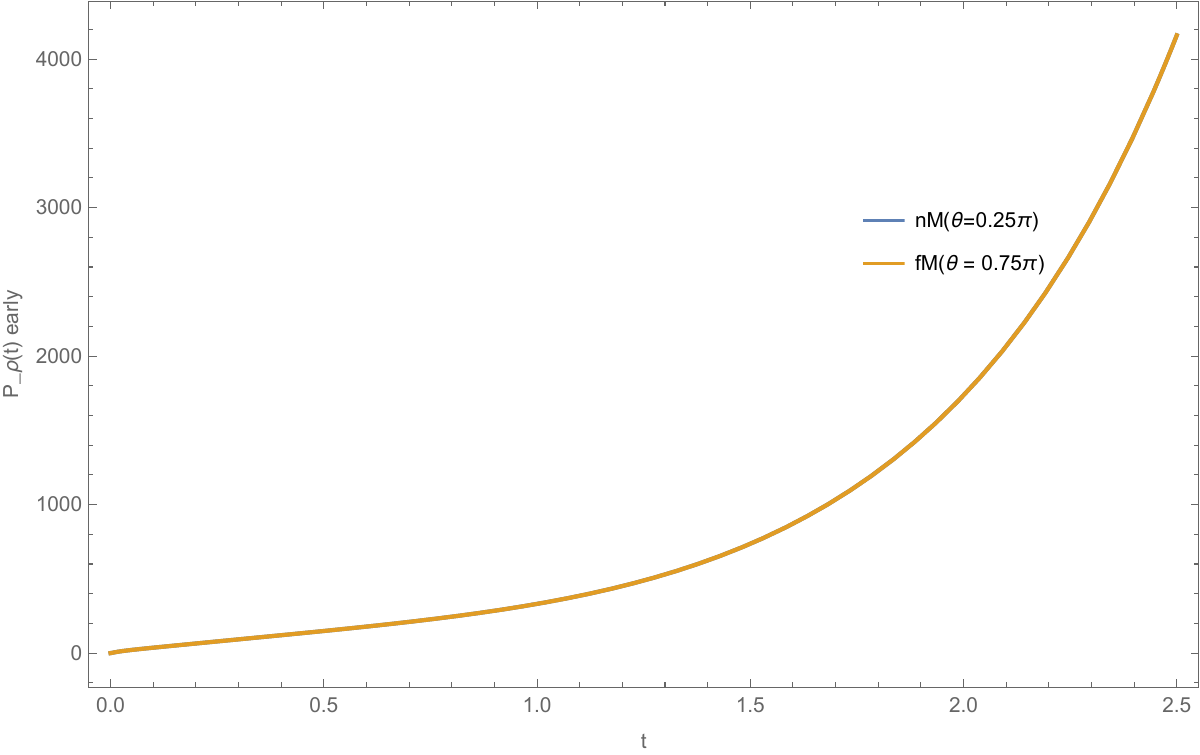}}
\caption{String proper momentum before the final horizon rise: (a) $n=0.2$, $\theta_0=0.25\pi$; (b) $n=0.2$, $\theta_0=0.75\pi$; (c) $n=0$, $\theta_0=0.25\pi,0.75\pi$. Parameters: $M=0.5$, $\ell=1$, $\beta=1$, $m_{\mathrm{eff}}=1$, $r_{UV}=20$, and $\dot r(0)=\dot\theta(0)=0$. The panels use different ranges.}
\label{fig:s3_14}
\end{figure}

\begin{figure}[H]
\centering
{\includegraphics[width=0.315\textwidth]{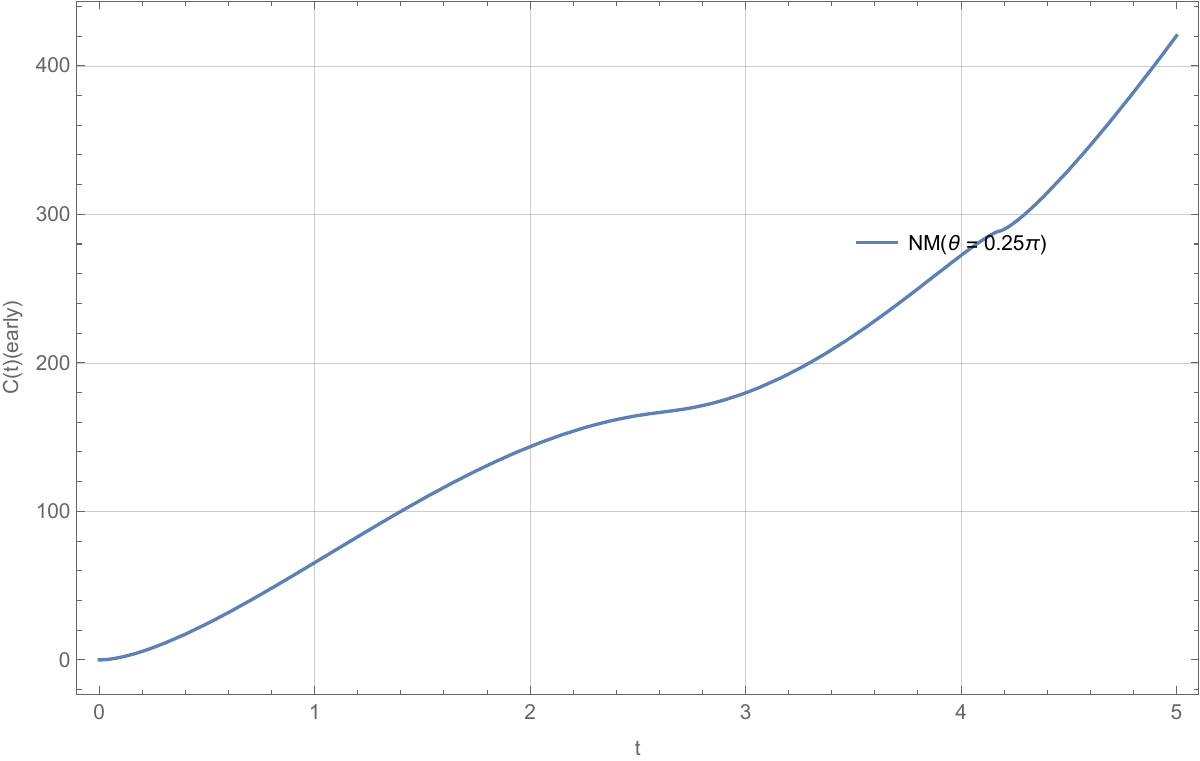}}
\hfill
{\includegraphics[width=0.315\textwidth]{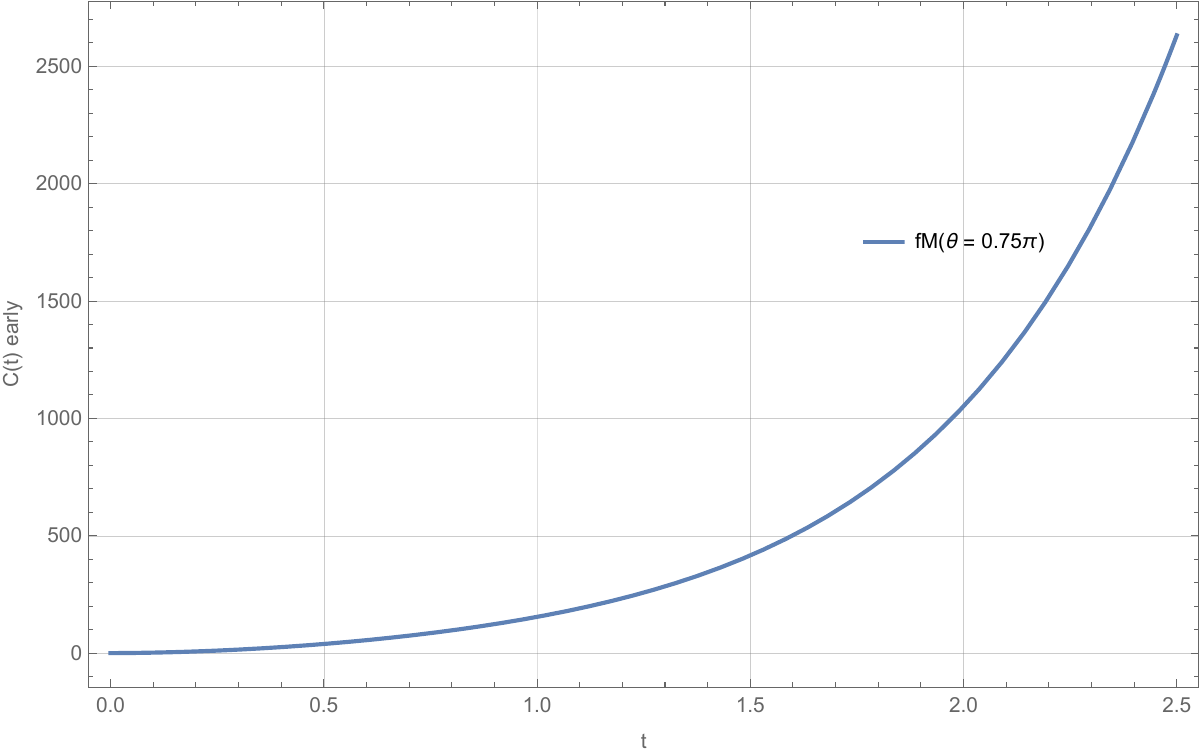}}
\hfill
{\includegraphics[width=0.315\textwidth]{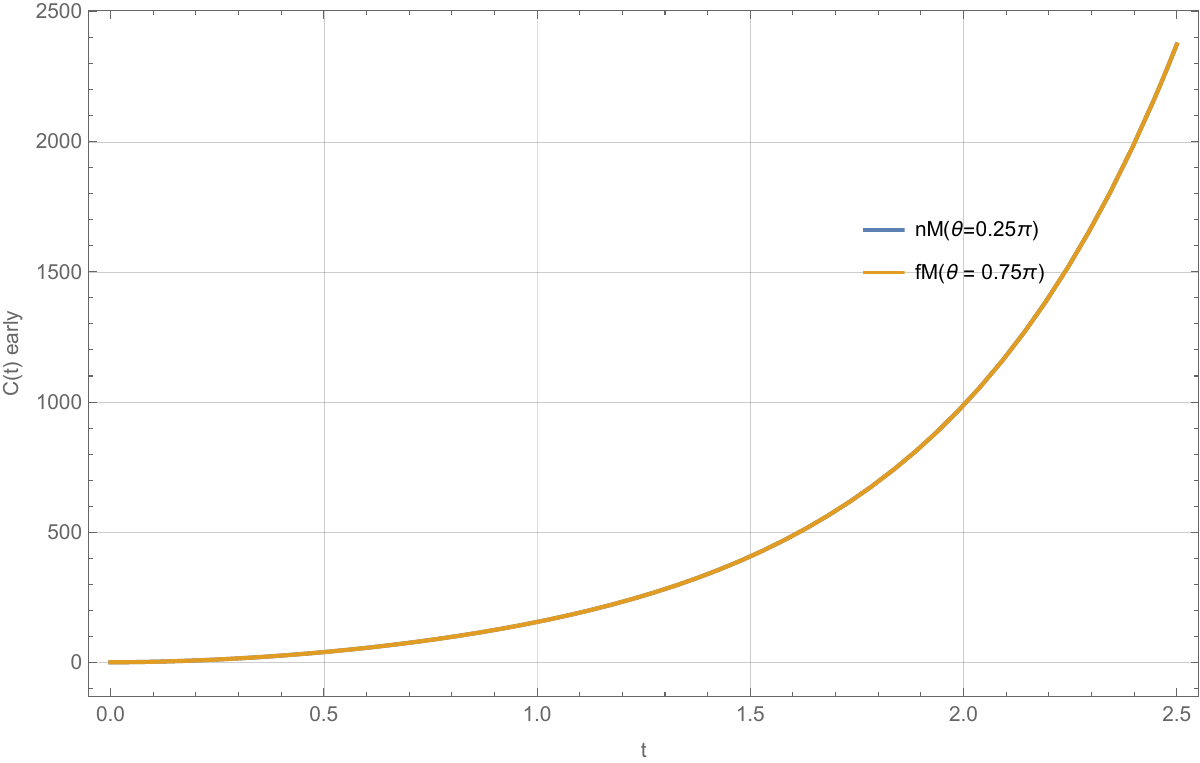}}
\caption{String complexity $C(t)=\int_0^tP_\rho(t')\,dt'$ before the final horizon rise, with $C(0)=0$: (a) $n=0.2$, $\theta_0=0.25\pi$; (b) $n=0.2$, $\theta_0=0.75\pi$; (c) $n=0$, $\theta_0=0.25\pi,0.75\pi$. Parameters: $M=0.5$, $\ell=1$, $\beta=1$, $m_{\mathrm{eff}}=1$, $r_{UV}=20$, and $\dot r(0)=\dot\theta(0)=0$. The panels use different ranges.}
\label{fig:s3_15}
\end{figure}

Figures~\ref{fig:s3_14} and \ref{fig:s3_15} resolve the evolution before the final horizon rise in Figures~\ref{fig:s3_12} and \ref{fig:s3_13}. The panels use different time and vertical ranges and extend beyond the $t\to0$ expansion.

At $n=0.2$, the NM proper momentum has broad maxima near $t=1.065$ and $3.877$, with a minimum near $t=2.616$. Its sharp dip near $t=4.17893$ lies close to the reversal of $p_\theta$ near $t=4.17892$ and the metric-ratio minimum near $t=4.17894$. These are distinct events. Both $p_r$ and $p_\theta$ contribute to $P_\rho$ through Eq.~\eqref{eq:s3_prho}, so a radial turning point alone does not determine a momentum minimum.

The small values of $P_\rho$ give the shoulders in the NM complexity curve. Since $\dot C=P_\rho\geq0$, these intervals slow its increase without making $C$ decrease. The final rise follows the horizon limit in Eq.~\eqref{eq:s3_late}, connecting the intermediate radial and polar motion to the complexity comparison in Section~\ref{sec:s3_complexity}.

\FloatBarrier

At the common radial cutoff, equal energies give nearly equal $P_\rho\simeq E/\sqrt f$, explaining the endpoint heights in Figure~\ref{fig:s3_12}(a), although the strings reach this radius at different times. Their preceding motion still sets the equal-time amplitudes through $C_1$. This motivates the comparison at matched particle and string release positions and equal coordinate times in Section~\ref{sec:rate_ratio}.
\FloatBarrier

\section{Particle--string growth-rate ratio}
\label{sec:rate_ratio}
The horizon fixes the same final growth exponent for the particle and string, while charge, tension, and their earlier motion determine the amplitudes. Comparing their rates shows how these different dynamics affect the growth. Motivated by the proper-momentum relation \cite{ref2} and its application to extended probes \cite{ref5}, we study
\begin{equation}
 \Pi(t)=\frac{\dot C_{\mathrm{string}}(t)}{\dot C_{\mathrm{particle}}(t)}
 =\frac{P_{\rho,\mathrm{string}}(t)}{P_{\rho,\mathrm{particle}}(t)}.
 \label{eq:s3_ratio}
\end{equation}
The momenta are evaluated at the same coordinate time $t$, with the particle momentum defined at fixed $P_\phi$ and the string momentum describing its collective radial and polar motion. Thus $\Pi>1$ means a larger instantaneous string complexity rate within the prescription used here.

We use the particle trajectories of Section~\ref{sec:particle} and compute strings at the same release angles, $\theta_0=0.27\pi$ (NM) and $0.73\pi$ (FM). These differ from the string angles $0.25\pi$ and $0.75\pi$ in Section~\ref{sec:s3_trajectories}. Table~\ref{tab:ratio_setup} therefore combines the particle results of Section~\ref{sec:particle} with the new string preparation. The resulting string energies and cutoff times differ from those in Table~\ref{tab:s3_string}.

Both probes start at $r_{\rm UV}=20$ with $\dot r=\dot\theta=0$. We keep $M=0.5$, $\ell=1$, $\beta=1$, and $n=0$ or $0.2$, with $m=1$, $P_\phi=20$ for the particle and $m_{\mathrm{eff}}=1$ for the string. Here $m$ is a rest mass and $m_{\mathrm{eff}}$ is a tension coefficient, so these unit choices specify different probe energy scales. We match release positions and initial radial and polar velocities. Each probe retains the energy determined by its own release conditions. The string energy also changes with the release angle through Eq.~\eqref{eq:s3_energy0}.

\begin{table}[H]
\centering
\small
\begin{tabular}{cccccc}
\toprule
 $n$ & $\theta_0/\pi$ & $E_{\mathrm{particle}}$ & $E_{\mathrm{string}}$ & $t_{\mathrm{end,particle}}$ & $t_{\mathrm{end,string}}$\\
\midrule
 $0$ & $0.27,\ 0.73$ & $33.370$ & $300.401$ & $4.88758$ & $3.89024$\\
 $0.2$ & $0.27$ & $21.448$ & $300.490$ & $4.40347$ & $5.14311$\\
 $0.2$ & $0.73$ & $29.310$ & $300.490$ & $4.75456$ & $3.73326$\\
\bottomrule
\end{tabular}
\caption{Energies and coordinate times at $r-r_h=10^{-5}$ for common particle and string release positions. Both probes have $M=0.5$, $\ell=1$, $\beta=1$, $r_{\rm UV}=20$, and zero initial radial and polar velocities, with $m=1$, $P_\phi=20$ for the particle and $m_{\mathrm{eff}}=1$ for the string.}
\label{tab:ratio_setup}
\end{table}

Both particle trajectories remain in $g_{\phi\phi}>0$. The strings satisfy this condition away from the collapse treated in Appendix~\ref{app:s3_metric}. Each curve ends just before the earlier of its two cutoff times in Table~\ref{tab:ratio_setup}. At release both momenta vanish linearly in $t$, so their ratio has a finite $t\to0^+$ limit. We plot from $t=10^{-3}$ to avoid evaluating $0/0$ at release.

\begin{figure}[H]
\centering
{\includegraphics[width=0.48\textwidth]{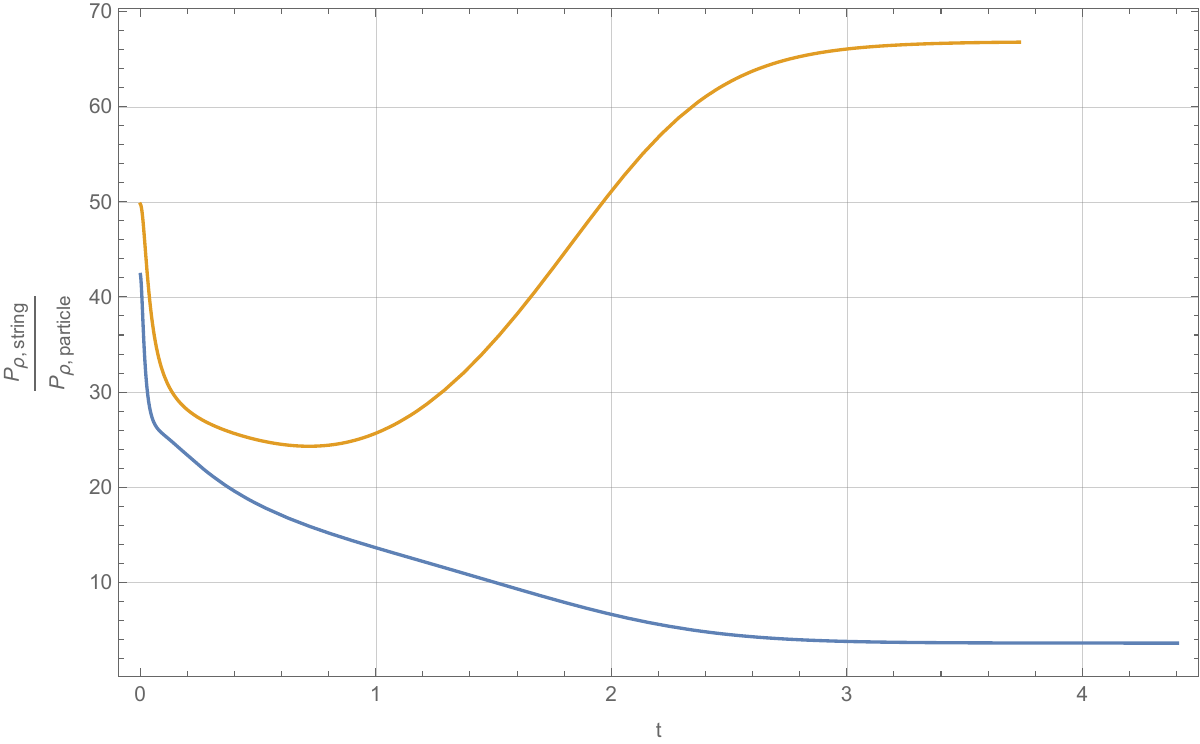}}
\hfill
{\includegraphics[width=0.48\textwidth]{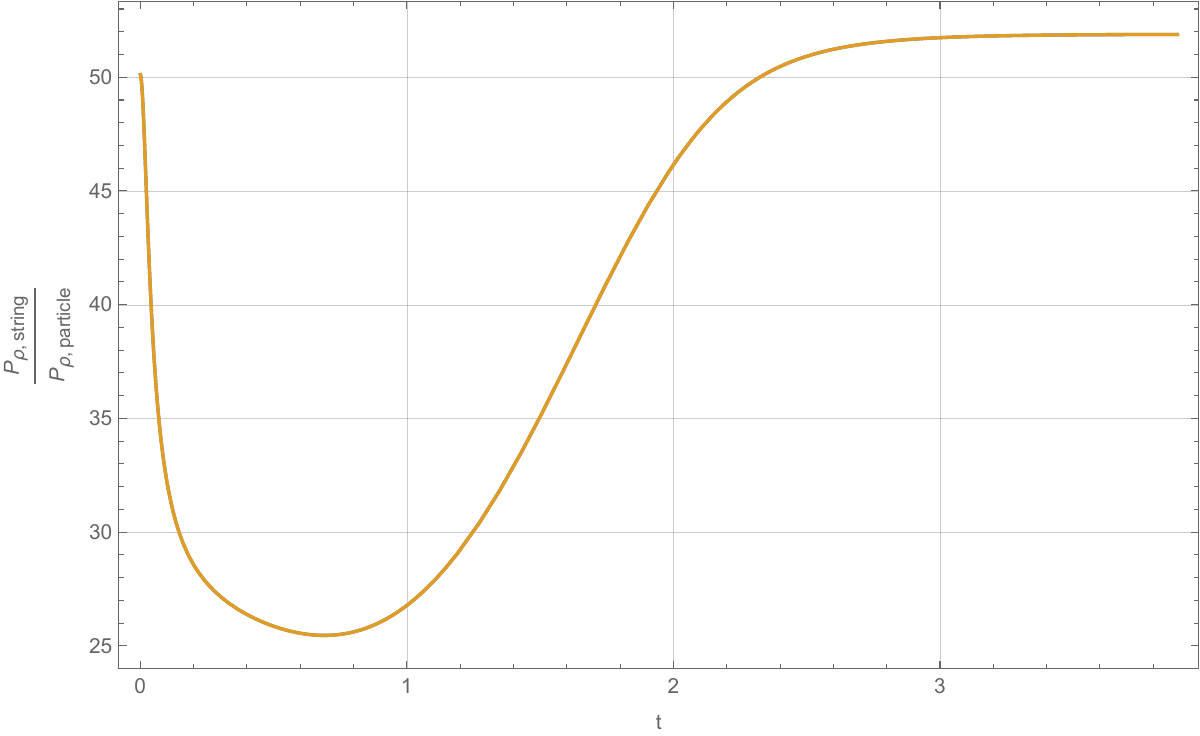}}
\caption{Growth-rate ratio $\Pi=P_{\rho,\mathrm{string}}/P_{\rho,\mathrm{particle}}$ for (a) $n=0.2$ and (b) $n=0$. The NM and FM release angles are $\theta_0=0.27\pi$ and $0.73\pi$, respectively. Both probes have $M=0.5$, $\ell=1$, $\beta=1$, $r_{\rm UV}=20$, and $\dot r(0)=\dot\theta(0)=0$. The particle has $m=1$ and $P_\phi=20$, and the string has $m_{\mathrm{eff}}=1$. Curves start at $t=10^{-3}$ and end just before the earlier $r-r_h=10^{-5}$ cutoff.}
\label{fig:s3_16}
\end{figure}

At $n=0$, reflection symmetry gives identical NM and FM curves in Figure~\ref{fig:s3_16}(b). The ratio falls from about $50.1$ near release to $25.46$ at $t\simeq0.691$, then rises. Its slope compares the fractional growth of the two momenta,
\[
 \frac{\dot\Pi}{\Pi}
 =\frac{\dot P_{\rho,\mathrm{string}}}{P_{\rho,\mathrm{string}}}
 -\frac{\dot P_{\rho,\mathrm{particle}}}{P_{\rho,\mathrm{particle}}}.
\]
The initial decrease means that particle momentum grows faster relative to its current value. At the minimum the two fractional growth rates agree. After the minimum the string momentum has the larger fractional growth. Both complexity rates remain positive throughout.

Nonzero $n$ separates the reflected preparations in Figure~\ref{fig:s3_16}(a). The FM ratio has a similar minimum, $24.30$ at $t\simeq0.717$, followed by an increase. The NM ratio instead decreases throughout the plotted interval, {since particle release from NM reaches the horizon cut off earlier near $t=4.40$,while due to inward outword motion string reach horizon near $t=5.14$ so rapid growth of momentum of particle start earlier which decrease the $\Pi$ }. All curves remain above unity for the stated mass, tension, and charge choices. This ordering concerns these separately normalized probes.

Table~\ref{tab:ratio_setup} shows the associated difference in the horizon approach. The NM particle reaches the cutoff before the string, while the FM string reaches it before the particle. The NM string at $0.27\pi$ moves inward throughout, so its declining ratio involves no radial reversal. It collapses once, near $t=2.144$, and the ratio remains smooth under the classical continuation in Appendix~\ref{app:s3_metric}.

The late plateaus have a different origin from the intermediate minima. At fixed $n$, both probes approach the same nonextremal horizon, and each momentum grows as $E\,e^{\kappa t}/\sqrt{f'(r_h)C_1}$. Their ratio therefore tends to
\begin{equation}
 \lim_{t\to\infty}\Pi(t)
 =\frac{E_{\mathrm{string}}}{E_{\mathrm{particle}}}
 \sqrt{\frac{C_{1,\mathrm{particle}}}{C_{1,\mathrm{string}}}}.
 \label{eq:ratio_limit}
\end{equation}
The common exponential factor cancels, leaving the energies and the constants $C_1$ set by the two trajectories. Evaluating these amplitudes near the horizon gives $\Pi(\infty)\simeq51.89$ at $n=0$, and $3.604$ (NM) and $66.85$ (FM) at $n=0.2$.

The late ratio therefore compares growth amplitudes while both complexity rates continue to grow exponentially. Together with its intermediate evolution, it connects the different probe dynamics to a shared horizon limit. The comparison remains tied to the stated mass, tension and charge normalizations.
\FloatBarrier
\section{Conclusions and future directions}
\label{sec:conclusions}

{At zero NUT charge, moving either probe to a release angle reflected across the equator leaves its proper momentum and accumulated complexity unchanged. In Taub--NUT--AdS$_4$, the coupling between time and azimuth lifts this equivalence in the $\beta=1$ chart. Under the proposal $\dot C=P_\rho$, the difference appears both in the motion after release and in the amplitude of the late-time growth.}

{For the particle, the angular barrier depends on $P_\phi-E\omega(\theta)$ and can persist even at $P_\phi=0$. At $n=0.2$ the particle released nearer the Misner string (NM) initially gains momentum faster for both axial momenta studied. At $P_\phi=20$ the farther particle (FM) has the larger momentum between two rate crossings. Its gain over that interval is too small to erase the initial NM lead in $C$. At $P_\phi=0$ the larger angular barrier slows NM and FM enters the near-horizon region first. FM overtakes NM in $P_\rho$ and only later in $C$, once the integral of its excess momentum compensates for the early NM lead.}

{The reflected strings begin with the same energy and the same leading quadratic growth. At $n=0.2$ the farther string falls directly inward. On the nearer trajectory, polar momentum builds up and drives an outward turn. The radial variation of the tension contribution then drives the string inward again. This excursion delays the rapid growth of $P_\rho$, and the farther string accumulates more complexity over the common time interval. At a radial turn, polar motion keeps $\dot C$ positive. At collapse, the circumference shrinks to zero at the regular axis. There $P_\rho$ approaches $E/\sqrt{f(r)}$ at a finite radius outside the horizon, so $C$ continues to grow with a finite slope.}

{Releasing the string at the same positions as the $P_\phi=20$ particle allows their rates to be compared at equal exterior times. At the nearer matched position the string collapses during uninterrupted infall, and the ratio $\Pi$ remains smooth. Close to the horizon, both rates grow as $e^{2\pi T_H t}$. This factor cancels in $\Pi$, leaving a ratio of amplitudes set by the probe energies and their paths to the horizon. Matching the release positions and velocities therefore leaves a dependence on the chosen particle mass, axial momentum and string tension.}

{The two reflected particle releases offer a boundary test of $\dot C=P_\rho$. In global AdS$_3$, one can construct the Krylov chain after projecting the boundary state onto a sector of fixed angular momentum \cite{QianLiTian2026}. An analogous calculation here would require identifying the two dual states at the same $P_\phi$ and determining their spread complexities from their return amplitudes \cite{Balasubramanian2022,StateSymmetry,ref2,ref5}. The bulk prescription predicts two rate crossings at $P_\phi=20$, with NM retaining its lead in accumulated complexity after release. At $P_\phi=0$, FM overtakes NM first in rate and then in accumulated complexity. Comparing this sequence with the boundary evolution would test how well the radial and polar momenta capture the effect of the release angle on quantum spreading.}

\section*{Acknowledgment}
AK is indebted to the authorities of Indian Institute of Technology, Roorkee for their unconditional support towards researches in basic sciences. JP was supported by National Natural Science Foundation of China under Grant No.~12075059, as well as by the start-up fund of USTC. The authors also want to thank Dibakar Roychowdhury for supervision and useful discussion. The authors are thankful to Carlos Nunez for comments on the manuscript.

\appendix

\setcounter{figure}{0}
\setcounter{table}{0}
\renewcommand{\thefigure}{\thesection.\arabic{figure}}
\renewcommand{\thetable}{\thesection.\arabic{table}}
\renewcommand{\theHfigure}{appendix.\thesection.\arabic{figure}}
\renewcommand{\theHtable}{appendix.\thesection.\arabic{table}}
\section{Supplementary derivations for Section 2}
\label{app:s2}
{At fixed $P_\phi$, the geodesic constraint relates the radial and polar momenta to the conserved energy $E$. It gives the initial rise of $P_\rho$ after release and its growth as the particle approaches the horizon.}

\subsection{Geodesic constraint and conservation of \texorpdfstring{$K$}{K}}
\label{app:reduction}
Let $\tau$ be proper time and use the normalization $g_{\mu\nu}(dx^\mu/d\tau)(dx^\nu/d\tau)=-1$. The covariant momenta satisfy
\begin{equation}
 P_\mu=mg_{\mu\nu}\frac{dx^\nu}{d\tau},
 \qquad P_t=-E.
 \label{app:pe1}
\end{equation}
The geodesic Hamiltonian can then be written as
\begin{equation}
 \begin{aligned}
 H_{\rm geo}
 &=\frac{g^{\mu\nu}P_\mu P_\nu}{2m}\\
 &=\frac1{2m}\left[
 -\frac{E^2}{f}+fP_r^2+
 \frac1\Sigma\left(P_\theta^2+
 \frac{(P_\phi-\omega E)^2}{\sin^2\theta}\right)\right]
 =-\frac m2.
 \end{aligned}
 \label{app:pe2}
\end{equation}
The angular dependence is contained in $V(\theta)=(P_\phi-\omega E)^2/\sin^2\theta$. Hamilton's equations give
\begin{equation}
 \frac{d\theta}{d\tau}=\frac{P_\theta}{m\Sigma},
 \qquad
 \frac{dP_\theta}{d\tau}=-\frac{V'(\theta)}{2m\Sigma}.
 \label{app:pe3}
\end{equation}
{Since $K=P_\theta^2+V(\theta)$, the two contributions to its derivative cancel,}
\begin{equation}
 \frac{dK}{d\tau}
 =2P_\theta\left[-\frac{V'}{2m\Sigma}\right]
 +V'\left[\frac{P_\theta}{m\Sigma}\right]=0.
 \label{app:pe4}
\end{equation}
{This establishes conservation of $K$ along the orbit, including a polar turning point where $P_\theta=0$. The cyclic equations determine the coordinate time and the azimuthal motion,}
\begin{equation}
 \frac{dt}{d\tau}
 =\frac1m\left[
 \frac E f+\frac{\omega(P_\phi-\omega E)}{\Sigma\sin^2\theta}
 \right],
 \qquad
 \frac{d\phi}{d\tau}=\frac{P_\phi-\omega E}{m\Sigma\sin^2\theta}.
 \label{app:pe5}
\end{equation}
Equations~\eqref{app:pe3} and \eqref{app:pe5} also give the kinetic angular form
\begin{equation}
 K=m^2\Sigma^2\left[\left(\frac{d\theta}{d\tau}\right)^2
 +\sin^2\theta\left(\frac{d\phi}{d\tau}\right)^2\right].
 \label{app:pe6}
\end{equation}
{Thus $K$ measures angular motion, and the NUT coupling enters through $P_\phi-\omega E$. Dividing the angular velocities by $dt/d\tau$ gives Eqs.~\eqref{eq:eom_theta} and \eqref{eq:eom_phi}.} The radial mass shell reads
\begin{equation}
 fP_r^2=\frac{E^2}{f}-m^2-\frac K\Sigma,
 \qquad
 \frac{dr}{d\tau}=\frac{fP_r}{m}.
 \label{app:pe7}
\end{equation}
{Taking $dr/d\tau<0$ after release gives the infalling branch in Eq.~\eqref{eq:eom_r}. Adding $P_\theta^2/\Sigma$ to $fP_r^2$ eliminates $K$ in favor of the polar potential,}
\begin{equation}
 P_\rho^2=\frac{E^2}{f}-m^2
 -\frac{(P_\phi-\omega E)^2}{\Sigma\sin^2\theta}.
 \label{app:pe8}
\end{equation}
{At release $P_r=P_\theta=0$. To find how quickly $P_\rho$ first grows, we therefore need the radial and polar accelerations at the release point.}

\subsection{Release expansion and the initial growth coefficient}
\label{app:release}
We first write the coefficient of the signed polar momentum as
\begin{equation}
 c_\theta(r,\theta)=
 \frac{f(r)\sin^2\theta}
 {E\bigl(\Sigma(r)\sin^2\theta-f(r)\omega^2(\theta)\bigr)
 +f(r)\omega(\theta)P_\phi}.
 \label{app:pe9}
\end{equation}
{The polar equations then read $\dot\theta=c_\theta P_\theta$ and $\dot P_\theta=-c_\theta V'/2$. Differentiating the first equation at release eliminates the term proportional to $P_\theta(0)$ and gives}
\begin{equation}
 \ddot\theta(0)=-\frac12c_\theta^2(r_{UV},\theta_0)V'(\theta_0),
 \qquad
 V'=\frac{4nE(P_\phi-\omega E)}{\sin\theta}
 -\frac{2(P_\phi-\omega E)^2\cos\theta}{\sin^3\theta}.
 \label{app:pe10}
\end{equation}
For the radial direction, the canonical equations derived from the geodesic constraint are
\begin{equation}
 \begin{aligned}
 \dot r&=
 \frac{f^2\Sigma\sin^2\theta}
 {E\Sigma\sin^2\theta-f\omega(E\omega-P_\phi)}P_r,\\
 \dot P_r&=
 \frac{f\Sigma\sin^2\theta}
 {2\bigl[E\Sigma\sin^2\theta-f\omega(E\omega-P_\phi)\bigr]}
 \left[-\frac{E^2f'}{f^2}-f'P_r^2+\frac{K\Sigma'}{\Sigma^2}\right].
 \end{aligned}
 \label{app:pe11}
\end{equation}
{Since $P_r(0)=0$, the initial radial acceleration depends only on $\dot P_r(0)$ and the coefficient of $P_r$ in the first line. Hence}
\begin{equation}
 \ddot r(0)=\frac12F_r(r_{UV},\theta_0),
 \label{app:pe12}
\end{equation}
where
\begin{equation}
 \begin{aligned}
 F_r(r_{UV},\theta_0)={}&
 \frac{f_{UV}^3\Sigma_{UV}^2\sin^4\theta_0}
 {\bigl[E\Sigma_{UV}\sin^2\theta_0-
 f_{UV}\omega_0(E\omega_0-P_\phi)\bigr]^2}\\
 &\times\left[-\frac{E^2f'_{UV}}{f_{UV}^2}
 +\frac{K\Sigma'_{UV}}{\Sigma_{UV}^2}\right].
 \end{aligned}
 \label{app:pe13}
\end{equation}
Primes on $f$ and $\Sigma$ are radial derivatives. {The Routhian is even in the radial and polar velocities. For release with both velocities zero, the coordinates are therefore even functions of $t$ near release,}
\begin{equation}
 \begin{aligned}
 r(t)&=r_{UV}+\frac14F_r(r_{UV},\theta_0)t^2+\mathcal O(t^4),\\
 \theta(t)&=\theta_0-\frac14c_\theta^2(r_{UV},\theta_0)
 V'(\theta_0)t^2+\mathcal O(t^4).
 \end{aligned}
 \label{app:pe14}
\end{equation}
{The common square root in the momenta in Eq.~\eqref{part:eq9} reduces at release to $\sqrt{f_{UV}\Sigma_{UV}}\sin\theta_0$. Combining those momenta in $P_\rho^2=fP_r^2+P_\theta^2/\Sigma$ and substituting Eq.~\eqref{app:pe14} gives, for small positive $t$,}
\begin{equation}
 \begin{aligned}
 P_\rho(t)&=P_0t+\mathcal O(t^3),\\
 P_0&=\frac{M_J(r_{UV},\theta_0)}
 {2\sqrt{f_{UV}\Sigma_{UV}}\sin\theta_0}
 \left[
 \frac{F_r^2(r_{UV},\theta_0)}{f_{UV}}
 +\Sigma_{UV}c_\theta^4(r_{UV},\theta_0)
 [V'(\theta_0)]^2
 \right]^{1/2}.
 \end{aligned}
 \label{app:pe15}
\end{equation}
{The first term under the square root comes from the radial acceleration. The second contains the polar force at release and can be written explicitly as}
\[
 \frac{\Sigma_{UV}f_{UV}^4\sin^8\theta_0[V'(\theta_0)]^2}
 {\bigl[E(\Sigma_{UV}\sin^2\theta_0-f_{UV}\omega_0^2)
 +f_{UV}\omega_0P_\phi\bigr]^4}.
\]
Integrating the rate with $C(0)=0$ then gives
\begin{equation}
 C(t)=\frac{P_0}{2}t^2+\mathcal O(t^4).
 \label{app:pe16}
\end{equation}
{The initial accelerations thus fix the coefficient of the quadratic onset of complexity. At the other end of the trajectory a common horizon fixes the late growth exponent, although the amplitude can still depend on the release.}

\subsection{Near-horizon behavior}
\label{app:horizon}
Consider a future-directed infalling trajectory approaching a nonextremal outer horizon, with $E>0$, $0<\theta_h<\pi$, and finite angular terms in Eq.~\eqref{app:pe8}. The trajectories in Section~\ref{sec:particle} satisfy these conditions.

Write $f'_h=f'(r_h)>0$. The horizon expansion and the inward radial equation give
\begin{equation}
 f(r)=f'_h(r-r_h)+\mathcal O((r-r_h)^2),
 \qquad
 \dot r=-f\,[1+\mathcal O(f)].
 \label{app:pe17}
\end{equation}
{In Eq.~\eqref{eq:eom_r}, the factors involving $E$ and $\theta$ cancel to leading order at $r_h$. Integrating the remaining inward velocity yields}
\begin{equation}
 \begin{aligned}
 r(t)-r_h&=C_1e^{-f'_ht}
 \bigl[1+\mathcal O(e^{-f'_ht})\bigr],\\
 f(r(t))&=f'_hC_1e^{-2\kappa t}
 \bigl[1+\mathcal O(e^{-2\kappa t})\bigr],
 \qquad \kappa=\frac{f'_h}{2}=2\pi T_H.
 \end{aligned}
 \label{app:pe18}
\end{equation}
{With $t=0$ at release, the full radial trajectory fixes $C_1$.}

For finite angular momenta, Eqs.~\eqref{eq:eom_theta}, \eqref{eq:eom_phi} and \eqref{eq:force} imply $\dot\theta=\mathcal O(f)$, $\dot\phi=\mathcal O(f)$ and $\dot P_\theta=\mathcal O(f)$. In particular,
\begin{equation}
 \theta(t)=\theta_h+\mathcal O(e^{-2\kappa t}).
 \label{app:pe19}
\end{equation}
{This explains the late plateaus in the polar-angle plots. The angle changes ever more slowly in coordinate time, even if $P_\theta$ remains finite and nonzero. The leading term in Eq.~\eqref{app:pe8} is then $E^2/f$, so}
\begin{equation}
 P_\rho=\frac E{\sqrt f}\,[1+\mathcal O(f)]
 =\frac E{\sqrt{f'_hC_1}}e^{\kappa t}
 \bigl[1+\mathcal O(e^{-2\kappa t})\bigr].
 \label{app:pe20}
\end{equation}
Its integral has the form
\begin{equation}
 C(t)=\frac{P_\rho(t)}\kappa+\text{constant}
 +\mathcal O(e^{-\kappa t}).
 \label{app:pe21}
\end{equation}
{The early part of the orbit and $C(0)=0$ fix the additive constant. At a common late time, the momentum amplitude depends on both $E$ and $C_1$. The two releases can consequently have different rates even though they approach the same horizon.}

\subsection{Metric condition and angular motion}
\label{app:diagnostics}
{For the release conditions in Eqs.~\eqref{eq:parameters}--\eqref{eq:release}, the azimuthal metric coefficient and the polar force explain two features of the trajectories. The former determines the character of the azimuthal circles, while the latter determines how the polar momentum changes.}

\begin{figure}[H]
\centering
\includegraphics[width=.6\linewidth]{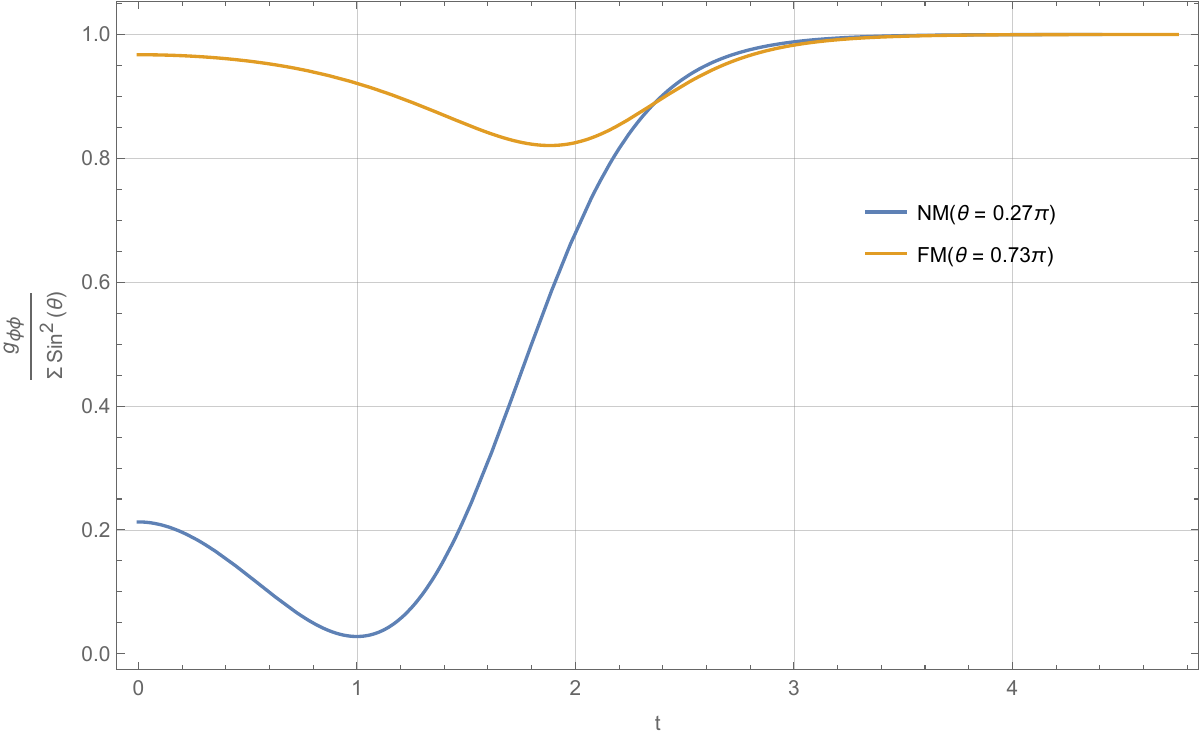}
\caption{{Metric ratio $g_{\phi\phi}/[\Sigma(r)\sin^2\theta]$ along the $n=0.2$ trajectories for $P_\phi=20$. NM and FM start at $\theta_0=0.27\pi$ and $0.73\pi$, respectively, with the remaining parameters and release conditions in Eqs.~\eqref{eq:parameters}--\eqref{eq:release}.}}
\label{appfig:metric20}
\end{figure}

\paragraph{Azimuthal spacelike-orbit condition.}
The ratio in Figure~\ref{appfig:metric20} is
\begin{equation}
 \frac{g_{\phi\phi}}{\Sigma\sin^2\theta}
 =1-\frac{f\omega^2}{\Sigma\sin^2\theta}.
 \label{app:metric-ratio}
\end{equation}
{For $P_\phi=20$ and $n=0.2$, the NM curve reaches a minimum of approximately $0.0280$ near $t=1.00$, while the FM minimum is $0.821$ near $t=1.88$. The deeper NM minimum shows that $f\omega^2$ nearly cancels $\Sigma\sin^2\theta$ during part of the infall. Both minima are positive, so the azimuthal circles remain spacelike along these trajectories. As $f\to0$, both curves approach one because the limiting polar angles lie away from the axis.}

\begin{figure}[H]
\centering
\includegraphics[width=.50\linewidth]{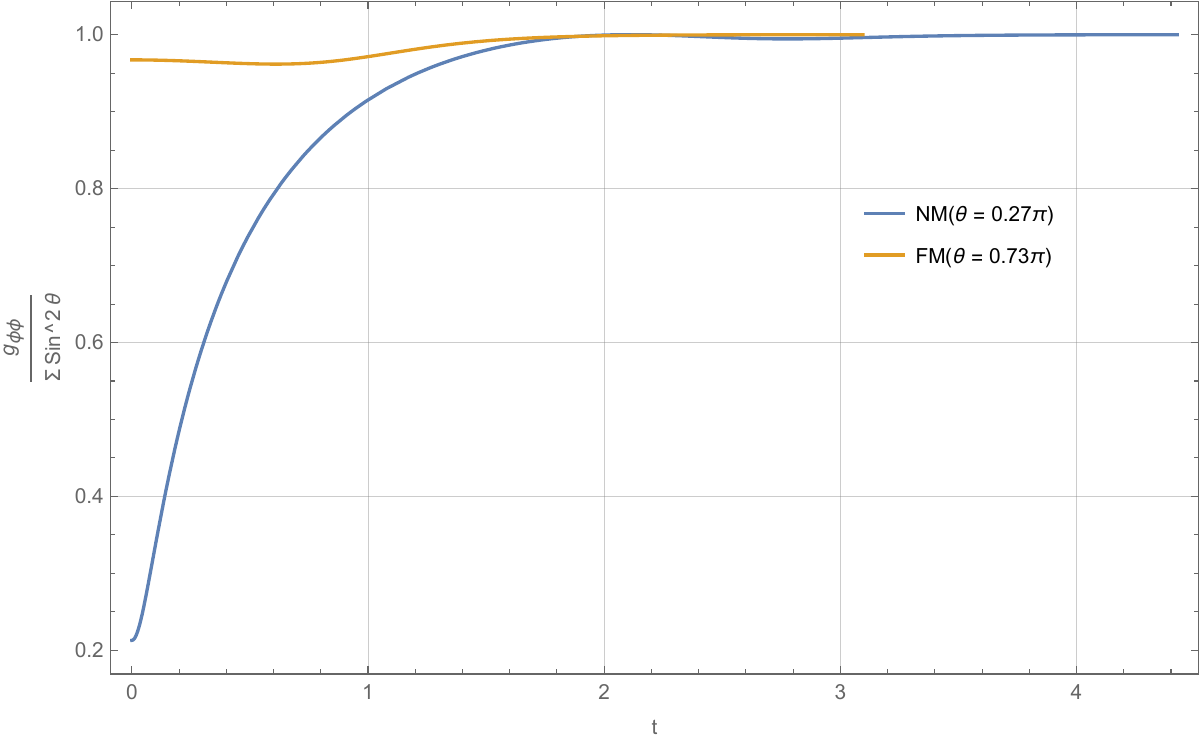}
\caption{{Metric ratio $g_{\phi\phi}/[\Sigma(r)\sin^2\theta]$ for $P_\phi=0$ at $n=0.2$, with the same two release positions as in Figure~\ref{appfig:metric20}.}}
\label{appfig:metric0}
\end{figure}

{At $P_\phi=0$, the NM curve in Figure~\ref{appfig:metric0} reaches one as the particle crosses the regular axis at $\theta=\pi$ in Figure~\ref{part:fig4}. At the axis the azimuthal circle shrinks to a point, so both $g_{\phi\phi}$ and $\Sigma\sin^2\theta$ vanish. The ratio has a regular limit there because $\omega^2/\sin^2\theta\to0$ for $\beta=1$. Away from the axis both curves remain positive.}

\begin{figure}[H]
\centering
\includegraphics[width=0.48\textwidth]{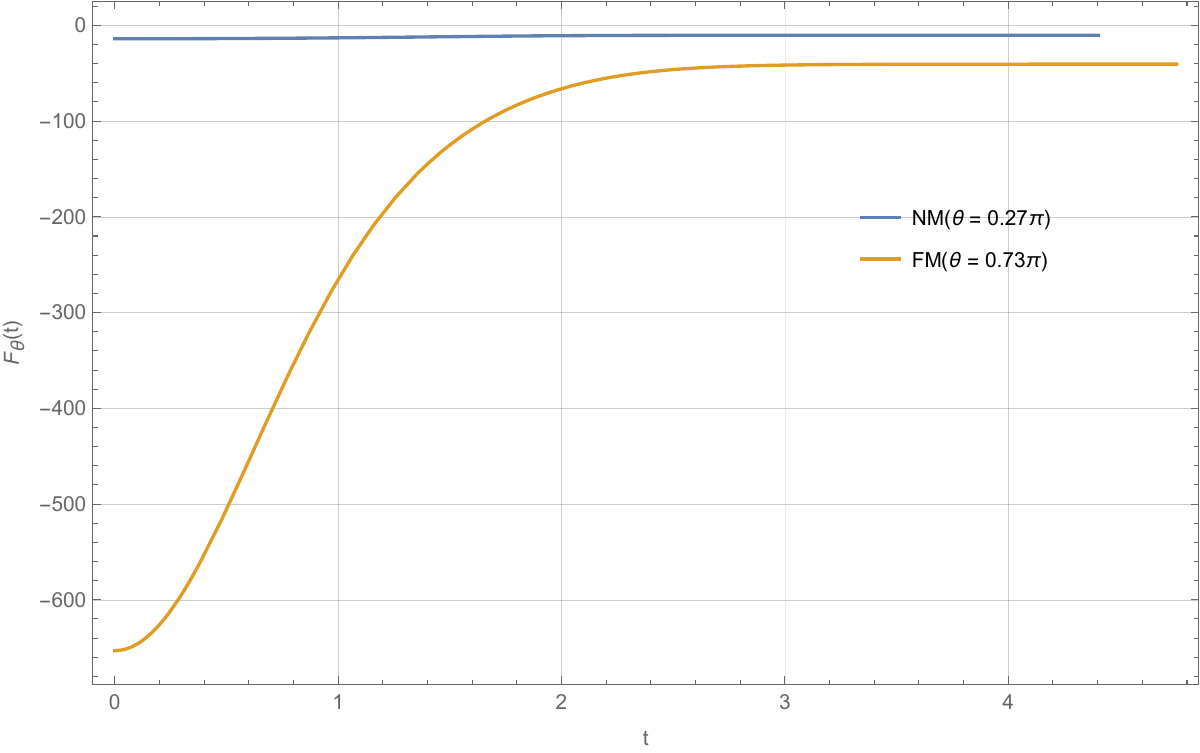}
\hfill
\includegraphics[width=0.48\textwidth]{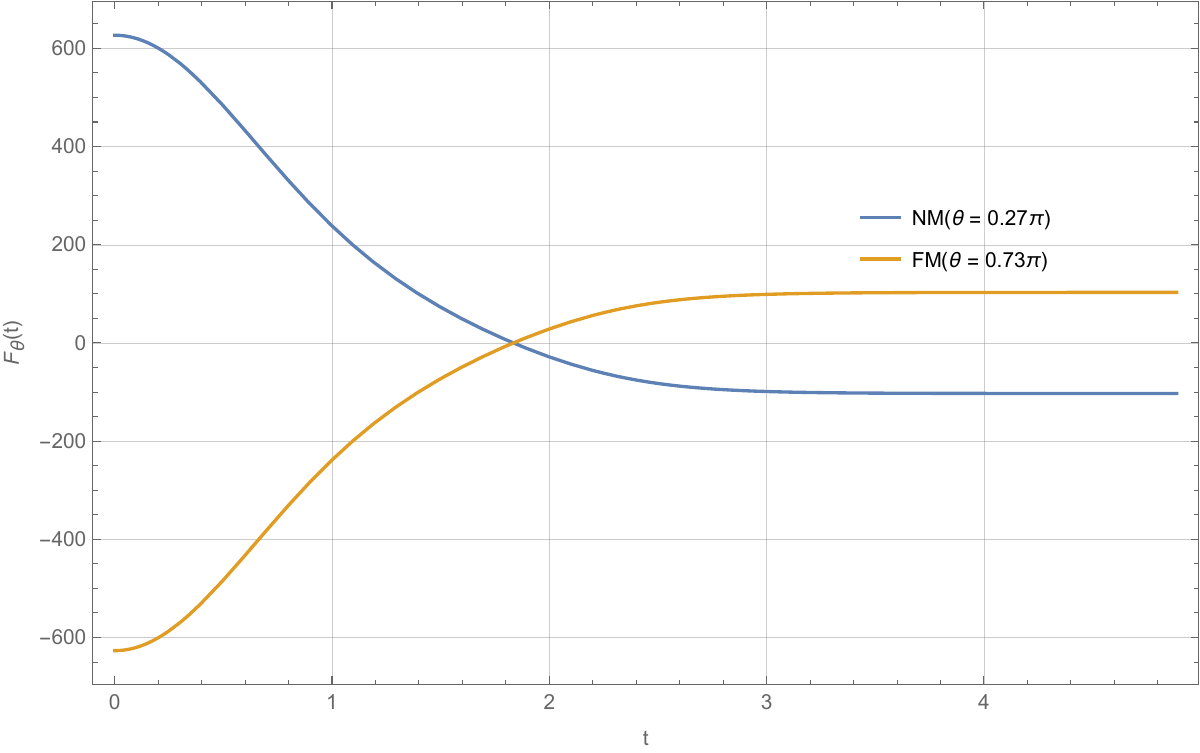}
\caption{{Angular-force function $F_\theta=-V'(\theta)/2$ for $P_\phi=20$ at (a) $n=0.2$ and (b) $n=0$. The release parameters are those of Figure~\ref{appfig:metric20}.}}
\label{appfig:force20}
\end{figure}

\paragraph{Angular force.}
{Figure~\ref{appfig:force20} shows $F_\theta=-V'(\theta)/2$ for $P_\phi=20$. At $n=0$, only the term proportional to $\cos\theta$ in Eq.~\eqref{eq:force} survives. The forces on the reflected trajectories have opposite signs and each changes sign at the equator. There $\dot P_\theta$ vanishes, while $P_\theta$ can carry the particle across the equator.}

{At $n=0.2$ the two terms in $F_\theta$ at release are approximately $+51.755$ and $-65.733$ for NM, and $-402.584$ and $-250.530$ for FM. They partly cancel for NM and reinforce each other for FM, explaining the larger initial deflection of the FM trajectory in Figure~\ref{part:fig2}. After FM crosses the equator its first term becomes positive, while the total force remains negative. Near the horizon the factor relating $F_\theta$ to $\dot P_\theta$ is of order $f$, as is the factor relating $P_\theta$ to $\dot\theta$. This accounts for the angular plateaus even when the force remains finite.}

\begin{figure}[H]
\centering
\includegraphics[width=0.48\textwidth]{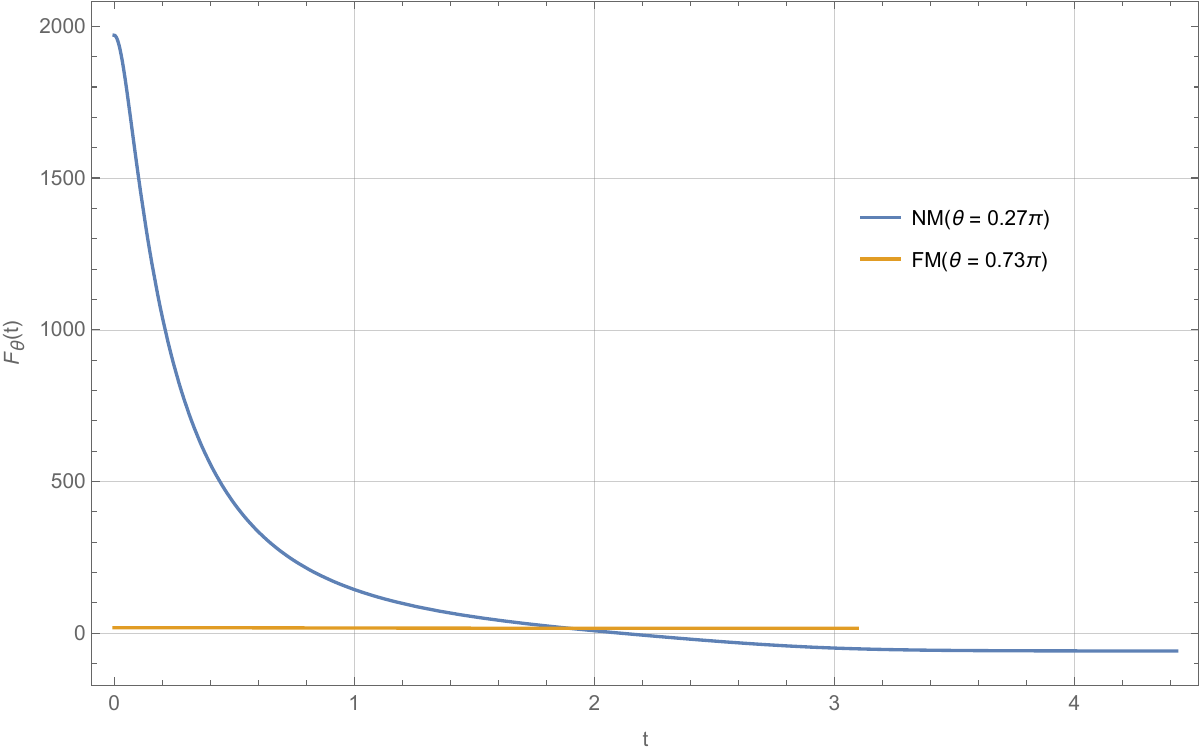}
\hfill
\includegraphics[width=0.48\textwidth]{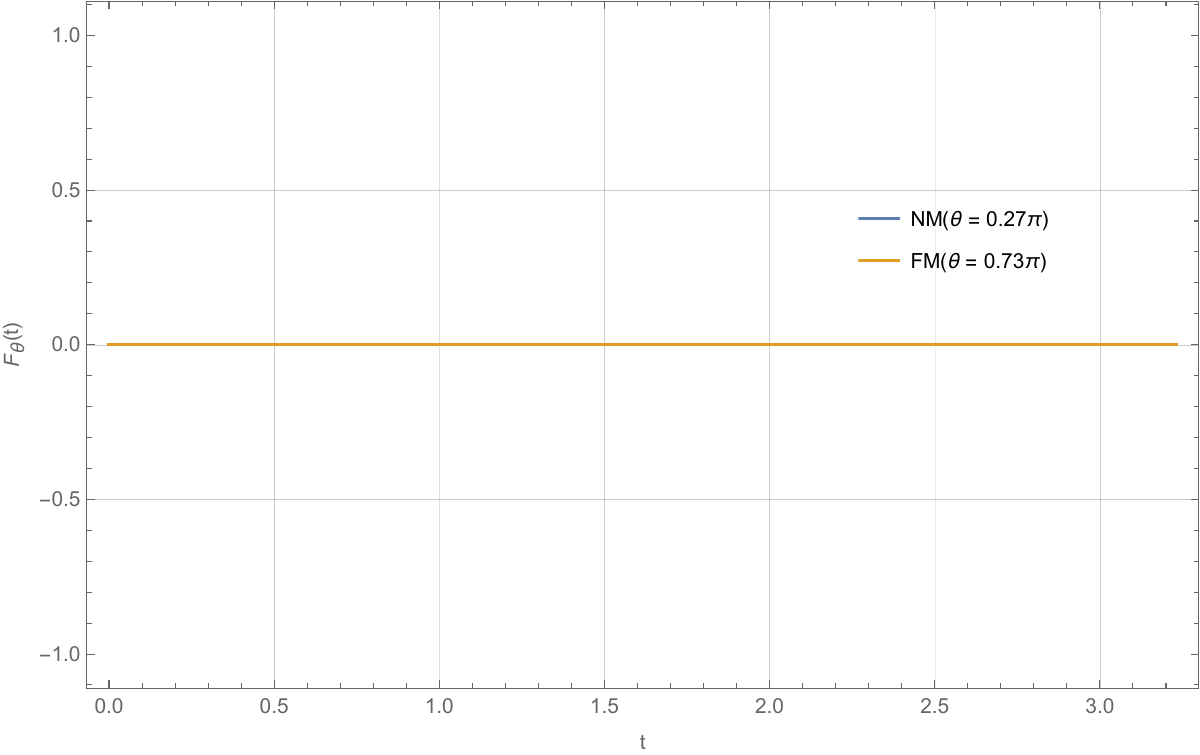}
\caption{{Angular-force function $F_\theta=-V'(\theta)/2$ for $P_\phi=0$ at (a) $n=0.2$ and (b) $n=0$, with the same release conditions as in Figure~\ref{appfig:force20}.}}
\label{appfig:force0}
\end{figure}

{For $P_\phi=0$ the polar force vanishes identically at $n=0$, as shown in Figure~\ref{appfig:force0}(b). At $n=0.2$ the force on NM is initially much larger than that on FM. It decreases as NM approaches the regular axis and changes sign as the particle passes through it. At the crossing $V$ vanishes, so Eq.~\eqref{eq:K} gives $P_\theta^2=K$. The finite polar momentum accounts for the passage through the axis in Figure~\ref{part:fig4}(a). FM experiences a much weaker force and stays close to its release angle.}

\FloatBarrier
\subsection{Momentum and complexity at equal times}
\label{app:equal}
The constants in Table~\ref{tab:particle} follow from Eq.~\eqref{eq:Einit}. For numerical evolution from rest, the radial equation is
\begin{equation}
 m^2\frac{d^2r}{d\tau^2}
 =-\frac12\frac{d}{dr}\left[f(r)\left(m^2+\frac K\Sigma\right)\right].
 \label{app:pe23}
\end{equation}
{Together with Eqs.~\eqref{app:pe3} and \eqref{app:pe5}, this equation gives $r(t)$ and $\theta(t)$. We evaluate $P_\rho(t)$ on each orbit and integrate from the common release time to obtain $C(t)=\int_0^tP_\rho(t')\,dt'$. Table~\ref{app:equal20} compares the two particles at the same coordinate time.}

\begin{table}[H]
\centering
\begin{tabular}{rrrrr}
\toprule
$t$ & $P_\rho$ (NM) & $P_\rho$ (FM) & $C$ (NM) & $C$ (FM)\\
\midrule
0.5 & 6.86476 & 6.27296 & 1.74061 & 1.53769\\
1.0 & 13.54440 & 13.86421 & 6.81306 & 6.50132\\
2.0 & 46.97309 & 40.38892 & 32.48482 & 31.24693\\
4.0 & 1687.75496 & 1210.92068 & 930.81372 & 680.49230\\
\bottomrule
\end{tabular}
\caption{Proper momentum and complexity at equal times for $n=0.2$ and {$P_\phi=20$, with the remaining parameters in Eq.}~\eqref{eq:parameters}. NM and FM have $\theta_0=0.27\pi$ and $0.73\pi$, respectively.}
\label{app:equal20}
\end{table}

{The proper-momentum curves in Figure~\ref{part:fig5} cross near $t=0.865$ and $1.532$. At $t=1.0$, Table~\ref{app:equal20} shows that FM already has the larger rate, while NM still has the larger complexity. The intervening interval of faster FM growth recovers only part of the early NM lead. Thus the NM complexity in Figure~\ref{part:fig6} remains larger throughout the common interval $0<t\leq4.40347$.}

At the smaller cutoff $r-r_h=10^{-7}$, the near-horizon coefficients are $C_1\simeq105.1$ (NM) and $381.4$ (FM), which give
\[
 \frac{E}{\sqrt{f'(r_h)C_1}}\simeq1.0919\quad({\rm NM}),
 \qquad 0.7832\quad({\rm FM}).
\]
{With the same time origin at release, the larger NM amplitude accounts for its larger late-time momentum. The particle calculation thus relates the complexity ordering to the integrated momentum along each geodesic. For the string, the corresponding radial and polar evolution also depends on tension and the world-sheet constraints discussed in Appendix~B.}
\FloatBarrier

\section{Supplementary derivations for Section 3}
\label{s3app:derivations}
The string derivation starts from the full world-sheet action and follows the radial and polar motion of the symmetric configuration. The expansions and supporting plots explain its initial growth, collapse events and final horizon approach.
\setcounter{figure}{0}
\setcounter{table}{0}
\renewcommand{\thefigure}{\thesection.\arabic{figure}}
\renewcommand{\thetable}{\thesection.\arabic{table}}
\renewcommand{\theHfigure}{appendix.\thesection.\arabic{figure}}
\renewcommand{\theHtable}{appendix.\thesection.\arabic{table}}

\FloatBarrier
\subsection{World-sheet action and canonical equations}
\label{app:s3_action}
For the embedding in the main text, the induced metric has components
\begin{equation}
\begin{aligned}
 h_{\tau\tau}&=-f+\dot\rho^2+2f\omega\dot\phi_0
                  +g_{\phi\phi}\dot\phi_0^2,\\
 h_{\tau\sigma}&=\epsilon'(f\omega+g_{\phi\phi}\dot\phi_0),
 \qquad h_{\sigma\sigma}=(\epsilon')^2g_{\phi\phi}.
\end{aligned}
\label{s3app:induced}
\end{equation}
Here $\tau=t$ is world-sheet time. Taking the determinant gives
\begin{equation}
 -\det h=(\epsilon')^2
 \left[f\Sigma\sin^2\theta-g_{\phi\phi}\dot\rho^2\right]
 =(\epsilon')^2D.
\label{s3app:determinant}
\end{equation}
The dependence on $\dot\phi_0$ cancels. For the periodic azimuthal string, changing $\phi_0$ relabels points along the same curve and supplies no independent axial momentum. The Nambu--Goto action is therefore
\begin{equation}
 S_{\mathrm{NG}}=-T\int dt\,d\sigma\,|\epsilon'|\sqrt D
 =\int dt\,L,\qquad L=-m_{\mathrm{eff}}\sqrt D.
\label{s3app:NG}
\end{equation}
We choose $\epsilon'>0$, so the positive coefficient is $m_{\mathrm{eff}}=T\int d\sigma\,\epsilon'=2\pi T$ for one complete covering.

\paragraph{Consistency with the full string equations.}
Substitution into the action alone does not check variations that change the string's shape. We therefore start from the full Nambu--Goto equations,
\[
 \mathcal E_\mu\equiv
 \partial_a\mathcal J^a_\mu
 -\frac12\sqrt{-h}\,h^{ab}\partial_\mu g_{\nu\lambda}
 \partial_aX^\nu\partial_bX^\lambda=0,
 \qquad
 \mathcal J^a_\mu=\sqrt{-h}\,h^{ab}g_{\mu\nu}\partial_bX^\nu.
\]
On the embedding, all $\mathcal J^\sigma_\mu$ are independent of $\sigma$; the factor $\epsilon'$ cancels from them. In particular,
\[
 \mathcal J^\tau_\phi=0,\qquad
 \mathcal J^\sigma_\phi=\sqrt D,\qquad
 \mathcal J^\tau_t=\frac{\epsilon' f\Sigma\sin^2\theta}{\sqrt D}.
\]
Since the metric is independent of $t$ and $\phi$, the azimuthal equation holds identically and the time equation gives energy conservation. The two transverse equations factor by $\epsilon'$ and become
\[
\begin{aligned}
 \frac{d}{dt}\left(\frac{g_{\phi\phi}\dot r}{f\sqrt D}\right)
 +\frac{\partial_rD}{2\sqrt D}&=0,\\
 \frac{d}{dt}\left(\frac{\Sigma g_{\phi\phi}\dot\theta}{\sqrt D}\right)
 +\frac{\partial_\theta D}{2\sqrt D}&=0.
\end{aligned}
\]
These are exactly the Euler--Lagrange equations of $L$ above. Their solutions conserve $E$, so they satisfy every bulk string equation, including variations with $\sigma$ dependence. The momentum density $\mathcal P_\mu=-T\mathcal J^\tau_\mu$ also obeys both string constraints,
\[
 \mathcal P_\mu\partial_\sigma X^\mu=0,\qquad
 g^{\mu\nu}\mathcal P_\mu\mathcal P_\nu
 +T^2g_{\mu\nu}\partial_\sigma X^\mu\partial_\sigma X^\nu=0.
\]
No extra orthogonality condition on $h_{\tau\sigma}$ is needed in the gauge $t=\tau$. Finally, periodicity cancels the spatial boundary term
\[
 \delta S_{\mathrm{boundary}}
 =-T\int dt\,
 \left[\mathcal J^\sigma_\mu\delta X^\mu\right]_{0}^{2\pi}=0.
\]
This proves consistency of the periodic ansatz wherever $D>0$ and $g_{\phi\phi}>0$. Appendix~\ref{app:s3_metric} treats the isolated collapse points separately.

At a radial turning point, $p_r=0$ and
\begin{equation}
 \ddot r=-\frac{f^2}{2E^2(1-\chi)}\,
 \left.\partial_r V_{\mathrm{eff}}\right|_{\theta,p_\theta}.
\label{s3app:turningforce}
\end{equation}
At the inner and outer NM turns, the negative and positive radial derivatives give outward and inward accelerations, respectively. These signed equations follow the motion through each reversal and also determine how momentum first develops from the release conditions.

\FloatBarrier
\subsection{Release accelerations and initial growth}
\label{app:s3_early}
At release, $p_r=p_\theta=0$ and $E^2=W(r_{UV},\theta_0)$. Hence the momentum slopes are
\begin{equation}
 \dot p_r(0)=-\frac{m_{\mathrm{eff}}(f\Sigma)'_{UV}\sin\theta_0}
 {2\sqrt{f_{UV}\Sigma_{UV}}},
 \qquad
 \dot p_\theta(0)=-m_{\mathrm{eff}}\sqrt{f_{UV}\Sigma_{UV}}\cos\theta_0.
\label{s3app:initialforces}
\end{equation}
The twist term in Eq.~\eqref{eq:s3_motion} vanishes initially because $E^2-W=0$. The conversion from momenta to velocities still depends on $g_{\phi\phi}$ and gives
\begin{equation}
\begin{aligned}
 \ddot r(0)&=-\frac{f_{UV}(f\Sigma)'_{UV}\sin^2\theta_0}
 {2g_{\phi\phi}(r_{UV},\theta_0)},\\
 \ddot\theta(0)&=-\frac{f_{UV}\sin\theta_0\cos\theta_0}
 {g_{\phi\phi}(r_{UV},\theta_0)}.
\end{aligned}
\label{s3app:initialaccelerations}
\end{equation}
The string Lagrangian is even in $\dot r$ and $\dot\theta$, so the release solution has even coordinate expansions and odd momentum expansions. For $t>0$, Eq.~\eqref{eq:s3_prho} then gives
\begin{equation}
\begin{aligned}
 P_\rho(t)&=Ft+\mathcal O(t^3),\qquad
 C(t)=\frac F2t^2+\mathcal O(t^4),\\
 F^2&=f_{UV}\dot p_r^2(0)+\frac{\dot p_\theta^2(0)}{\Sigma_{UV}}\\
 &=m_{\mathrm{eff}}^2\left[
 \frac{[(f\Sigma)'_{UV}]^2\sin^2\theta_0}{4\Sigma_{UV}}
 +f_{UV}\cos^2\theta_0\right].
\end{aligned}
\label{s3app:initialF}
\end{equation}
The reflected preparations therefore have the same leading $F$ at fixed $n$, while their accelerations and higher coefficients can differ.

To keep the next order explicit, define $B=f/(1-\chi)$, $a_r=\ddot r(0)$, and $a_\theta=\ddot\theta(0)$. Write $\dot p_i(t)=\dot p_i(0)+c_it^2+\mathcal O(t^4)$ for $i=r,\theta$. Differentiating the canonical equations gives
\begin{equation}
\begin{aligned}
 c_r={}&-\frac1{2E}\left[
 \frac{W_{rr}a_r+W_{r\theta}a_\theta}{2}
 +B_rF^2+Bf'\dot p_r^2(0)
 -B\frac{\Sigma'}{\Sigma^2}\dot p_\theta^2(0)\right]_0,\\
 c_\theta={}&-\frac1{2E}\left[
 \frac{W_{\theta r}a_r+W_{\theta\theta}a_\theta}{2}
 +B_\theta F^2\right]_0,\\
 G={}&\frac12 f'_{UV}a_r\dot p_r^2(0)
 -\frac{\Sigma'_{UV}a_r}{2\Sigma_{UV}^2}\dot p_\theta^2(0)
 +\frac23\left[f_{UV}\dot p_r(0)c_r
 +\frac{\dot p_\theta(0)c_\theta}{\Sigma_{UV}}\right].
\end{aligned}
\label{s3app:cubiccoefficients}
\end{equation}
The subscript $0$ means evaluation at $(r_{UV},\theta_0)$. These coefficients give
\begin{equation}
\begin{aligned}
 P_\rho^2&=F^2t^2+Gt^4+\mathcal O(t^6),\\
 P_\rho&=Ft+\frac{G}{2F}t^3+\mathcal O(t^5),
 \qquad C=\frac F2t^2+\frac{G}{8F}t^4+\mathcal O(t^6).
\end{aligned}
\label{s3app:nextorder}
\end{equation}
The scale $t_c=F/\sqrt{|G|}$ marks when the two displayed terms in $P_\rho^2$ become comparable. For NM at $n=0.2$, the cubic polar-momentum expansion gives the estimate
\begin{equation}
 t_\times\simeq\sqrt{\frac{3|\dot p_\theta(0)|}{c_\theta}}.
\label{s3app:crossestimate}
\end{equation}
It estimates the first zero of $p_\theta$ near release, rather than an exact crossing time. Table~\ref{s3app:earlytable} gives the coefficients for the three cases.
\begin{table}[tbp]
\centering
\begin{tabular}{lccc}
\toprule
 & $n=0$ & $n=0.2$ & $n=0.2$\\
 & $\theta_0=0.25\pi$ & $\theta_0=0.75\pi$ & $\theta_0=0.25\pi$\\
\midrule
$F$ & $566.55$ & $566.69$ & $566.69$\\
$a_\theta$ & $-1.00$ & $+1.03$ & $-15.46$\\
$G$ & $-1.7\times10^8$ & $-1.8\times10^8$ & $-2.8\times10^9$\\
$t_c$ & $0.043$ & $0.043$ & $0.011$\\
$t_\times$ & --- & --- & $2.4\times10^{-3}$\\
\bottomrule
\end{tabular}
\caption{Release coefficients for $M=0.5$, $\ell=1$, $\beta=1$, $m_{\mathrm{eff}}=1$, and $r_{UV}=20$. The time $t_\times$ is the cubic estimate in Eq.~\eqref{s3app:crossestimate}.}
\label{s3app:earlytable}
\end{table}
The smaller $t_c$ for NM means that higher terms affect its growth earlier. Equal leading coefficients for reflected release positions therefore leave room for different subsequent momentum histories. The final horizon approach isolates the part of the growth fixed by the background geometry.

\subsection{Near-horizon growth}
\label{app:s3_late}
Consider the final inward motion towards a nonextremal outer horizon, with $E>0$, finite $p_\theta$, and $0<\theta_h<\pi$. These conditions make $\chi=\mathcal O(f)$ and the angular terms finite. The exact momentum formula factorizes as
\begin{equation}
 P_\rho^2=(1-\chi)
 \left(\frac{E^2}{f}-m_{\mathrm{eff}}^2\Sigma\sin^2\theta\right),
 \qquad
 P_\rho=\frac E{\sqrt f}\,[1+\mathcal O(f)].
\label{s3app:momentumhorizon}
\end{equation}
Using the inward sign in Eq.~\eqref{eq:s3_velocities} gives $\dot r=-f[1+\mathcal O(f)]$. With $f'_h=f'(r_h)>0$,
\begin{equation}
\begin{aligned}
 f(r)&=f'_h(r-r_h)+\mathcal O((r-r_h)^2),\\
 r(t)-r_h&=C_1e^{-2\kappa t}
 \left[1+\mathcal O(e^{-2\kappa t})\right],
 \qquad \kappa=\frac{f'_h}{2}=2\pi T_H.
\end{aligned}
\label{s3app:radialhorizon}
\end{equation}
Here $T_H$ is the Hawking temperature, distinct from the string tension $T$. Substitution and integration give
\begin{equation}
\begin{aligned}
 P_\rho(t)&=Ae^{\kappa t}
 \left[1+\mathcal O(e^{-2\kappa t})\right],
 \qquad A=\frac E{\sqrt{f'_hC_1}},\\
 C(t)&=\frac{P_\rho(t)}\kappa+c_0
 +\mathcal O(e^{-\kappa t}),\\
 c_0&=\lim_{t\to\infty}\left[C(t)-\frac{P_\rho(t)}\kappa\right].
\end{aligned}
\label{s3app:lateC}
\end{equation}
The full trajectory fixes $C_1$ and $c_0$. Equal release energies therefore allow different late amplitudes, while the horizon fixes the exponent. Table~\ref{s3app:latetable} also gives the limits $\theta_h=\lim_{t\to\infty}\theta(t)$ and $p_\theta^h=\lim_{t\to\infty}p_\theta(t)$.
\begin{table}[tbp]
\centering
\begin{tabular}{lccc}
\toprule
 & $n=0$ & $n=0.2$ & $n=0.2$\\
 & $\theta_0=0.25\pi$ & $\theta_0=0.75\pi$ & $\theta_0=0.25\pi$\\
\midrule
$r_h$ & $0.6823$ & $0.6455$ & $0.6455$\\
$\kappa$ & $1.756$ & $1.836$ & $1.836$\\
$A$ & $51.5$ & $49.0$ & $1.89\times10^{-3}$\\
$c_0$ & $\simeq8.7$ & $\simeq4.1$ & $\simeq738$\\
$\theta_h/\pi$ & $0.2366$ & $0.7765$ & $0.8041$\\
$p_\theta^h$ & $-8.5$ & $+23.4$ & $-254.8$\\
\bottomrule
\end{tabular}
\caption{Horizon limits and late coefficients for the parameters in Table~\ref{s3app:earlytable}, with $t=0$ at release and $C(0)=0$. The amplitude $A$ and constant $c_0$ follow Eq.~\eqref{s3app:lateC}.}
\label{s3app:latetable}
\end{table}
At fixed $n$, the common exponent determines the final time dependence, while the amplitudes and additive constants connect it to the preceding motion. The angular plots below separate the slowing near the horizon from the regular-axis collapses along the NM trajectory.
\FloatBarrier
\subsection{Metric condition and polar angle}
\label{app:s3_metric}
\begin{figure}[H]
\centering
\includegraphics[width=0.62\linewidth]{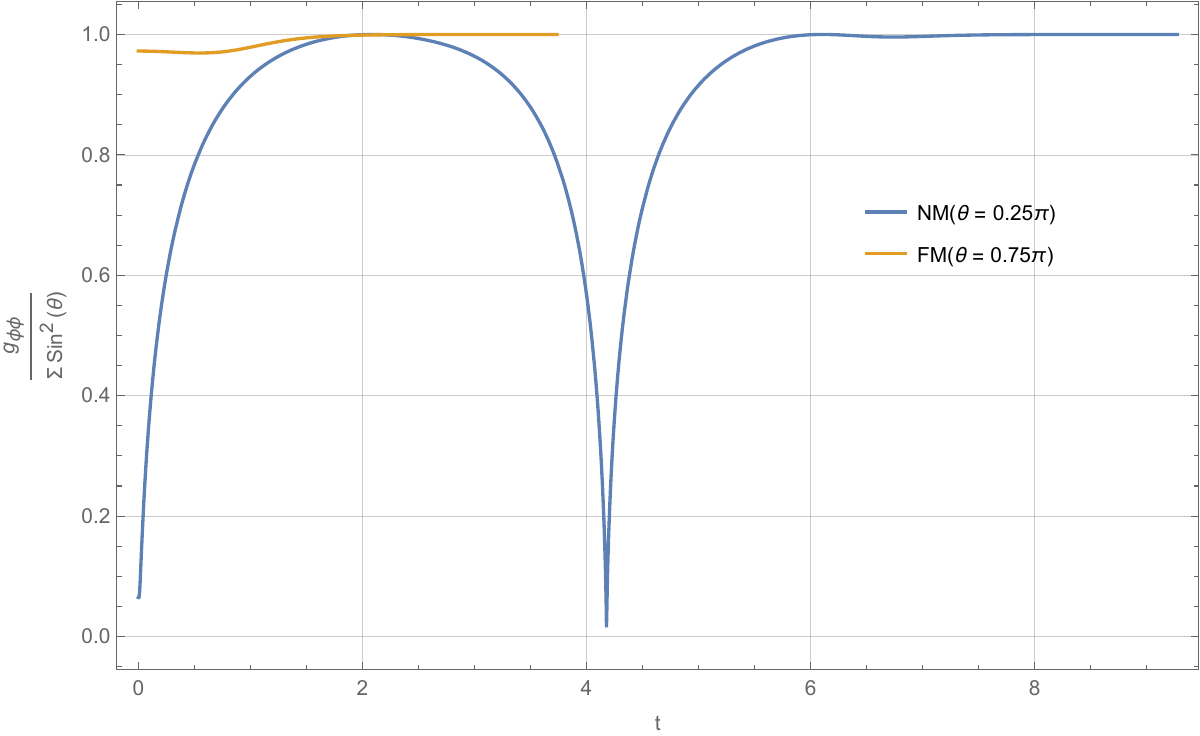}
\caption{Metric ratio $g_{\phi\phi}/[\Sigma\sin^2\theta]$ for the $n=0.2$ string trajectories, with its continuous value at $\theta=\pi$. NM: $\theta_0=0.25\pi$; FM: $\theta_0=0.75\pi$. Parameters: $M=0.5$, $\ell=1$, $\beta=1$, $m_{\mathrm{eff}}=1$, $r_{UV}=20$, and $\dot r(0)=\dot\theta(0)=0$.}
\label{fig:s3_8}
\end{figure}

For $\beta=1$, the angular factor can be written as
\begin{equation}
 \chi=\frac{4n^2f}{\Sigma}\cot^2\!\left(\frac\theta2\right),
 \qquad
 \frac{g_{\phi\phi}}{\Sigma\sin^2\theta}=1-\chi.
 \label{eq:s3_axis_ratio}
\end{equation}
Figure~\ref{fig:s3_8} shows this ratio for the trajectories in Section~\ref{sec:s3_trajectories}. At $n=0.2$, its minimum is approximately $0.00780$ near $t=4.17894$ for NM and $0.9693$ for FM. The ratio stays positive under its continuous extension at $\theta=\pi$, where it approaches one.

At $\theta=\pi$, the azimuthal circle shrinks to zero, $g_{\phi\phi}=0$, and $D=0$. The Hamiltonian has the limit
\begin{equation}
 H^2\big|_{\theta=\pi}=f\left(fp_r^2+\frac{p_\theta^2}{\Sigma}\right).
 \label{s3app:axislimit}
\end{equation}
The canonical equations have smooth coefficients near this axis for $f>0$ and $E>0$. They give finite, smooth $r(t)$, $\theta(t)$, and momenta, although the induced world-sheet metric degenerates at collapse. Away from these isolated crossings, $g_{\phi\phi}$ remains positive.

\paragraph{Classical continuation through collapse.}
To check the full string at collapse, choose the uniform parameter $\epsilon=\sigma$ and the tangential gauge
\begin{equation}
 \dot\phi_0=-\frac{f\omega}{g_{\phi\phi}}.
\end{equation}
This is a relabeling of the closed string. It sets $h_{\tau\sigma}=0$. The energy relation gives $\sqrt D=m_{\mathrm{eff}}f\Sigma\sin^2\theta/E$, so
\begin{equation}
 h_{ab}=g_{\phi\phi}\,\gamma_{ab},\qquad
 \gamma_{ab}=\operatorname{diag}\!\left[
 -\left(\frac{m_{\mathrm{eff}}f}{E(1-\chi)}\right)^2,\,1\right].
\end{equation}
The metric $\gamma_{ab}$ is an auxiliary world-sheet metric in the Polyakov action,
\begin{equation}
 S_{\mathrm P}=-\frac T2\int dt\,d\sigma\,
 \sqrt{-\gamma}\,\gamma^{ab}
 g_{\mu\nu}\partial_aX^\mu\partial_bX^\nu.
\end{equation}
Its metric equation is $h_{ab}-\tfrac12\gamma_{ab}\gamma^{cd}h_{cd}=0$, which follows from $h_{ab}=g_{\phi\phi}\gamma_{ab}$ even when $g_{\phi\phi}=0$. For $\beta=1$,
\begin{equation}
 \lim_{\theta\to\pi}\dot\phi_0=-\frac{nf}{\Sigma},\qquad
 \lim_{\theta\to\pi}\gamma_{ab}
 =\operatorname{diag}\!\left[-\left(\frac{m_{\mathrm{eff}}f}{E}\right)^2,\,1\right].
\end{equation}
Thus the tangential gauge and the auxiliary metric remain smooth, with $\det\gamma<0$ at an exterior collapse point.

The apparent angular singularity also disappears in regular local coordinates $x=\sin\theta\cos\phi$, $y=\sin\theta\sin\phi$ near this axis. In these coordinates,
\begin{equation}
\begin{aligned}
 d\theta^2+\sin^2\theta\,d\phi^2
 &=dx^2+dy^2+\frac{(x\,dx+y\,dy)^2}{1-x^2-y^2},\\
 \omega\,d\phi&=\frac{2n(x\,dy-y\,dx)}{1-\cos\theta}.
\end{aligned}
\end{equation}
Both expressions are smooth at $\theta=\pi$, where $x=y=0$. The target metric and the embedding are therefore smooth in these coordinates. Away from collapse, the Nambu--Goto solution satisfies the Polyakov equations with the metric $\gamma_{ab}$ above. These equations contain no singular coefficient at the axis, so they continue to hold there by continuity. This establishes a classical Polyakov continuation of the symmetric solution through each collapse. The induced area metric still degenerates; general string disturbances and interactions lie outside this calculation.

Figure~\ref{fig:s3_11} displays the folded angle $\pi-|\pi-\operatorname{Mod}(\theta,2\pi)|$. Its NM cusps at $\pi$, near $t=2.088$ and $6.106$, correspond to the collapse points. The canonical momentum $p_\theta$ is nonzero there. These collapse cusps are distinct from the polar reversal near $t=4.179$. These distinctions guide the interpretation of the proper-momentum and complexity plots in Section~\ref{sec:s3_intermediate}.

\FloatBarrier

\FloatBarrier


\begin{thebibliography}{99}

\bibitem{LanczosRecursion}
C. Lanczos,
\emph{An iteration method for the solution of the eigenvalue problem of linear differential and integral operators},
J. Res. Natl. Bur. Stand. \textbf{45} (1950) 255,
\href{https://doi.org/10.6028/jres.045.026}{doi:10.6028/jres.045.026}.

\bibitem{Balasubramanian2022}
V. Balasubramanian, P. Caputa, J. M. Magan and Q. Wu,
\emph{Quantum chaos and the complexity of spread of states},
Phys. Rev. D \textbf{106} (2022) 046007,
\href{https://doi.org/10.1103/PhysRevD.106.046007}{doi:10.1103/PhysRevD.106.046007},
[\href{https://arxiv.org/abs/2202.06957}{arXiv:2202.06957}].

\bibitem{NandyReview}
P. Nandy, A. S. Matsoukas-Roubeas, P. Mart\'{i}nez-Azcona, A. Dymarsky and A. del Campo,
\emph{Quantum dynamics in Krylov space: Methods and applications},
Phys. Rept. \textbf{1125} (2025) 1,
\href{https://doi.org/10.1016/j.physrep.2025.05.001}{doi:10.1016/j.physrep.2025.05.001},
[\href{https://arxiv.org/abs/2405.09628}{arXiv:2405.09628}].

\bibitem{ref2}
P. Caputa, B. Chen, R. W. McDonald, J. Sim\'on and B. Strittmatter,
\emph{Spread complexity rate as proper momentum},
Phys. Rev. D \textbf{113} (2026) L041901,
\href{https://doi.org/10.1103/7zs8-9zpg}{doi:10.1103/7zs8-9zpg},
[\href{https://arxiv.org/abs/2410.23334}{arXiv:2410.23334}].

\bibitem{StateWorkQuench}
Kuntal Pal, Kunal Pal, A. Gill and T. Sarkar,
\emph{Time evolution of spread complexity and statistics of work done in quantum quenches},
Phys. Rev. B \textbf{108} (2023) 104311,
\href{https://doi.org/10.1103/PhysRevB.108.104311}{doi:10.1103/PhysRevB.108.104311},
[\href{https://arxiv.org/abs/2304.09636}{arXiv:2304.09636}].

\bibitem{StateInteractingQuench}
M. Gautam, Kunal Pal, Kuntal Pal, A. Gill, N. Jaiswal and T. Sarkar,
\emph{Spread complexity evolution in quenched interacting quantum systems},
Phys. Rev. B \textbf{109} (2024) 014312,
\href{https://doi.org/10.1103/PhysRevB.109.014312}{doi:10.1103/PhysRevB.109.014312},
[\href{https://arxiv.org/abs/2308.00636}{arXiv:2308.00636}].

\bibitem{StateSymmetry}
P. Caputa, G. Di Giulio and T. Q. Loc,
\emph{Symmetry-resolved spread complexity},
JHEP \textbf{02} (2026) 189,
\href{https://doi.org/10.1007/JHEP02(2026)189}{doi:10.1007/JHEP02(2026)189},
[\href{https://arxiv.org/abs/2509.12992}{arXiv:2509.12992}].

\bibitem{Parker2019}
D. E. Parker, X. Cao, A. Avdoshkin, T. Scaffidi and E. Altman,
\emph{A Universal Operator Growth Hypothesis},
Phys. Rev. X \textbf{9} (2019) 041017,
\href{https://doi.org/10.1103/PhysRevX.9.041017}{doi:10.1103/PhysRevX.9.041017},
[\href{https://arxiv.org/abs/1812.08657}{arXiv:1812.08657}].

\bibitem{CaputaGeometry2022}
P. Caputa, J. M. Magan and D. Patramanis,
\emph{Geometry of Krylov complexity},
Phys. Rev. Research \textbf{4} (2022) 013041,
\href{https://doi.org/10.1103/PhysRevResearch.4.013041}{doi:10.1103/PhysRevResearch.4.013041},
[\href{https://arxiv.org/abs/2109.03824}{arXiv:2109.03824}].

\bibitem{CaputaDatta2021}
P. Caputa and S. Datta,
\emph{Operator growth in 2d CFT},
JHEP \textbf{12} (2021) 188,
\href{https://doi.org/10.1007/JHEP12(2021)188}{doi:10.1007/JHEP12(2021)188},
[\href{https://arxiv.org/abs/2110.10519}{arXiv:2110.10519}].

\bibitem{Dymarsky2021}
A. Dymarsky and M. Smolkin,
\emph{Krylov complexity in conformal field theory},
Phys. Rev. D \textbf{104} (2021) L081702,
\href{https://doi.org/10.1103/PhysRevD.104.L081702}{doi:10.1103/PhysRevD.104.L081702},
[\href{https://arxiv.org/abs/2104.09514}{arXiv:2104.09514}].

\bibitem{Avdoshkin2024}
A. Avdoshkin, A. Dymarsky and M. Smolkin,
\emph{Krylov complexity in quantum field theory, and beyond},
JHEP \textbf{06} (2024) 066,
\href{https://doi.org/10.1007/JHEP06(2024)066}{doi:10.1007/JHEP06(2024)066},
[\href{https://arxiv.org/abs/2212.14429}{arXiv:2212.14429}].

\bibitem{BhattacharjeeSaddle}
B. Bhattacharjee, X. Cao, P. Nandy and T. Pathak,
\emph{Krylov complexity in saddle-dominated scrambling},
JHEP \textbf{05} (2022) 174,
\href{https://doi.org/10.1007/JHEP05(2022)174}{doi:10.1007/JHEP05(2022)174},
[\href{https://arxiv.org/abs/2203.03534}{arXiv:2203.03534}].

\bibitem{ChapmanSYK}
S. Chapman, S. Demulder, D. A. Galante, S. U. Sheorey and O. Shoval,
\emph{Krylov complexity and chaos in deformed Sachdev-Ye-Kitaev models},
Phys. Rev. B \textbf{111} (2025) 035141,
\href{https://doi.org/10.1103/PhysRevB.111.035141}{doi:10.1103/PhysRevB.111.035141},
[\href{https://arxiv.org/abs/2407.09604}{arXiv:2407.09604}].

\bibitem{PandoZayas2010}
L. A. Pando Zayas and C. A. Terrero-Escalante,
\emph{Chaos in the gauge/gravity correspondence},
JHEP \textbf{09} (2010) 094,
\href{https://doi.org/10.1007/JHEP09(2010)094}{doi:10.1007/JHEP09(2010)094},
[\href{https://arxiv.org/abs/1007.0277}{arXiv:1007.0277}].

\bibitem{Cubrovic2019}
M. \v{C}ubrovi\'{c},
\emph{The bound on chaos for closed strings in Anti-de Sitter black hole backgrounds},
JHEP \textbf{12} (2019) 150,
\href{https://doi.org/10.1007/JHEP12(2019)150}{doi:10.1007/JHEP12(2019)150},
[\href{https://arxiv.org/abs/1904.06295}{arXiv:1904.06295}].

\bibitem{Susskind2018}
L. Susskind,
\emph{Why do Things Fall?},
[\href{https://arxiv.org/abs/1802.01198}{arXiv:1802.01198}].

\bibitem{BrownFalling2018}
A. R. Brown, H. Gharibyan, A. Streicher, L. Susskind, L. Thorlacius and Y. Zhao,
\emph{Falling Toward Charged Black Holes},
Phys. Rev. D \textbf{98} (2018) 126016,
\href{https://doi.org/10.1103/PhysRevD.98.126016}{doi:10.1103/PhysRevD.98.126016},
[\href{https://arxiv.org/abs/1804.04156}{arXiv:1804.04156}].

\bibitem{SusskindZhaoMomentum}
L. Susskind and Y. Zhao,
\emph{Complexity and momentum},
JHEP \textbf{03} (2021) 239,
\href{https://doi.org/10.1007/JHEP03(2021)239}{doi:10.1007/JHEP03(2021)239},
[\href{https://arxiv.org/abs/2006.03019}{arXiv:2006.03019}].

\bibitem{RobertsSize}
D. A. Roberts, D. Stanford and A. Streicher,
\emph{Operator growth in the SYK model},
JHEP \textbf{06} (2018) 122,
\href{https://doi.org/10.1007/JHEP06(2018)122}{doi:10.1007/JHEP06(2018)122},
[\href{https://arxiv.org/abs/1802.02633}{arXiv:1802.02633}].

\bibitem{QiSize}
X.-L. Qi and A. Streicher,
\emph{Quantum epidemiology: operator growth, thermal effects, and SYK},
JHEP \textbf{08} (2019) 012,
\href{https://doi.org/10.1007/JHEP08(2019)012}{doi:10.1007/JHEP08(2019)012},
[\href{https://arxiv.org/abs/1810.11958}{arXiv:1810.11958}].

\bibitem{Stanford2014}
D. Stanford and L. Susskind,
\emph{Complexity and Shock Wave Geometries},
Phys. Rev. D \textbf{90} (2014) 126007,
\href{https://doi.org/10.1103/PhysRevD.90.126007}{doi:10.1103/PhysRevD.90.126007},
[\href{https://arxiv.org/abs/1406.2678}{arXiv:1406.2678}].

\bibitem{BrownAction2016}
A. R. Brown, D. A. Roberts, L. Susskind, B. Swingle and Y. Zhao,
\emph{Holographic Complexity Equals Bulk Action?},
Phys. Rev. Lett. \textbf{116} (2016) 191301,
\href{https://doi.org/10.1103/PhysRevLett.116.191301}{doi:10.1103/PhysRevLett.116.191301},
[\href{https://arxiv.org/abs/1509.07876}{arXiv:1509.07876}].

\bibitem{BarbonProof}
J. L. F. Barb\'{o}n, J. Mart\'{i}n-Garc\'{i}a and M. Sasieta,
\emph{Proof of a momentum/complexity correspondence},
Phys. Rev. D \textbf{102} (2020) 101901,
\href{https://doi.org/10.1103/PhysRevD.102.101901}{doi:10.1103/PhysRevD.102.101901},
[\href{https://arxiv.org/abs/2006.06607}{arXiv:2006.06607}].

\bibitem{BarbonGeneral}
J. L. F. Barb\'{o}n, J. Mart\'{i}n-Garc\'{i}a and M. Sasieta,
\emph{A generalized momentum/complexity correspondence},
JHEP \textbf{04} (2021) 250,
\href{https://doi.org/10.1007/JHEP04(2021)250}{doi:10.1007/JHEP04(2021)250},
[\href{https://arxiv.org/abs/2012.02603}{arXiv:2012.02603}].

\bibitem{StateBulkLength}
E. Rabinovici, A. S\'{a}nchez-Garrido, R. Shir and J. Sonner,
\emph{A bulk manifestation of Krylov complexity},
JHEP \textbf{08} (2023) 213,
\href{https://doi.org/10.1007/JHEP08(2023)213}{doi:10.1007/JHEP08(2023)213},
[\href{https://arxiv.org/abs/2305.04355}{arXiv:2305.04355}].

\bibitem{HellerSine}
M. P. Heller, J. Papalini and T. Schuhmann,
\emph{Krylov Spread Complexity as Holographic Complexity beyond Jackiw-Teitelboim Gravity},
Phys. Rev. Lett. \textbf{135} (2025) 151602,
\href{https://doi.org/10.1103/spcr-jgm6}{doi:10.1103/spcr-jgm6},
[\href{https://arxiv.org/abs/2412.17785}{arXiv:2412.17785}].

\bibitem{LiTianObservers2025}
Z. Li and J. Tian,
\emph{The Holography of Spread Complexity: A Story of Observers},
JHEP \textbf{07} (2026) 187,
\href{https://doi.org/10.1007/JHEP07(2026)187}{doi:10.1007/JHEP07(2026)187},
[\href{https://arxiv.org/abs/2506.13481}{arXiv:2506.13481}].

\bibitem{StateLocalQuench}
P. Caputa and G. Di Giulio,
\emph{Local quenches from a Krylov perspective},
JHEP \textbf{07} (2025) 164,
\href{https://doi.org/10.1007/JHEP07(2025)164}{doi:10.1007/JHEP07(2025)164},
[\href{https://arxiv.org/abs/2502.19485}{arXiv:2502.19485}].

\bibitem{AguilarSmearing2025}
S. E. Aguilar-Gutierrez, H. A. Camargo, V. Jahnke, K.-Y. Kim and M. Nishida,
\emph{Krylov operator complexity in holographic CFTs: Smeared boundary reconstruction and the dual proper radial momentum},
Phys. Rev. D \textbf{112} (2025) 126014,
\href{https://doi.org/10.1103/6bgg-vglp}{doi:10.1103/6bgg-vglp},
[\href{https://arxiv.org/abs/2506.03273}{arXiv:2506.03273}].

\bibitem{Fan2024}
Z.-Y. Fan,
\emph{Momentum-Krylov complexity correspondence},
[\href{https://arxiv.org/abs/2411.04492}{arXiv:2411.04492}].

\bibitem{StateNetMomentum}
A. Fatemiabhari,
\emph{Spread Complexity for Local Operator Quenches with Conserved Momentum},
[\href{https://arxiv.org/abs/2609.31867}{arXiv:2609.31867}] (2026).

\bibitem{QianLiTian2026}
{Z. Qian, Z. Li and J. Tian,
\emph{Holographic Spread Complexity of a Probe Particle with General Initial Data},
[\href{https://arxiv.org/abs/2611.32427}{arXiv:2611.32427}] (2026).}

\bibitem{LiTianComments2026}
Z. Li and J. Tian,
\emph{Comments on holographic spread complexity},
[\href{https://arxiv.org/abs/2607.18024}{arXiv:2607.18024}].

\bibitem{ref5}
H. Nastase, C. Nunez and D. Roychowdhury,
\emph{Holographic Krylov complexity for charged, composite, and extended probes},
Phys. Rev. D \textbf{114} (2026) 086001,
\href{https://doi.org/10.1103/3lxz-17p9}{doi:10.1103/3lxz-17p9},
[\href{https://arxiv.org/abs/2604.07432}{arXiv:2604.07432}].

\bibitem{ChatzisFixed2026}
D. Chatzis, M. Hammond, C. Nunez, A. V. Ramallo and R. T. Santamaria,
\emph{Holographic Spread Complexity at Fixed Charge: Routhians, Branes and Strings},
[\href{https://arxiv.org/abs/2608.23709}{arXiv:2608.23709}].
\bibitem{Bravo-Gaete:2026gez}
M.~Bravo-Gaete, M.~Chernicoff, B.~Mellado, J.~Oliva and M.~G.~O.~Andrade,
``Holographic probes and Krylov complexity on asymptotically Lifshitz rotating black branes,''
[arXiv:2611.33599 [hep-th]].
\bibitem{FatemiSYMHolo}
A. Fatemiabhari, H. Nastase and D. Roychowdhury,
\emph{Holographic Krylov complexity in $\mathcal{N}=4$ SYM theory},
Phys. Rev. D \textbf{113} (2026) 106033,
\href{https://doi.org/10.1103/6999-p31b}{doi:10.1103/6999-p31b},
[\href{https://arxiv.org/abs/2511.19286}{arXiv:2511.19286}].

\bibitem{FatemiQuivers}
A. Fatemiabhari, H. Nastase, C. Nunez and D. Roychowdhury,
\emph{Holographic Krylov complexity for conformal quiver gauge theories},
Nucl. Phys. B \textbf{1025} (2026) 117402,
\href{https://doi.org/10.1016/j.nuclphysb.2026.117402}{doi:10.1016/j.nuclphysb.2026.117402},
[\href{https://arxiv.org/abs/2512.14812}{arXiv:2512.14812}].

\bibitem{FatemiSixD}
A. Fatemiabhari, C. Nunez and R. T. Santamaria,
\emph{Complexity and operator growth in holographic 6d SCFTs},
Nucl. Phys. B \textbf{1028} (2026) 117496,
\href{https://doi.org/10.1016/j.nuclphysb.2026.117496}{doi:10.1016/j.nuclphysb.2026.117496},
[\href{https://arxiv.org/abs/2603.10106}{arXiv:2603.10106}].

\bibitem{FatemiConfining}
A. Fatemiabhari, H. Nastase, C. Nunez and D. Roychowdhury,
\emph{Holographic Krylov complexity in confining gauge theories},
JHEP \textbf{09} (2026) 155,
\href{https://doi.org/10.1007/JHEP09(2026)155}{doi:10.1007/JHEP09(2026)155},
[\href{https://arxiv.org/abs/2511.22717}{arXiv:2511.22717}].
\bibitem{Nunez:2026vhw}
C.~Nunez, J.~F.~Pedraza and J.~G.~Subils,
``Complexity measures in holographic cascading theories with multiscale dynamics,''
[arXiv:2608.10060 [hep-th]].
\bibitem{FatemiConfinementScales}
A. Fatemiabhari and C. Nunez,
\emph{Krylov complexity, confinement and universality},
JHEP \textbf{07} (2026) 035,
\href{https://doi.org/10.1007/JHEP07(2026)035}{doi:10.1007/JHEP07(2026)035},
[\href{https://arxiv.org/abs/2602.17757}{arXiv:2602.17757}].

\bibitem{ChatzisMultiSoliton}
D. Chatzis, M. Hammond, R. T. Santamaria and J. Whittle,
\emph{Holographic Krylov spread complexity for a confining multi-charge AdS soliton},
[\href{https://arxiv.org/abs/2609.38313}{arXiv:2609.38313}] (2026).

\bibitem{ZoakosCoulomb2026}
D. Zoakos,
\emph{Holographic Krylov complexity in the Coulomb branch of $\mathcal{N}=4$ SYM},
JHEP \textbf{06} (2026) 066,
\href{https://doi.org/10.1007/JHEP06(2026)066}{doi:10.1007/JHEP06(2026)066},
[\href{https://arxiv.org/abs/2603.15435}{arXiv:2603.15435}].

\bibitem{NongmaithemParticleString}
J. Nongmaithem, D. K. Kar, A. Kumar, S. R. Parab, D. Dudal and S. Mahapatra,
\emph{Holographic Krylov complexity in confining backgrounds: particle, string, and frames},
[\href{https://arxiv.org/abs/2610.13555}{arXiv:2610.13555}] (2026).

\bibitem{ChatzisBranes2026}
D. Chatzis, M. Hammond, C. Nunez, A. V. Ramallo and R. T. Santamaria,
\emph{Holographic Spread Complexity from Branes and Strings},
[\href{https://arxiv.org/abs/2607.00074}{arXiv:2607.00074}].

\bibitem{Taub1951}
A. H. Taub,
\emph{Empty Space-Times Admitting a Three Parameter Group of Motions},
Ann. Math. \textbf{53} (1951) 472,
\href{https://doi.org/10.2307/1969567}{doi:10.2307/1969567}.

\bibitem{Newman1963}
E. Newman, L. Tamburino and T. Unti,
\emph{Empty-Space Generalization of the Schwarzschild Metric},
J. Math. Phys. \textbf{4} (1963) 915,
\href{https://doi.org/10.1063/1.1704018}{doi:10.1063/1.1704018}.

\bibitem{Misner1963}
C. W. Misner,
\emph{The Flatter Regions of Newman, Unti, and Tamburino's Generalized Schwarzschild Space},
J. Math. Phys. \textbf{4} (1963) 924,
\href{https://doi.org/10.1063/1.1704019}{doi:10.1063/1.1704019}.

\bibitem{Clarkson:2005mc}
R. Clarkson,
\emph{Taub-NUT spacetime in the (A)dS/CFT and M-theory},
UMI-NR12146.

\bibitem{ref1}
R. Durka,
\emph{The first law of black hole thermodynamics for Taub--NUT spacetime},
Int. J. Mod. Phys. D \textbf{31} (2022) 2250021,
\href{https://doi.org/10.1142/S0218271822500213}{doi:10.1142/S0218271822500213},
[\href{https://arxiv.org/abs/1908.04238}{arXiv:1908.04238}].

\bibitem{Hennigar2019}
R. A. Hennigar, D. Kubiz\v{n}\'ak and R. B. Mann,
\emph{Thermodynamics of Lorentzian Taub-NUT spacetimes},
Phys. Rev. D \textbf{100} (2019) 064055,
\href{https://doi.org/10.1103/PhysRevD.100.064055}{doi:10.1103/PhysRevD.100.064055},
[\href{https://arxiv.org/abs/1903.08668}{arXiv:1903.08668}].

\bibitem{Bordo2019tyh}
A. B. Bordo, F. Gray, R. A. Hennigar and D. Kubiz\v{n}\'{a}k,
\emph{Misner Gravitational Charges and Variable String Strengths},
Class. Quant. Grav. \textbf{36} (2019) 194001,
\href{https://doi.org/10.1088/1361-6382/ab3d4d}{doi:10.1088/1361-6382/ab3d4d},
[\href{https://arxiv.org/abs/1905.03785}{arXiv:1905.03785}].

\bibitem{Liu2023uqf}
J. F. Liu and H. S. Liu,
\emph{Thermodynamics of Taub-NUT-AdS spacetimes},
Eur. Phys. J. C \textbf{84} (2024) 515,
\href{https://doi.org/10.1140/epjc/s10052-024-12826-2}{doi:10.1140/epjc/s10052-024-12826-2},
[\href{https://arxiv.org/abs/2309.01609}{arXiv:2309.01609}].

\bibitem{Liu2022wku}
H. S. Liu, H. L\"u and L. Ma,
\emph{Thermodynamics of Taub-NUT and Plebanski solutions},
JHEP \textbf{10} (2022) 174,
\href{https://doi.org/10.1007/JHEP10(2022)174}{doi:10.1007/JHEP10(2022)174},
[\href{https://arxiv.org/abs/2208.05494}{arXiv:2208.05494}].

\bibitem{Awad2023lyt}
A. Awad and E. Elkhateeb,
\emph{Dyonic Taub-NUT-AdS: Unconstrained thermodynamics and phase structure},
Phys. Rev. D \textbf{108} (2023) 064022,
\href{https://doi.org/10.1103/PhysRevD.108.064022}{doi:10.1103/PhysRevD.108.064022},
[\href{https://arxiv.org/abs/2304.06705}{arXiv:2304.06705}].

\bibitem{Chen2024knw}
Y. Q. Chen, H. S. Liu and H. L\"u,
\emph{Taub-NUT black hole in higher derivative gravity and its thermodynamics},
Phys. Rev. D \textbf{110} (2024) 104068,
\href{https://doi.org/10.1103/PhysRevD.110.104068}{doi:10.1103/PhysRevD.110.104068},
[\href{https://arxiv.org/abs/2409.07692}{arXiv:2409.07692}].

\bibitem{KhodamMohammadi2008hww}
A. Khodam-Mohammadi and M. Monshizadeh,
\emph{Thermodynamics of Taub-NUT/Bolt-AdS Black Holes in Einstein-Gauss-Bonnet Gravity},
Phys. Rev. D \textbf{79} (2009) 044002,
\href{https://doi.org/10.1103/PhysRevD.79.044002}{doi:10.1103/PhysRevD.79.044002},
[\href{https://arxiv.org/abs/0811.1268}{arXiv:0811.1268}].

\bibitem{Kalamakis2020aaj}
G. Kalamakis, R. G. Leigh and A. C. Petkou,
\emph{Aspects of holography of Taub-NUT-AdS$_4$ spacetimes},
Phys. Rev. D \textbf{103} (2021) 126012,
\href{https://doi.org/10.1103/PhysRevD.103.126012}{doi:10.1103/PhysRevD.103.126012},
[\href{https://arxiv.org/abs/2009.08022}{arXiv:2009.08022}].

\bibitem{Leigh2012}
R. G. Leigh, A. C. Petkou and P. M. Petropoulos,
\emph{Holographic Fluids with Vorticity and Analogue Gravity},
JHEP \textbf{11} (2012) 121,
\href{https://doi.org/10.1007/JHEP11(2012)121}{doi:10.1007/JHEP11(2012)121},
[\href{https://arxiv.org/abs/1205.6140}{arXiv:1205.6140}].

\bibitem{Cano2021qzp}
P. A. Cano and D. Pere\~niguez,
\emph{Quasinormal modes of NUT-charged black branes in the AdS/CFT correspondence},
Class. Quant. Grav. \textbf{39} (2022) 165003,
\href{https://doi.org/10.1088/1361-6382/ac7d8d}{doi:10.1088/1361-6382/ac7d8d},
[\href{https://arxiv.org/abs/2101.10652}{arXiv:2101.10652}].

\bibitem{Kalamakis2025daq}
G. Kalamakis and A. C. Petkou,
\emph{Remarks on the quasinormal modes of Taub-NUT-AdS$_4$},
[\href{https://arxiv.org/abs/2503.21001}{arXiv:2503.21001}].

\bibitem{Khan:2025fne}
M. A. Khan, H. Rathi and D. Roychowdhury,
\emph{Metallic transports from Taub-NUT AdS black holes},
JHEP \textbf{01} (2026) 127,
\href{https://doi.org/10.1007/JHEP01(2026)127}{doi:10.1007/JHEP01(2026)127},
[\href{https://arxiv.org/abs/2510.10445}{arXiv:2510.10445}].

\bibitem{Khan:2026kcs}
M. A. Khan, H. Rathi and D. Roychowdhury,
\emph{Hall transports from Taub-NUT AdS black holes},
[\href{https://arxiv.org/abs/2604.10163}{arXiv:2604.10163}].

\bibitem{Jiang2019}
J. Jiang, B. Deng and X.-W. Li,
\emph{Holographic complexity of charged Taub-NUT-AdS black holes},
Phys. Rev. D \textbf{100} (2019) 066007,
\href{https://doi.org/10.1103/PhysRevD.100.066007}{doi:10.1103/PhysRevD.100.066007},
[\href{https://arxiv.org/abs/1908.06565}{arXiv:1908.06565}].

\bibitem{Chen2023eio}
S. Chen, Y. Pei, L. Li and T. Yang,
\emph{Charged Taub-NUT-AdS Black Holes in $f(R)$ Gravity and Holographic Complexity},
Int. J. Theor. Phys. \textbf{62} (2023) 16,
\href{https://doi.org/10.1007/s10773-023-05280-5}{doi:10.1007/s10773-023-05280-5}.

\bibitem{He:2023dcz}
Y. He, Z. Wang and D. Chen,
\emph{Report on chaos bound outside Taub-NUT black holes},
Phys. Dark Univ. \textbf{42} (2023) 101325,
\href{https://doi.org/10.1016/j.dark.2023.101325}{doi:10.1016/j.dark.2023.101325},
[\href{https://arxiv.org/abs/2310.00315}{arXiv:2310.00315}].

\bibitem{Chen:2023wph}
D. Chen and C. Gao,
\emph{Chaos bound in Kerr-Newman-Taub-NUT black holes via circular motions},
Chin. Phys. C \textbf{47} (2023) 015108,
\href{https://doi.org/10.1088/1674-1137/ac9fb9}{doi:10.1088/1674-1137/ac9fb9}.

\bibitem{Hackmann2009}
E. Hackmann, V. Kagramanova, J. Kunz and C. L\"ammerzahl,
\emph{Analytic solutions of the geodesic equation in axially symmetric space-times},
EPL \textbf{88} (2009) 30008,
\href{https://doi.org/10.1209/0295-5075/88/30008}{doi:10.1209/0295-5075/88/30008},
[\href{https://arxiv.org/abs/0911.1634}{arXiv:0911.1634}].

\bibitem{Kagramanova2010}
V. Kagramanova, J. Kunz, E. Hackmann and C. L\"{a}mmerzahl,
\emph{Analytic treatment of complete and incomplete geodesics in Taub-NUT space-times},
Phys. Rev. D \textbf{81} (2010) 124044,
\href{https://doi.org/10.1103/PhysRevD.81.124044}{doi:10.1103/PhysRevD.81.124044},
[\href{https://arxiv.org/abs/1002.4342}{arXiv:1002.4342}].

\bibitem{Astefanesei2005}
D. Astefanesei, R. B. Mann and E. Radu,
\emph{Nut Charged Space-times and Closed Timelike Curves on the Boundary},
JHEP \textbf{01} (2005) 049,
\href{https://doi.org/10.1088/1126-6708/2005/01/049}{doi:10.1088/1126-6708/2005/01/049},
[\href{https://arxiv.org/abs/hep-th/0407110}{arXiv:hep-th/0407110}].

\bibitem{Clement2015}
G. Cl\'{e}ment, D. Gal'tsov and M. Guenouche,
\emph{Rehabilitating space-times with NUTs},
Phys. Lett. B \textbf{750} (2015) 591,
\href{https://doi.org/10.1016/j.physletb.2015.09.074}{doi:10.1016/j.physletb.2015.09.074},
[\href{https://arxiv.org/abs/1508.07622}{arXiv:1508.07622}].

\bibitem{Kubiznak2008}
D. Kubiz\v{n}\'{a}k and V. P. Frolov,
\emph{Stationary strings and branes in the higher-dimensional Kerr-NUT-(A)dS spacetimes},
JHEP \textbf{02} (2008) 007,
\href{https://doi.org/10.1088/1126-6708/2008/02/007}{doi:10.1088/1126-6708/2008/02/007},
[\href{https://arxiv.org/abs/0711.2300}{arXiv:0711.2300}].

\bibitem{Boos2018}
J. Boos and V. P. Frolov,
\emph{Principal Killing strings in higher-dimensional Kerr-NUT-(A)dS spacetimes},
Phys. Rev. D \textbf{97} (2018) 084015,
\href{https://doi.org/10.1103/PhysRevD.97.084015}{doi:10.1103/PhysRevD.97.084015},
[\href{https://arxiv.org/abs/1801.00122}{arXiv:1801.00122}].

\bibitem{LarsenSanchez1994}
A. L. Larsen and N. S\'{a}nchez,
\emph{Strings propagating in the (2+1)-dimensional black hole anti--de Sitter spacetime},
Phys. Rev. D \textbf{50} (1994) 7493,
\href{https://doi.org/10.1103/PhysRevD.50.7493}{doi:10.1103/PhysRevD.50.7493},
[\href{https://arxiv.org/abs/hep-th/9405026}{arXiv:hep-th/9405026}].

\bibitem{deVega1995}
H. J. de Vega, A. L. Larsen and N. S\'{a}nchez,
\emph{Semiclassical quantization of circular strings in de Sitter and anti--de Sitter spacetimes},
Phys. Rev. D \textbf{51} (1995) 6917,
\href{https://doi.org/10.1103/PhysRevD.51.6917}{doi:10.1103/PhysRevD.51.6917},
[\href{https://arxiv.org/abs/hep-th/9410219}{arXiv:hep-th/9410219}].

\bibitem{Larsen1994Perturb}
A. L. Larsen,
\emph{Circular string instabilities in curved spacetime},
Phys. Rev. D \textbf{50} (1994) 2623,
\href{https://doi.org/10.1103/PhysRevD.50.2623}{doi:10.1103/PhysRevD.50.2623},
[\href{https://arxiv.org/abs/hep-th/9311085}{arXiv:hep-th/9311085}].

\bibitem{LiCircularFluctuations2026}
A.-c. Li,
\emph{Particle Production and Krylov Complexity of Circular Strings Near Black Hole Horizons},
[\href{https://arxiv.org/abs/2605.04349}{arXiv:2605.04349}] (2026).

\end{thebibliography}
\end{document}